\documentclass[12pt,preprint,twocolumn]{aastex631_fixed}

\usepackage[utf8]{inputenc}

\usepackage{lipsum}
\newsavebox{\myimage}
\usepackage{graphics,graphicx}
\usepackage{helvet}
\usepackage{subfigure}
\usepackage[utf8]{inputenc}
\usepackage[T1]{fontenc}
\usepackage{soul} 
\hypersetup{citecolor=blue,colorlinks,pdfusetitle}
\usepackage{appendix}
\usepackage{amsmath, amssymb, gensymb}
\usepackage{breqn}
\usepackage{morefloats}
\usepackage{float}
\usepackage{ulem}
\usepackage{url}
\usepackage{natbib}
\usepackage{microtype}
\usepackage{multirow}
\usepackage{morefloats}
\usepackage{here}
\usepackage{xspace}
\usepackage{color}
\usepackage{lipsum}
\usepackage{xspace}
\usepackage{rotating}

\usepackage{float}
\usepackage{stmaryrd}

\usepackage{longtable}

\def\S{\mathcal{S}}

\def\eg {e.g.,\xspace} 
\def\ie {i.e.,\xspace} 

\def\etal {\textit{et al.}\xspace}

\def\cotwotoone {CO\,($J$\,=\,2\,$\rightarrow\,$1)\xspace}

\def\HtonetoOSone {$\rm  H_{2}\,1\rightarrow0\,S(1) $\xspace}

\def\HtOtoOSO{$\rm  H_{2}\,0\rightarrow0\,S(0) $\xspace}

\def\HtOtoOSthree{$\rm  H_{2}\,0\rightarrow0\,S(3) $\xspace}
\def\HtOtoOSeight{$\rm  H_{2}\,0\rightarrow0\,S(8) $\xspace}
\def\HtOtoOSnine{$\rm  H_{2}\,0\rightarrow0\,S(9) $\xspace}

\def\HtonetooneSnine{$\rm  H_{2}\,1\rightarrow1\,S(9) $\xspace}
\def\HtonetooneSten{$\rm  H_{2}\,1\rightarrow1\,S(10) $\xspace}

\def\HtonetoOOtwo{$\rm  H_{2}\,1\rightarrow0\,O(2) $\xspace}

\def\HtonetoOSone{$\rm  H_{2}\,1\rightarrow0\,S(1) $\xspace}

\def\HtonetoOOthree {$\rm  H_{2}\,1\rightarrow0\,O(3) $\xspace}

\def\Brgamma {Br\,$\gamma$\xspace}
\def\Paalpha {Pa\,$\alpha$\xspace}
\def\Brbeta {Br\,$\beta$\xspace}
\def\Bralpha {Br\,$\alpha$\xspace}
\def\Pfgamma {Pf\,$\gamma$\xspace}

\def\Lacc {$L_{\textrm{acc}}$\xspace}

\def\FeII {$\rm [Fe\,{\small II}]$\xspace}
\def\SI {$\rm [S\,{\small I}]$\xspace}
\def\ClI {$\rm [Cl\,{\small I}]$\xspace}
\def\NiII {$\rm [Ni\,{\small II}]$\xspace}
\def\NeII {$\rm [Ne\,{\small II}]$\xspace}
\def\NeIII {$\rm [Ne\,{\small III}]$\xspace}
\def\ArII {$\rm [Ar\,{\small II}]$\xspace}

\def\HI {$\rm H\,{\small I}$\xspace}

\def\FeNS {$\rm [Fe\,{\small II}]\,a^{4}F_{7/2} - a^{6}D_{7/2}$\xspace}
\def\FeMIRI {$\rm [Fe\,{\small II}]\,a^{4}F_{9/2} - a^{6}D_{9/2}$\xspace}

\def\Ht {H$_2$\xspace}

\def\b {$b$\xspace}

\begin{document}

\baselineskip=12pt 


\title{Disentangling hidden accretion and stratified ejection in the Class 0 protostar Serpens SMM3 with JWST/NIRSpec observations} 
\shorttitle{JWST/NIRSpec spectroscopy of the SMM3 Class 0 protostar}

\email{vlegouellec@ice.csic.es}

\author[0000-0002-5714-799X]{Valentin J. M. Le Gouellec}
\affiliation{Institut de Cienci\`es de l’Espai (ICE-CSIC), Campus UAB, Carrer de Can Magrans S/N, E-08193 Cerdanyola del Vall\`es, Spain}
\affiliation{Institut d’Estudis Espacials de Catalunya (IEEC), c/ Gran Capitá, 2-4, 08034 Barcelona, Spain}

\author[0000-0002-8963-8056]{Thomas P. Greene}
\affiliation{IPAC, Mail Code 100-22, Caltech, 1200 East California Boulevard, Pasadena, CA 91125, USA}
\affiliation{California Institute of Technology/IPAC, 1200 E. California Blvd, MC 100-22. Pasadena, CA 91125, USA}

\author[0009-0001-8094-4735]{Gaspard Duchêne}
\affiliation{Univ. Grenoble Alpes, CNRS, IPAG, 38000 Grenoble, France}
\affiliation{Department of Astronomy, University of California, Berkeley CA, 94720, USA}

\author[0000-0002-6773-459X]{Doug Johnstone}
\affiliation{NRC Herzberg Astronomy and Astrophysics, 5071 West Saanich Rd, Victoria, BC, V9E 2E7, Canada }
\affiliation{Department of Physics and Astronomy, University of Victoria, Victoria, BC, V8P 5C2, Canada}

\author[0000-0001-8876-6614]{Alessio Caratti o Garatti}
\affiliation{INAF-Osservatorio Astronomico di Capodimonte, Salita Moiariello 16, 80131 Napoli, Italy}

\author[0000-0001-7591-1907]{Ewine F. van Dishoeck} 
\affiliation{Leiden Observatory, Leiden University, PO Box 9513, 2300RA Leiden, The Netherlands}

\author[0000-0002-0354-1684]{Antoine Gusdorf}
\affiliation{Laboratoire de Physique de l’\'Ecole Normale Sup\'erieure, ENS, Universit\'e PSL, CNRS, Sorbonne Universit\'e, Universit\'e Paris Cit\'e, F-75005, Paris, France}
\affiliation{Observatoire de Paris, PSL University, Sorbonne Universit\'e, LERMA, 75014, Paris, France}

\author[0000-0001-6307-4195]{Daniel Harsono}
\affiliation{Institute of Astronomy, Department of Physics, National Tsing Hua University, Hsinchu, Taiwan}

\author[0000-0002-1700-090X]{Henrik Beuther}
\affiliation{Max Planck Institute for Astronomy, Königstuhl 17, 69117 Heidelberg, Germany}

\author[0000-0002-0554-1151]{Mayank Narang}
\affiliation{Jet Propulsion Laboratory, California Institute of Technology, 4800 Oak Grove Drive, Pasadena, CA 91109, USA}

\author[0000-0002-4448-3871]{Pooneh Nazari}
\affiliation{European Southern Observatory, Karl-Schwarzschild-Strasse 2, 85748 Garching, Germany}

\author[0000-0003-0276-5368]{Simon D. Reyes-Reyes}
\affiliation{Max-Planck-Institut für Astronomie, Königstuhl 17, D-69117 Heidelberg, Germany}

\author[0000-0002-9470-2358]{\L ukasz Tychoniec}
\affiliation{Leiden Observatory, Leiden University, PO Box 9513, 2300RA Leiden, The Netherlands}

\author[0009-0005-2497-2343]{Guillaume Vigoureux}
\affiliation{Laboratoire de Physique de l’\'Ecole Normale Sup\'erieure, ENS, Universit\'e PSL, CNRS, Sorbonne Universit\'e, Universit\'e Paris Cit\'e, F-75005, Paris, France}
\affiliation{LUX, Observatoire de Paris, Université PSL, Sorbonne Université, CNRS, 75014 Paris, France}

\author[0009-0003-2041-7911]{Mary Barsony} 
\affiliation{13115 Dupont Road, Sebastopol, CA 95472}

\author[0000-0001-8822-6327]{Logan Francis}
\affiliation{Leiden Observatory, Leiden University, PO Box 9513, 2300RA Leiden, The Netherlands}

\author[0000-0002-1860-2304]{Maria Gabriela Navarro}
\affiliation{INAF—Osservatorio Astronomico di Roma, Via di Frascati 33, 00078 Monte Porzio Catone, Italy}

\author[0000-0003-0786-2140]{Klaus W. Hodapp}
\affiliation{University of Hawaii, Institute for Astronomy, 640 N. Aohoku Place, Hilo, HI 96720, USA}

\shortauthors{Le Gouellec \etal}


\accepted{15 December 2026}

\begin{abstract}
We present new James Webb Space Telescope NIRSpec 1.7–5.3 $\mu$m observations of the SMM3 Class 0 protostellar object. The system exhibits the prototypical characteristics of young protostellar embedded systems. Both of its NIR-based accretion and ejection tracers are analyzed concurrently. 
The blueshifted high velocity jet exhibits a stratified structure revealed by the respective collimation of the near-infrared \Ht, \FeII, and CO ro-vibrational lines ($\Delta v$=1), and their relative velocity. 
The amount of mass and momentum flux carried out by the phases probed by the \Ht ro-vibrational lines and \FeII lines are comparable. 
While the energetics of the medium probed by the CO lines are subdominant, its velocities and degrees of collimation are intermediate between those of the \Ht and \FeII lines.
The accretion activity onto the central protostar is analyzed with three \HI emission lines (\ie \Brgamma, \Paalpha, \Brbeta), and CO overtone ro-vibrational lines ($\Delta v$=2) seen in emission. We find that these emission lines mostly consist of scattered light originating from the innermost region of the system, which makes the estimation of the intrinsic accretion luminosity challenging. We explore to what extent the ratio of \HI lines, and radiative transfer modeling of the disk+envelope system can address this issue.
Overall, we use the straightforward geometry of this object and analyze near-IR through millimeter observations to understand its overall energetics, geometry and evolutionary state.
\end{abstract}

\section{Introduction}
\label{sec:intro}

The earliest stages of star formation are governed by a fundamental interplay between mass accretion onto the future stellar object being formed at the center, and mass ejection through winds and jets \citep{Frank2014,Hartmann2016,Fischer2023}. This duality is central to the evolution of protostellar systems: accretion and ejection jointly dictate the growth of the protostar, with ejection processes also regulating angular momentum and influencing the surrounding environment. Understanding how these two mechanisms operate together is therefore essential for constructing a comprehensive picture of star formation, particularly during the deeply embedded phases when protostars are still surrounded by their infalling envelopes.

Historically, observational constraints on these processes occurring in the youngest protostars have relied heavily on indirect diagnostics. Accretion has most often been inferred from measurements of the protostellar bolometric luminosity derived from infrared and millimeter observations \citep{Kenyon1990b,Evans2009,Dunham2013}, with radiative transfer models used to assess the extent to which the luminosity may be underestimated due to anisotropic radiation escape (\eg \citealt{Whitney2003a}). In contrast, mass loss has most often been investigated through observations of cold molecular outflows, which trace ambient material entrained and accelerated by the protostellar jet or wind. The energetics of these outflows—such as their mass, momentum, and dynamical timescales—have therefore been used as indirect diagnostics of the underlying mass-loss activity \citep{Bachiller1996,Bontemps1996,Yildiz2015,Mottram2017}. These approaches have provided valuable insights into the global properties and potential episodicity of protostellar accretion and ejection \citep{Johnstone2018,Fischer2023}. Despite this progress, the direct relationship between accretion and ejection in the youngest, deeply embedded protostars remains poorly constrained. In particular, it is still unclear how closely the variability and efficiency of mass accretion processes are coupled to the launching and evolution of jets at early evolutionary stages. 


The advent of increasingly sensitive and spatially resolved infrared observations has opened a new window onto the embedded phases of protostellar evolution. Both ground-based facilities (e.g., VLT, Keck, and NASA IRTF) and space observatories have enabled the detection of deeply embedded sources in the near-infrared (NIR) that are otherwise inaccessible at optical wavelengths (e.g., \citealt{Doppmann2005,Connelley2010,Fiorellino2021}). This progress has recently accelerated with the deployment of the James Webb Space Telescope (JWST), whose unprecedented sensitivity and spatial resolution are transforming our understanding of protostellar environments.

Importantly, the infrared domain contains numerous tracers that arise directly from jets and winds, providing a more direct probe of mass ejection than cold molecular outflows, which primarily trace entrained ambient gas. Combined with high-sensitivity, high-spectral-resolution submillimeter observations, these infrared data help disentangle ejected and entrained material. Traditionally, jet and outflow components have been identified through the high- and low-velocity emission of molecular tracers such as CO, but the use of the same tracer for both components leaves the intermediate-velocity regime ambiguous, complicating the interpretation of mass-loss processes. However, these infrared advances also bring new challenges. Interpreting infrared observations of embedded protostars requires careful treatment of extinction, which becomes a complex problem in embedded protostars, where outflow cavities can efficiently forward scatter NIR and Mid-IR (MIR) light which otherwise would have been totally extinguished by the dense circumstellar envelope. Such scattering effects further complicate the interpretation of observed infrared fluxes and line profiles, particularly when the geometry of the system is not well known.

Additionally, the very young age of these systems implies that the central protostellar embryo's properties (\ie mass, radius, temperature, but also magnetic field and rotation velocity) are still poorly constrained or completely unknown (due to uncertain attenuation and high veiling), making it difficult to robustly infer fundamental stellar parameters. Most recent infrared spectroscopic studies unveiled an example of a low surface gravity Class 0 object in Serpens \citep{Greene2018,LeGouellec2025}, and magnetized Class I objects \citep{Flores2024,Drouglazet2026}. Constraining these properties is essential for quantitatively characterizing accretion and ejection processes and assessing their role in angular momentum regulation.

In this context, the capabilities of JWST mark a significant step forward. Its high-resolution infrared spectroscopy enables, for the first time, the direct and simultaneous investigation of tracers associated with both accretion and ejection within the same embedded system. Diagnostics of inner disk accretion, such as \HI emission lines and CO overtone emission, can now be observed alongside classical jet and outflow tracers, including \Ht emission, CO fundamental transitions, and forbidden atomic lines such as \FeII, with a spectral resolution of R\,$\sim$2700 in the NIR (\ie $\sim\,110$\,km\,s$^{-1}$; \eg see \citealt{Assani2024,Rogers2024a,Tychoniec2024,LeGouellec2025}). This multi-faceted view provides a unique opportunity to probe the physical conditions (gas excitation processes) and kinematics of both inflowing and outflowing gas, on spatial scales that were previously unresolved. However, we note that while jet and outflow tracers can be spatially resolved, accretion tracers most likely arise from scattered light, as the protostellar accretion region is typically hidden within the envelope and accretion disk. This hinders our ability to understand the spatial structure of their emitting regions, which in any case lie within the spatial scales probed by JWST observations. The primary objective of such observations is to characterize accretion and ejection processes in a unified framework, and to determine how they are physically and energetically linked. By measuring their respective mass rates, it becomes possible to directly test theoretical models \citep[\eg][]{Frank2014,Pascucci2023,Fiorellino2026} that predict a tight coupling between mass accretion and mass ejection. If confirmed, such observational constraints could offer the prospect of exploring the efficiency of jet launching mechanisms and thus their role in regulating protostellar growth during the earliest stages of evolution. Focusing on a single protostellar object intensively observed at infrared and millimeter wavelengths allows to conduct such quantitative studies of protostellar accretion/ejection theories.

One such object is Serpens SMM3, a single source, classified as a Class 0 protostar, located in the Serpens Main star forming region, for which we will adopt the distance of 445 pc, see \citealt{OrtizLeon2017b,Herczeg2019,Zucker2019,Zucker2020}. It was first identified by \citet{Casali1993}, followed by several radio and infrared observation of the cloud \citep{Eiroa1992,Hurt1996a,Hurt1996b,Testi1998,Davis1999,Hogerheijde1998,Enoch2007,Eiroa2008,Lee2014}. Its Class 0 nature has been confirmed by the recent eHOPS survey \citep{Pokhrel2023}. Early observation by \citep{Herbst1997} found molecular hydrogen knots that arise from the bow shocks of the SMM3 jet. \textit{Spitzer} and \textit{Herschel} then revealed the warm chemistry within outflow cavities with the analysis of infrared and far-infrared (FIR) \Ht, CO, H$_2$O and OH emission lines \citep{Kristensen2012,Dionatos2013}.
More recently, ALMA observations revealed  the outflow-related tracers CO, SiO, \textit{c}-C$_3$H$_2$ \citep{Tychoniec2021}. SiO is notably confined narrow shocks along the jet, far away from the driving source. Additionally, SMM3  is a well-known source for submillimeter astrochemistry studies \citep{Mirocha2021,VanGelder2020,Kushwahaa2023}.  

First NIR spectroscopy observations were taken with the MOSFIRE instrument on Keck revealing tentative spectral accretion signatures of \Brgamma and CO overtone emission \citep{LeGouellec2024a}. More recently, its mid-IR (MIR) spectrum was studied with JWST MIRI MRS observations within the JOYS program \citep{vanDishoeck2025}, and revealed rich ice absorption features, along with a bright outflow traced by \Ht pure rotational lines, \FeII, \NiII, \NeII, and \SI forbidden lines \citep{vanGelder2024b,vanDishoeck2025,Francis2026}. This paper focuses on JWST NIRSpec observations of SMM3. NIRSpec offers complementary diagnostics for the studies of embedded protostars via its NIR spectral range that covers several key accretion/ejection tracers, and has  better spatial resolution than MIRI.

This paper is structured as follows. 
In Section \ref{sec:obs}, we present the observations used in this study, i.e., new JWST NIRSpec IFU observations from 1.7--5.3 $\mu$m alongside the JWST MIRI observations and archival ALMA observations of SMM3. In Section \ref{sec:results}, The emission lines of the covered accretion and ejection tracers are explored to quantify the energetics of the corresponding accretion and ejection processes.
We then exploit the relatively simple geometry of SMM3, which allows a straightforward geometrical description of the system: a clearly visible conical blueshifted outflow lobe and ALMA high-angular-resolution continuum observations that resolve the protostellar disk. This enables us to perform in Section \ref{sec:SED} SED modeling via the combination of the NIRSpec and MIRI spectra, archival far-infrared photometry, and ALMA millimeter observations. 
We discuss our results in Section \ref{sec:discussion} in the context of the NIR observational constraints on the accretion/ejection properties of young embedded protostars. 
We draw our conclusions in Section \ref{sec:ccl}.

\section{Observations}
\label{sec:obs}

\subsection{JWST NIRSpec IFU}
\label{sec:obs_jwst_nirspec}

Our JWST NIRSpec spectroscopic observations of SMM3 were executed on 2023 August 25 UT under GTO Program 1186 (P.I T. Greene). The NIRSpec/IFU \citep{Boker2022,Jakobsen2022} observation visit includes the G235H ($R \simeq 2700$) and G235M ($R \simeq 1000$) gratings with the F170LP filter (1.66–3.17 $\mu$m), and the G395H ($R \simeq 2700$) grating with the F290LP filter (2.87–5.27 $\mu$m).
The target position was 18$\rm ^{h}$\,29$\rm ^{m}$\,59$\fs$31, $+$01$\rm ^{\circ}$\,14$\rm ^{\prime}$\,01$\farcs$90 (J2000) centered on a field of view of $3^{\prime\prime} \times 3^{\prime\prime}$.
The G235H and G395H spectral observations include 4 dither pointings with the small cycling pattern to avoid target spectra falling on bad pixels.    
At each dither, two integrations of G235H spectra are recorded with the NRSIRS2 readout mode. Each integration contains 13 groups with a total exposure time of 7703s. A ``leakcal'' exposure, consisting of one dither and one integration for a total 1926s exposure time, was taken for the G235H grating in order to correct for contamination from MSA failed open and closed slits.
For the G395H spectral observation, one integration is executed at each dither, and each integration has 18 groups with the NRSIRS2RAPID readout mode. The total exposure time for the G395H spectroscopy is 1109s. 
In addition, a 759s G235M/F170LP observation composed of two integrations was obtained to fill in the $\sim2.4-2.45\,\mu$m wavelength gap in the G235H spectral cube because of the spacing between the NIRSpec NRS1 and NRS2 detectors.

The data reduction was performed by following the standard JWST data reduction pipeline of version 1.14.0 and a reference file version of pmap 1174 with modifications as described below. 
At the jump detection step in the first stage of the data reduction, "sat\_required\_snowball" was set to False, and "expand\_large\_events" was set to True for detecting large snowball events. 
We then applied the \texttt{nsclean} algorithm \citep{Rauscher2024} to remove faint correlated noise, that appears in the form of vertical banding in the NRS1 and NRS2 detector plane maps. For each exposure, it uses areas where the dark is known to fit a background model in Fourier space.

In the second stage of the JWST pipeline's, we applied the \texttt{pixel_replace} step with the \texttt{mingrad} algorithm, which replaces each missing pixel with the mean of the two adjacent pixels along the detector axis with the smaller flux difference, provided both neighbors are valid. Pixels lacking valid neighbors along either axis, such as those within larger contiguous groups of bad pixels, remain unreplaced.

We then processed the calibrated data (``cal.fits'') files with a custom module that ensures all pixels flagged as ``UNRELIABLE\_FLAT'' or ``NO\_SAT\_CHECK'' in the data-quality (DQ) array are also flagged as ``DO\_NOT\_USE'' (following \citealt{Nisini2024b}). This module additionally identifies outlier pixels by examining flux differences between adjacent pixels along the spatial direction, in order to identify remnant artifacts such as warm pixels. Pixels exhibiting anomalously large flux differences were flagged as ``DO\_NOT\_USE'' and ``OUTLIER'' in the DQ array, and their science values were set to NaN. An additional outlier-detection procedure was performed by evaluating the flux distribution within local 5$\times$7-pixel regions, using sigma-clipped statistics to identify anomalously high- and low-flux pixels.

Finally, during the third and last stage of the pipeline, we applied an additional outlier-detection step (\texttt{outlier_detection}), using a threshold percentile of 99.8 and a kernel size of 33 pixels, to identify additional outliers based on the normalized minimum flux difference within the local kernel. The resulting data were then used to construct the spectral cubes with the \texttt{cube_build} step, adopting the \texttt{emsm} weighting method.

\subsection{JWST MIRI MRS}
\label{sec:obs_jwst_miri}

The MIRI-MRS data used in this work were taken as part of guaranteed time observations (GTO) program 1290 (PI: E.F. van Dishoeck) and already presented in \citet{vanGelder2024b,vanDishoeck2025,Francis2026}. The observations were taken with a 2-point dither pattern, and a dedicated background observation was taken for the Serpens sources to correct for telescope background and detector artifacts. The data were processed through the JWST calibration pipeline version 1.13.4 \citep{Bushouse2024} using the jwst\_1188.pmap reference of the JWST Calibration Reference Data System (CRDS; \citealt{Greenfield2016}). We refer to \citet{vanGelder2024b} for specific details of the calibration and data reduction.

\subsection{JWST NIRCAM}
\label{sec:obs_ALMA}

We use the JWST NIRCAM F210M, F360M, and F480M images from the Cycle 1 GO program 1611 (PI: Klaus M. Pontoppidan), and presented in \citet{Green2024}, to trace the NIR continuum. However, the F480M filter covers several CO fundamental  ($\Delta v$=1) lines, the \HtOtoOSnine, \HtonetooneSnine and \HtonetooneSten lines, while the F210M filter covers the \HtonetoOSone line.

\subsection{ALMA}
\label{sec:obs_ALMA}

We use ALMA archival data of the SMM3 source to probe the central disk and outflow cavities.
High angular resolution dust continuum Band 6 (1.3 mm) ALMA observations of SMM3 (for $0.14^{\prime\prime}\times0.09^{\prime\prime}$ beam size, and an \textit{rms} noise level of 0.24 mJy\,beam$^{-1}$) were obtained as part of program 2019.1.01792.S (PI: D. Mardones), and published in \citet{HsiehCH2024} under the ``eHOPS-apl-86'' target name. 
ALMA observations tracing the bipolar molecular outflow, and outflow cavity walls were presented in \citet{Tychoniec2021}. In the present work we use their \cotwotoone spectral line cube to trace the cold molecular phase of the entrained outflow.

\section{Observational Results}
\label{sec:results}

\subsection{Multi-wavelength view of the SMM3 core}
\label{sec:results_nircam_alma}

The SMM3 protostellar system exhibits the prototypical observational features of an embedded protostar (see Figure 1 of \citealt{vanDishoeck2025}). In the (sub)-millimeter regime, ALMA captures the cold and dense embedded disk with high angular resolution observations presented in \citep{HsiehCH2024}. With a spatial resolution of $\sim$\,50\,AU, the ALMA extended antenna configuration filters out the envelope material, such that these observations target the large embedded disk. We measure a disk radius of $\sim$\,320\,AU from the image plane, which is likely an upper limit given the most likely contamination by the flattened inner part of the infalling envelope material \citep{Maury2019,Tung2024}. The strong asymmetry seen in the disk emission supports this suggestion. 

Further, ALMA molecular line observations probe the outflowing gas entrained throughout outflow cavities, for which velocity-shifted CO and SiO emission lines are usually used. SMM3 exhibits low-velocity line-of-sight (LOS) velocities of $\pm$\,10 km\,s$^{-1}$ (not corrected for inclination) within a conical bipolar molecular outflow.
These low LOS velocities are consistent with a relatively inclined disk, where the outflow is close to the plane of the sky. Knots of faster molecular gas at $\pm$\,30-40 km\,s$^{-1}$ are detected at $\sim$\,5000\,AU from the central protostar \citep{Tychoniec2021}. Additionally, these recent ALMA observations unveil another point-like source at 430\,AU to the South-West of the main source. The protostellar nature of this millimeter emission is not confirmed, since no detected outflow is detected with it.

\begin{figure*}[!tbh]
\centering
\subfigure{\includegraphics[scale=0.285,clip,trim= 3.5cm 0.0cm 5cm 0.0cm]{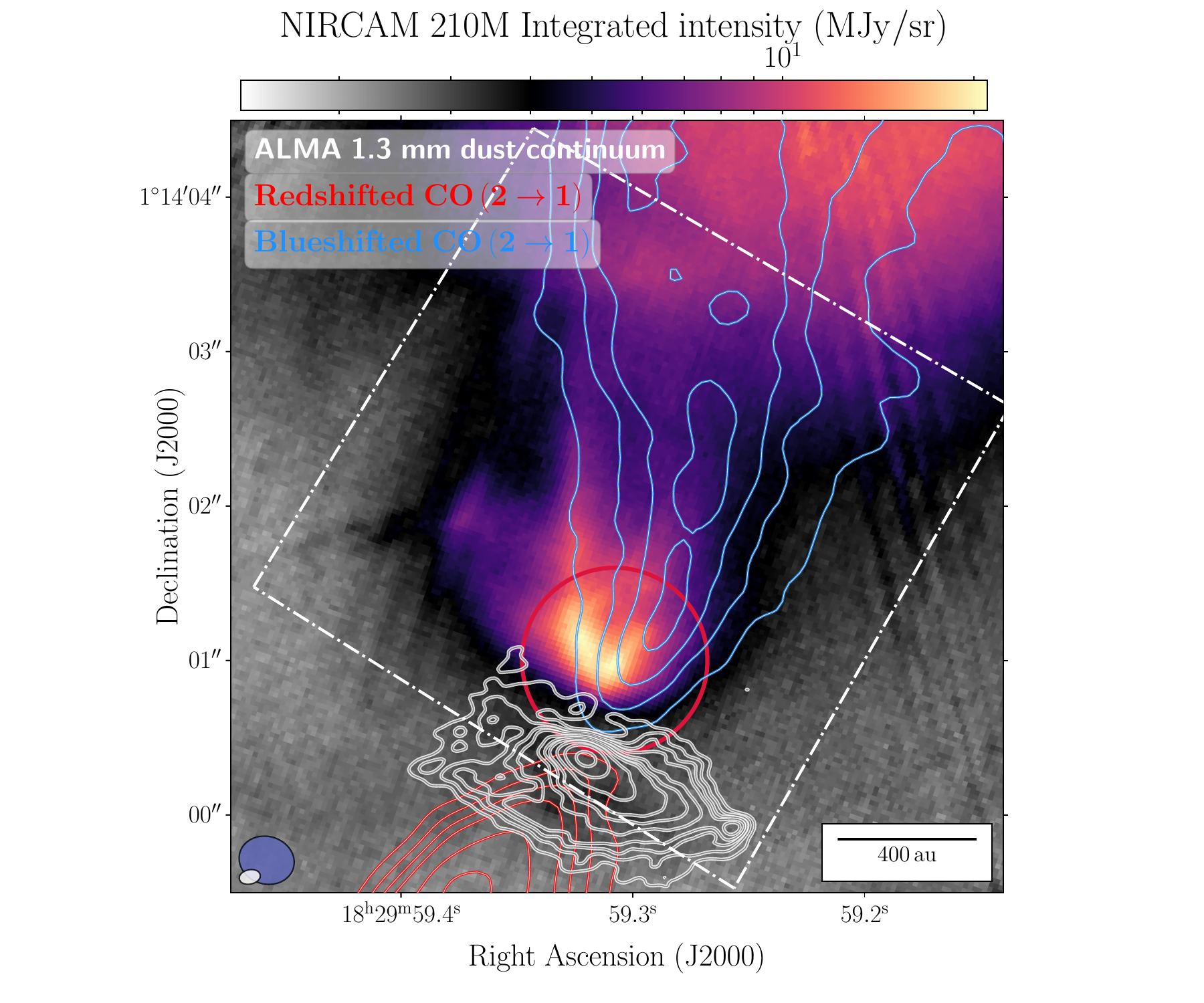}}
\subfigure{\includegraphics[scale=0.285,clip,trim= 5.6cm 0.0cm 5cm 0.0cm]{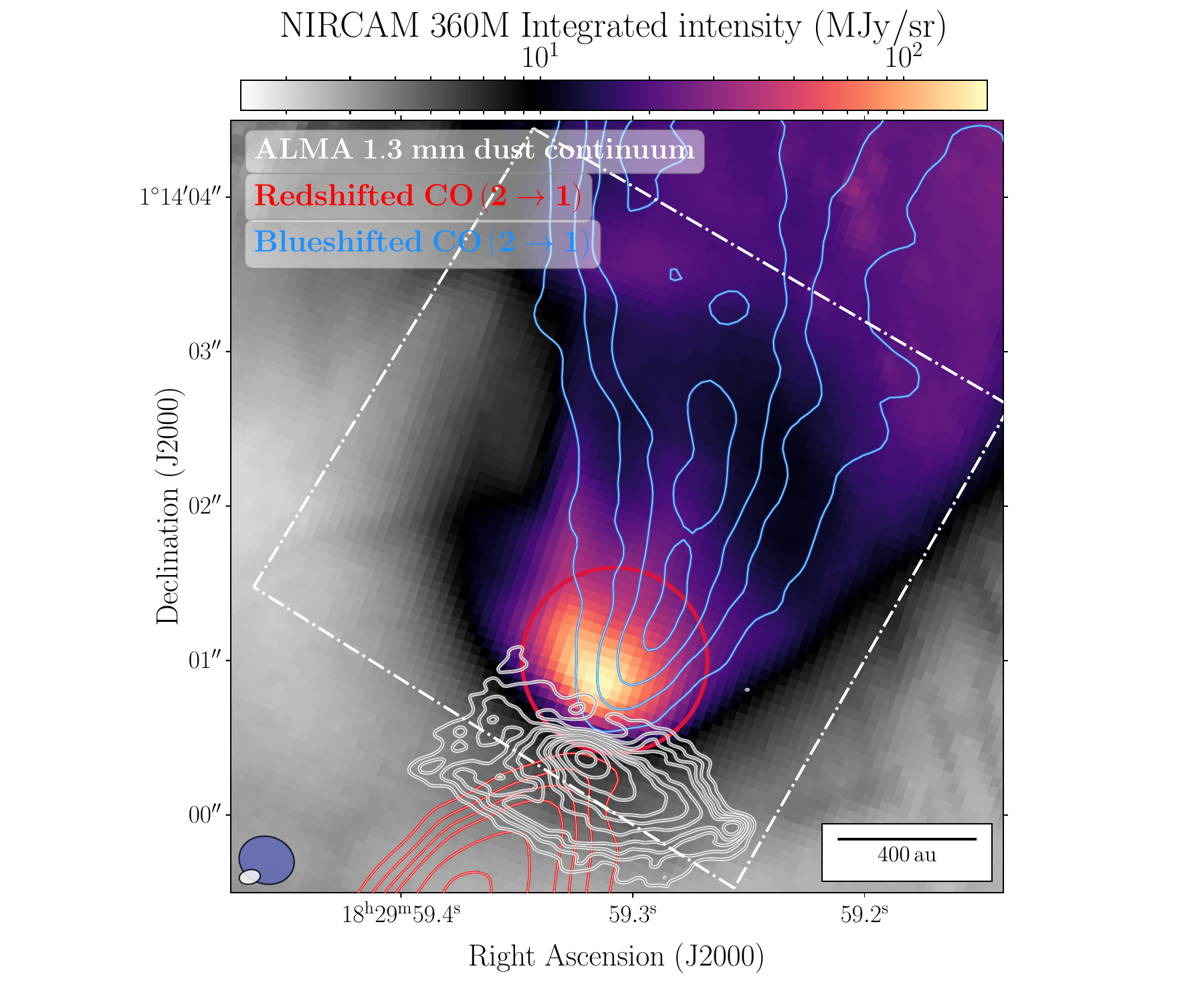}}
\subfigure{\includegraphics[scale=0.285,clip,trim= 5.6cm 0.0cm 5cm 0.0cm]{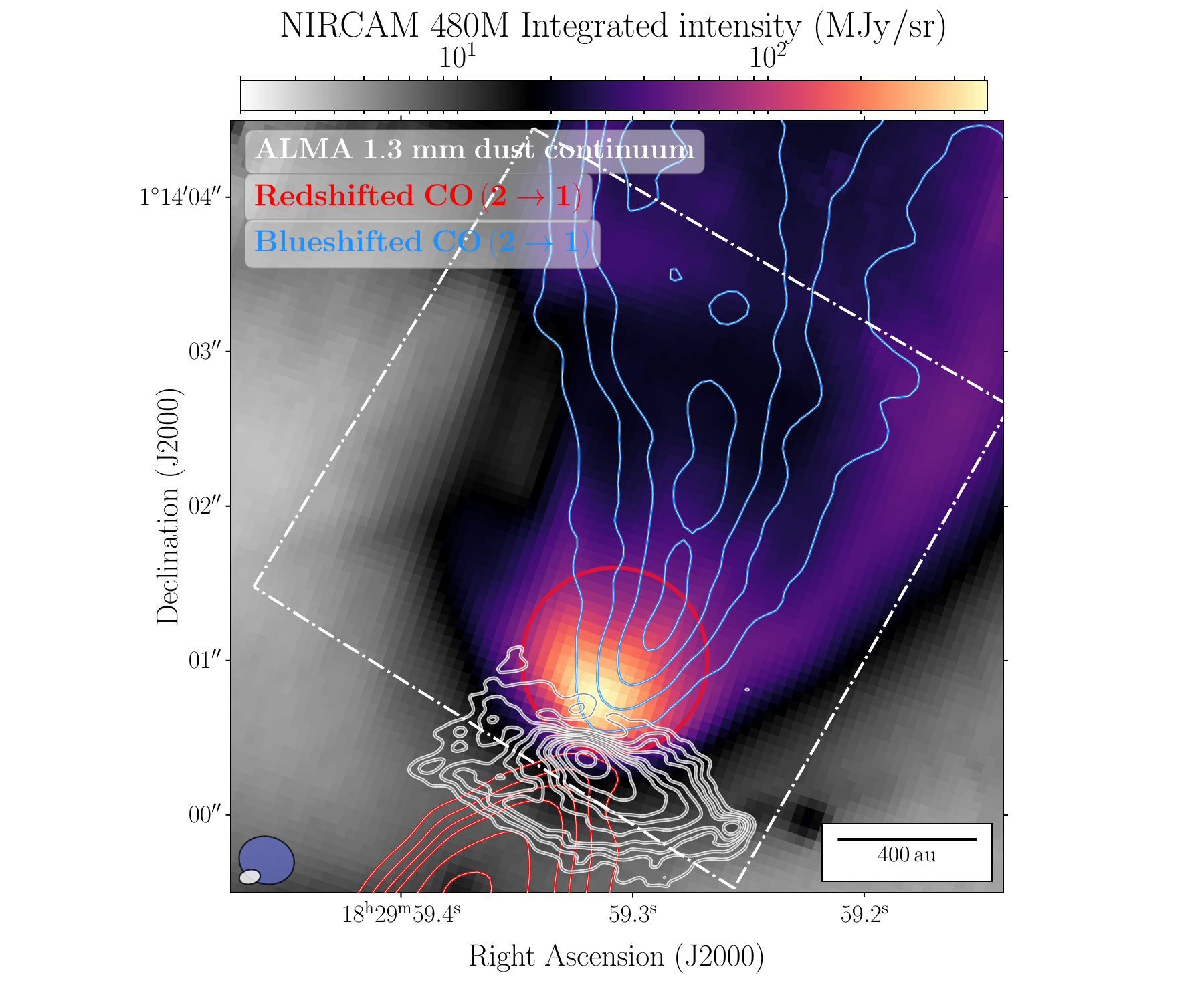}}
\vspace{-0.3cm}
\caption{\small NIR view of the SMM3 protostellar core. In each panel, the color scale corresponds to the JWST NIRCAM images centered on SMM3, taken with the F210M, F360M, and F480M filters (JWST observations presented in \citealt{Green2024}).
The gray contours, which are tracing the 1.3 mm dust continuum emission, are 3, 5, 7, 9, 13, 17, 21, 30, 44, 74, 128 $\times$ the rms noise $\sigma_I$ of the Stokes $I$ map, where $\sigma_I$ = 0.24 mJy beam$^{-1}$ (ALMA observations presented in \citealt{HsiehCH2024}).
The blue and red contours trace the moment 0 map of the blueshifted (by integrating emission from -50 to 3 km\,s$^{-1}$) and redshifted (by integrating emission from 12 to 51 km\,s$^{-1}$) \cotwotoone map (ALMA observations presented in \citealt{Tychoniec2021}).
In the bottom left corner of each panel, the ellipses represent the beam resolution element of the ALMA observations: gray for the dust continuum and blue for the CO emission line.
The dashed-line white square corresponds to the coverage of the JWST NIRSpec IFU data presented in this work. 
The red circle shows the aperture used to extract the spectrum displayed in Figure \ref{fig:spec_source}.
One of the JWST PSF arms coming from a bright IR source located at $\sim\,5^{\prime\prime}$ North of SMM3 can be seen in the F210M and F360M NIRCAM maps to the North-West of SMM3.
}
\label{fig:nircam_alma_images}
\end{figure*}

We present the ALMA millimeter observations of the disk and CO bipolar outflow in the Figure \ref{fig:nircam_alma_images}, where the gray contours correspond to the 1.3 mm dust continuum emission, and the blue and red contours trace the moment 0 map of the blueshifted and redshifted \cotwotoone emission. These contours lie on top of the NIR images of the source taken by NIRCAM with the F210M, F360M, and F480M filters. We clearly identify the blueshifted outflow cavity, with a likely strong contribution of \Ht lines in the NIRCAM maps. While much fainter, the redshifted outflow cavity is also detected in the NIRCAM maps \citep{Green2024}. We note that the IR continuum peak moves closer to the millimeter peak with increasing wavelength, suggesting the dominance of scattered light in the NIR escaping throughout the blueshifted outflow inner cavity, although lower extinction at longer wavelengths can also contribute to this effect.
The scattered light cavity also grows in width with wavelength, getting broader than the CO outflow extent.
We also see in the NIRCAM maps one of the JWST PSF arms coming from a bright IR source $\sim\,5^{\prime\prime}$ North of SMM3.

\subsection{NIR Spectral analysis}
\label{sec:results_spectra_on_source}

\begin{figure*}[!tbh]
\centering
\includegraphics[scale=0.475,clip,trim= 0.2cm 0.2cm 0.2cm 1cm]{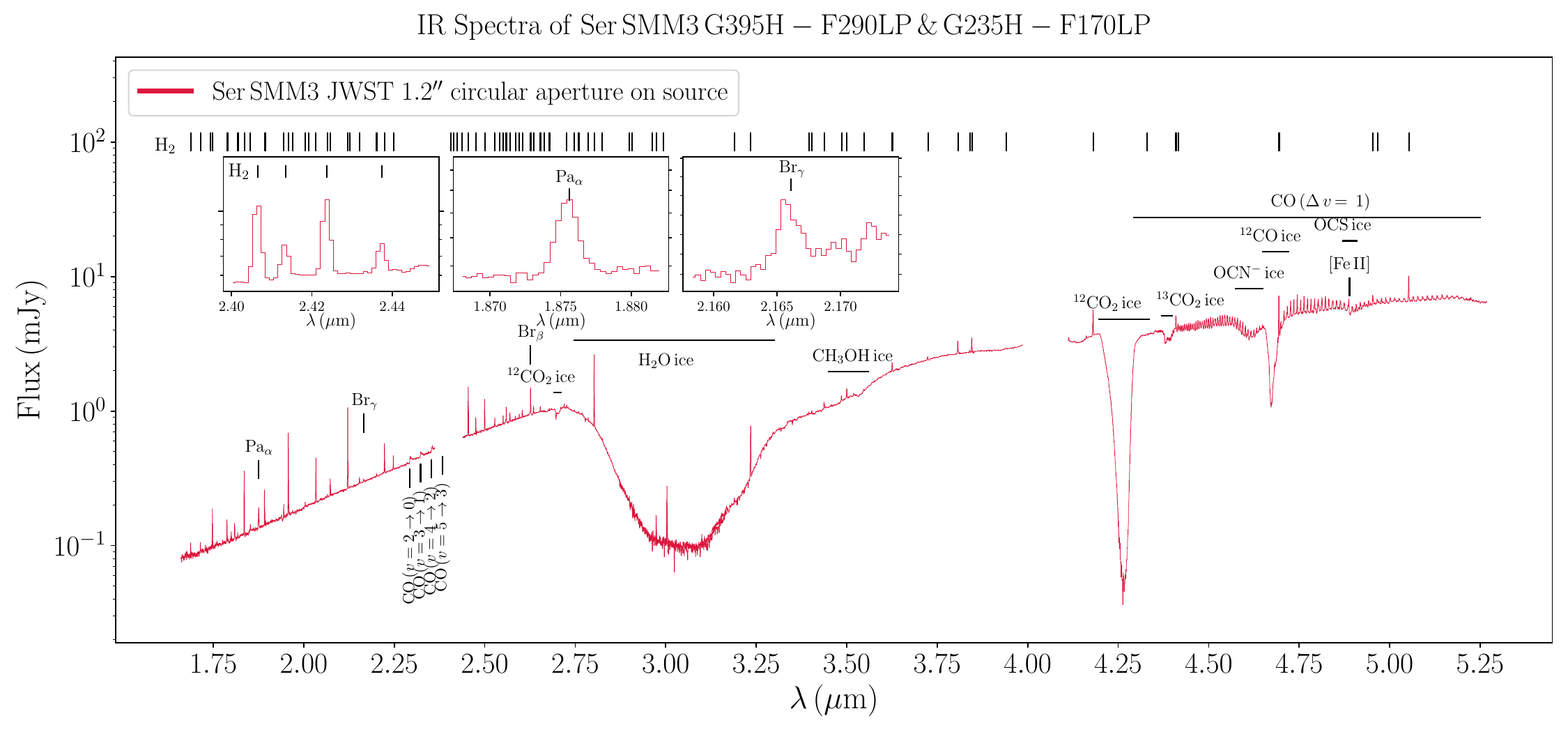}

\vspace{-0.15cm}
\caption{\small Spectrum extracted toward the IR continuum peak of SMM3, from the F170LP/G235H, F170LP/G235M, and G395H/F290LP NIRSpec IFU observations. 
The main spectrum has been extracted from the G235H and G395H observations, using a fixed aperture radius of 0.6$^{\prime\prime}$. The subpanels represent the spectra extracted from the G235M grating filling the gap between 2.4 $\mu$m and 2.45 $\mu$m of the G235H grating, and zooms toward the \Paalpha and \Brgamma lines observed with G235H grating. 
We outline the main ice absorption features on top of the main spectrum, and all other spectral emission features corresponding to \Ht, \Brbeta, and CO overtone ($\Delta v = 2$) emission lines. The spectrum shown in this figure are not extinction corrected.}
\label{fig:spec_source}
\end{figure*}

In Figure \ref{fig:spec_source}, we present the NIR spectrum of SMM3 extracted from a 0.6$^{\prime\prime}$ radius aperture on the NIR peak (the aperture location is shown with a red circle in Figure \ref{fig:nircam_alma_images}) from the G235H/F170LP, G235M/F170LP, and G395H/F290LP NIRSpec IFU observations. SMM3 exhibits a typical NIR spectrum of an embedded protostar, with a high level of extinction and strong ice absorption features caused by the foreground cold protostellar envelope. In particular, the sharp ice absorption features of pure $^{12}$CO$_2$ and $^{13}$CO$_2$, observed at 2.697,$\mu$m and 4.38,$\mu$m, respectively, indicate that ice segregation has occurred in this source, most likely as a result of past protostellar heating events \citep{Brunken2024,Brunken2025}. We note that we do not detect photospheric absorption lines in the continuum.

We focus in this study on the analysis of the numerous gas phase emission lines, that trace different phases of the outflow and hot inner regions, toward the circumstellar disk. From this spectrum extracted on the NIR source, we find that about $\sim$ 55 \Ht lines, CO overtone bands ($\Delta\,v\,=2$), CO fundamental lines ($\Delta\,v\,=1$), one clear \FeII line (at 4.889 $\mu$m, that has an excitation temperature of the upper level of 3496\,K), and three \HI emission lines (\ie \Brgamma, \Paalpha, and \Brbeta), all are detected in emission. We also report the detection of the \FeII line at 1.810 $\mu$m, and a tentative detection of the \FeII line at 1.954 $\mu$m. Appendix \ref{app:scheme_SMM3} presents a schematic view of the SMM3 system, with all the components detected and identified in the NIR and sub-mm observations.

\subsection{Blueshifted jet/outflow system}
\label{sec:results_jet}

We focus in this subsection on the analysis of the gas phase emission lines that primarily emanate from the Northern outflow cavity, \ie within the blueshifted jet/outflow system. Indeed, the \Ht, CO fundamental lines ($\Delta\,v\,=1$), and \FeII lines all exhibit a morphology associated with the blueshifted cavity, based on their emission maps, and velocity information.

We extract the emission line in each pixel by successively subtracting the local continuum computed from a third-order polynomial fit to the 5$\,\sigma$ sigma-clipped and smoothed local spectrum, and fit the obtained spectrum with a Gaussian profile. We propagate the uncertainty values from the pipeline into the \texttt{curve_fit} routine of the \texttt{scipy} python package to derive the uncertainty of the fitted line profile parameters, i.e., amplitude, FWHM, and velocity shift. We require a signal-to-noise ratio (S/N) of the line emission peak to be $\geq\,$10. The integrated flux is then calculated from the best parameters of the Gaussian fits. When multiple lines are blended with one another, like the \FeNS line at 4.89\,$\mu$m and the CO 1$\rightarrow$0 P(23) for example, we perform a multiple Gaussian fitting in every pixel.

\subsubsection{Emission line maps}
\label{sec:results_jet_maps}

\begin{figure*}[!tbh]
\centering
\subfigure{\includegraphics[scale=0.285,clip,trim= 3.5cm 0.0cm 5cm 0.0cm]{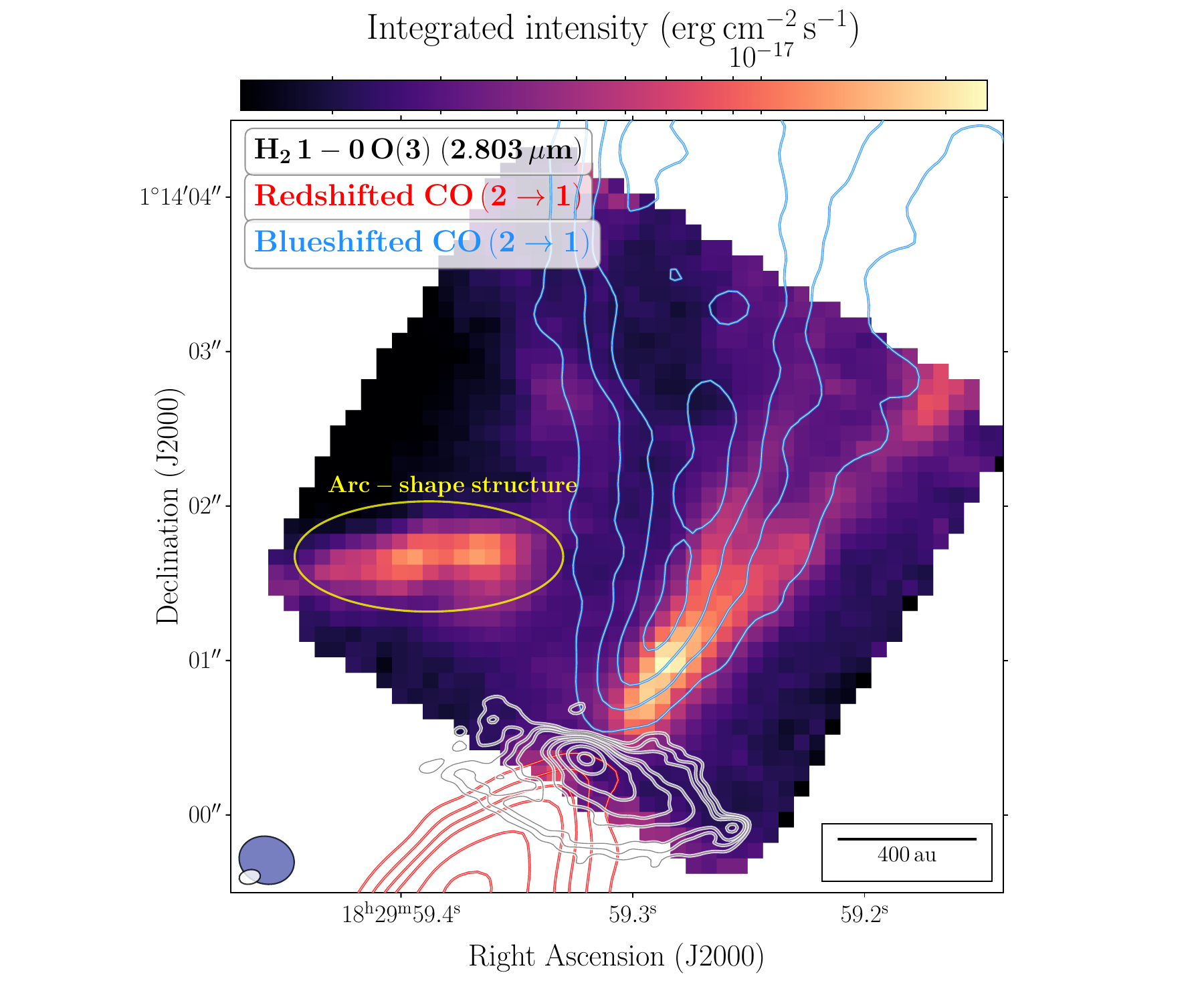}}
\subfigure{\includegraphics[scale=0.285,clip,trim= 5.6cm 0.0cm 5cm 0.0cm]{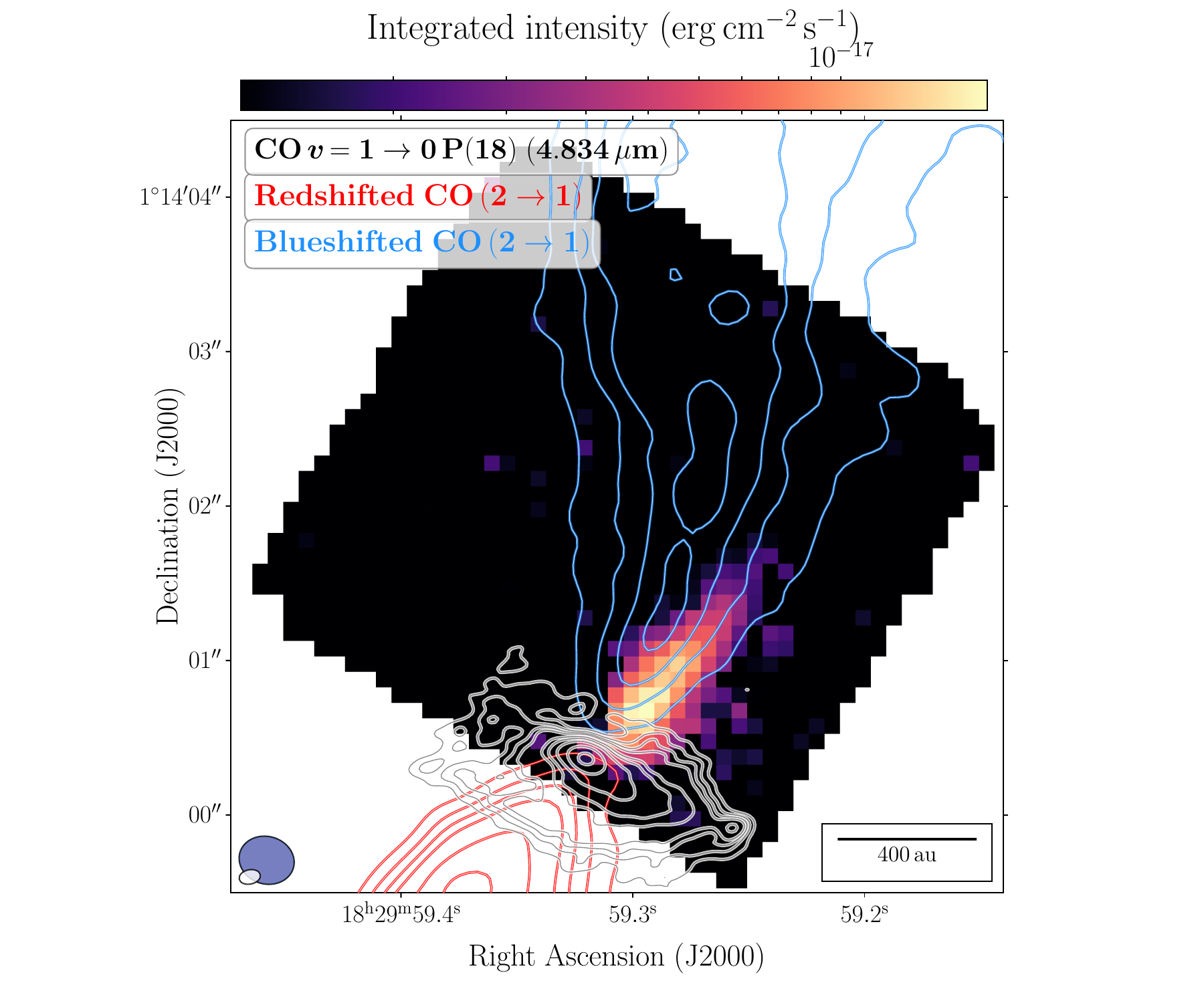}}
\subfigure{\includegraphics[scale=0.285,clip,trim= 5.6cm 0.0cm 5cm 0.0cm]{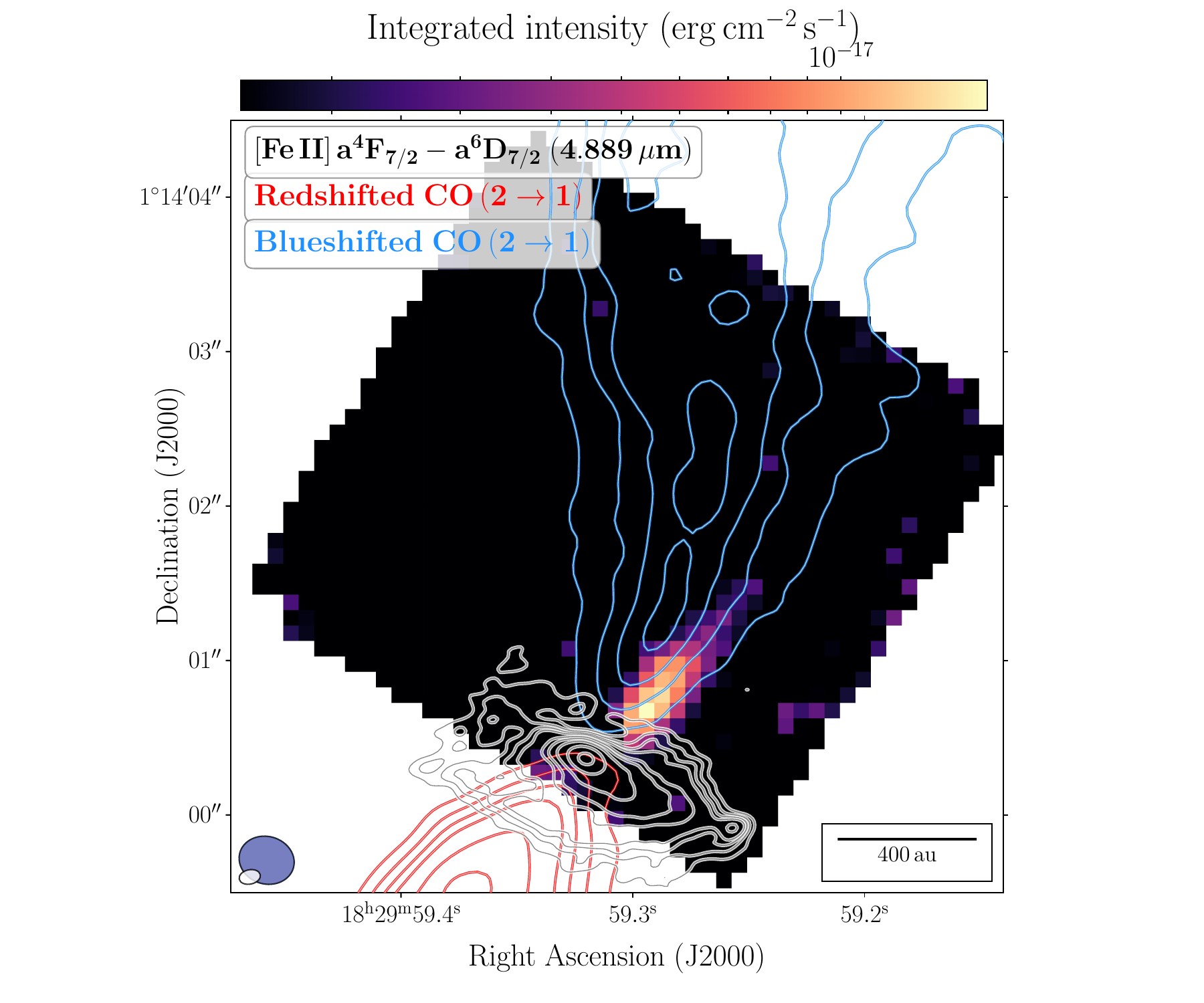}}
\vspace{-0.3cm}
\caption{\small Emission line maps extracted from the NIRSpec IFU data of SMM3. From left to right are shown \HtonetoOOthree, CO 1$\rightarrow$0 P(18), and \FeNS. The jet-like nature of these emission lines is clearly seen. 
The \Ht emission toward the SMM3 blueshifted jet exhibits a ``V''-shape structure.
\Ht emission is also seen toward the East of SMM3 that is not attributed to continuum or any other molecular emission. This is highlighted by the yellow ellipse and labeled as the ``arc-shaped structure''. The gray, blue, and red contours trace the ALMA 1.3 mm dust continuum and \cotwotoone emission (see Figure \ref{fig:nircam_alma_images} for details).
In the bottom left corner of each panel, the ellipses represent the beam resolution element of the ALMA observations: gray for the dust continuum and blue for the CO emission line.
The spatial stratification of the jet is clearly seen, with the \FeII jet exhibiting the highest collimation, surrounded by the CO fundamental emission, and then the \Ht emission, which is the least collimated of the jet tracer.}
\label{fig:emission_line_maps}
\end{figure*}

We present in Figure \ref{fig:emission_line_maps} the emission line maps of the
\HtonetoOOthree (at 2.80\,$\mu$m), CO 1$\rightarrow$0 P(18) (at 4.83\,$\mu$m), and \FeNS (at 4.89\,$\mu$m) spectral lines, obtained from the line(s) fitting performed on the local continuum-subtracted spectrum.
The \Ht emission exhibits a ``V''-shape like structure that originates close to the ALMA dust continuum emission peak and extends until the edge of the IFU. Faint \Ht emission is seen all over the IFU coverage except to the North-East. The NIRSpec \Ht emission appears more collimated than the \Ht low-$J$ pure rotational lines presented in \citet{vanDishoeck2025} suggesting these latter lines trace more of the colder outflow surrounding this ``V''-shape structure, although the JWST PSF in the MIR is also notably larger than at NIRSpec wavelengths.
Additionally, a clear arc-shaped like \Ht emission is seen, where no other molecular and atomic tracers, or continuum are detected. This is further discussed in Appendix \ref{app:H2_east}. 
The CO 1$\rightarrow$0 P(18) line exhibits a pristine collimated structure with the same orientation as the \Ht feature, although its emission is more collimated.
Finally, the \FeNS line exhibits an aligned, and even more collimated structure, compared to the NIRSpec CO emission.

We notice that the NIR \Ht, CO fundamental, and \FeII jet emission seem to be located preferentially toward one side of the cavity traced by the millimeter \cotwotoone emission, which can indicate a precession in the jet (see Appendix \ref{app:large_scale_outflow}).
Specifically, the NIRCam F210M map presented by \citet{Green2024} reveals large-scale structures (\ie, at distances of $\gtrsim 5000$\,AU from the protostar) along the SMM3 blueshifted cavity. These structures, which most likely arise from \Ht emission tracing shocked gas, appear to exhibit a spatially periodic pattern that alternates from one side of the cavity to the other. 

\begin{figure*}[!tbh]
\centering
\subfigure{\includegraphics[scale=0.28,clip,trim=0.0cm 0.0cm 0.2cm 0.0cm]{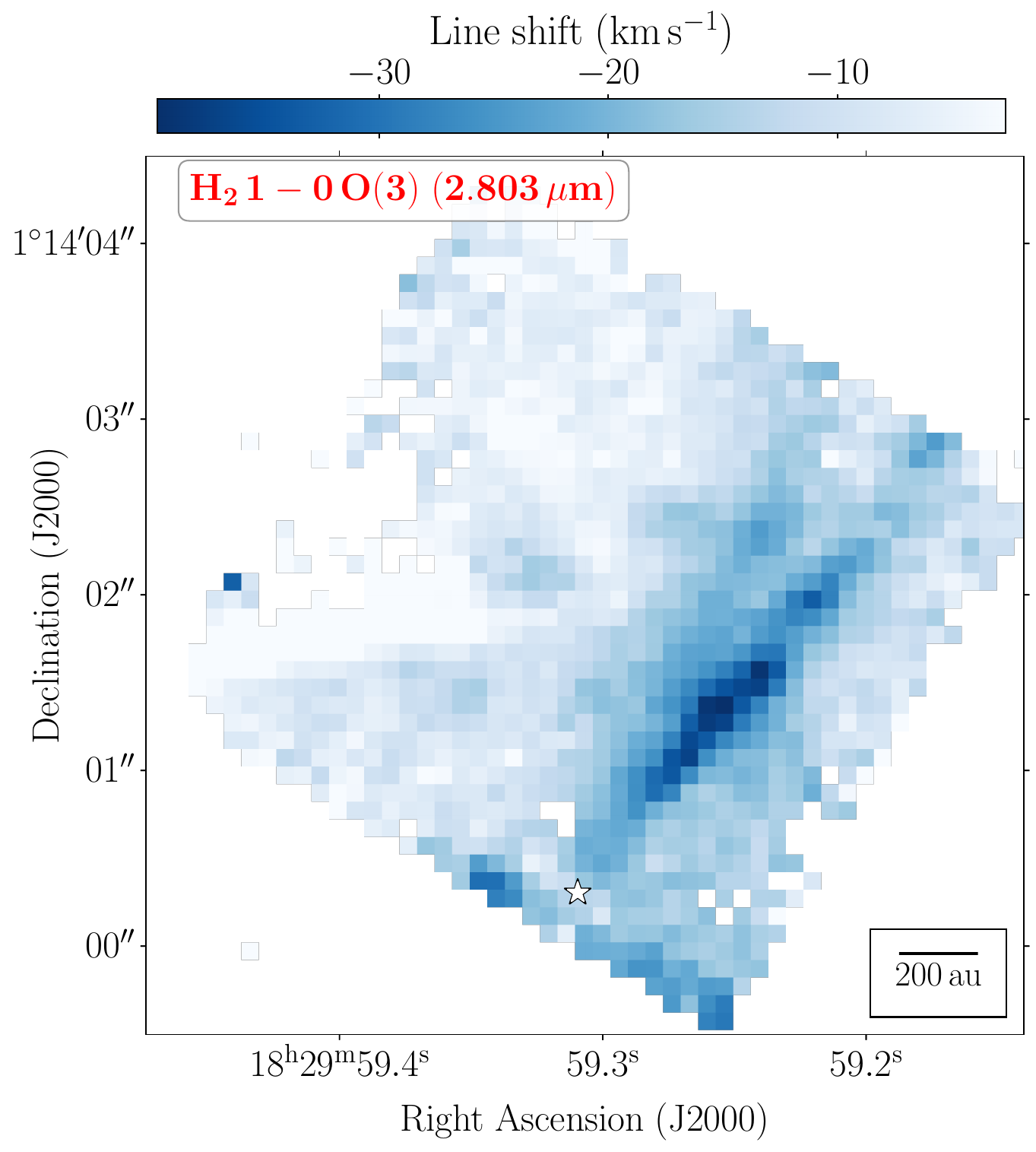}}
\subfigure{\includegraphics[scale=0.28,clip,trim=3.0cm 0.0cm 0.2cm 0.0cm]{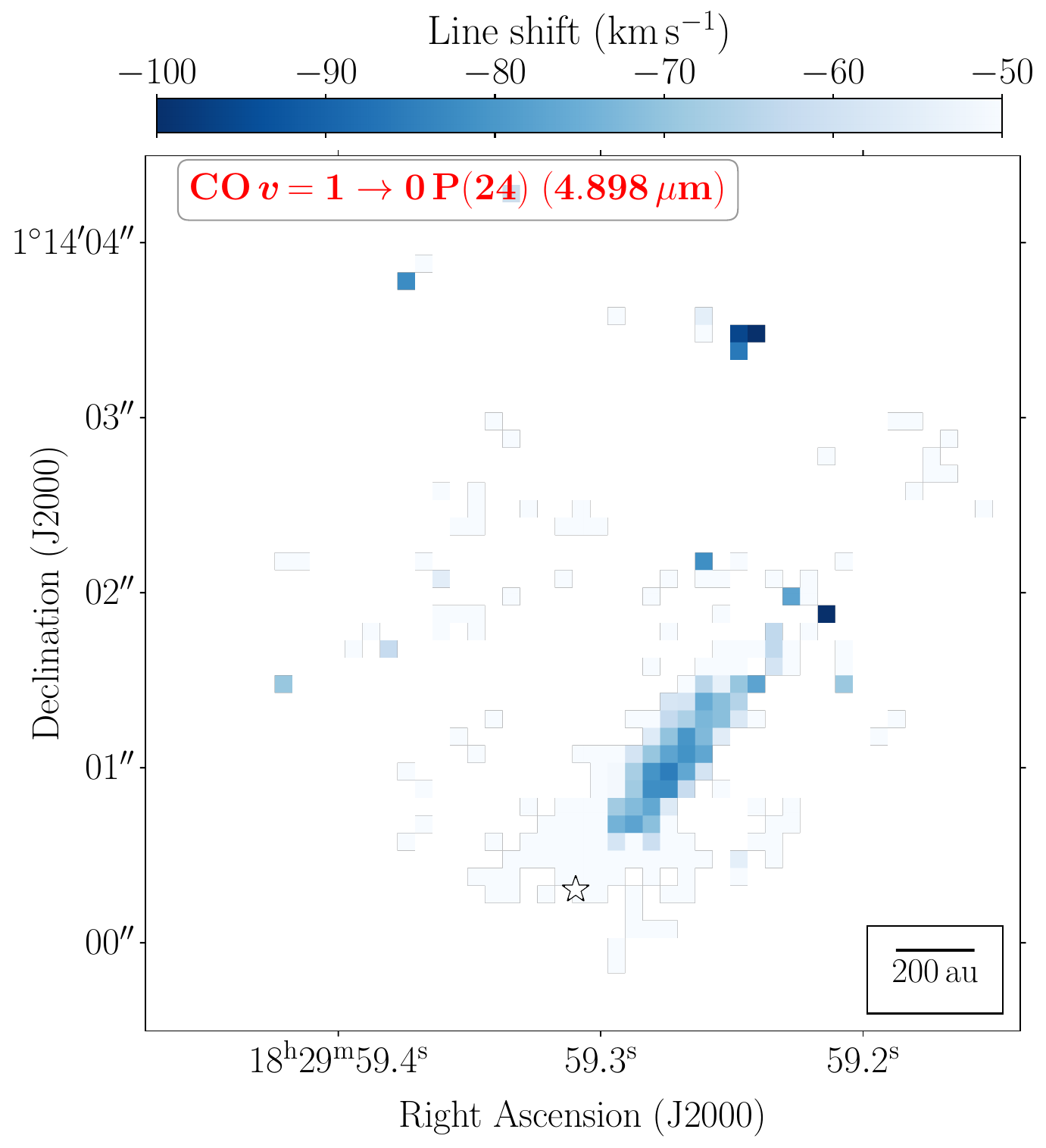}}
\subfigure{\includegraphics[scale=0.28,clip,trim=3.0cm 0.0cm 0.2cm 0.0cm]{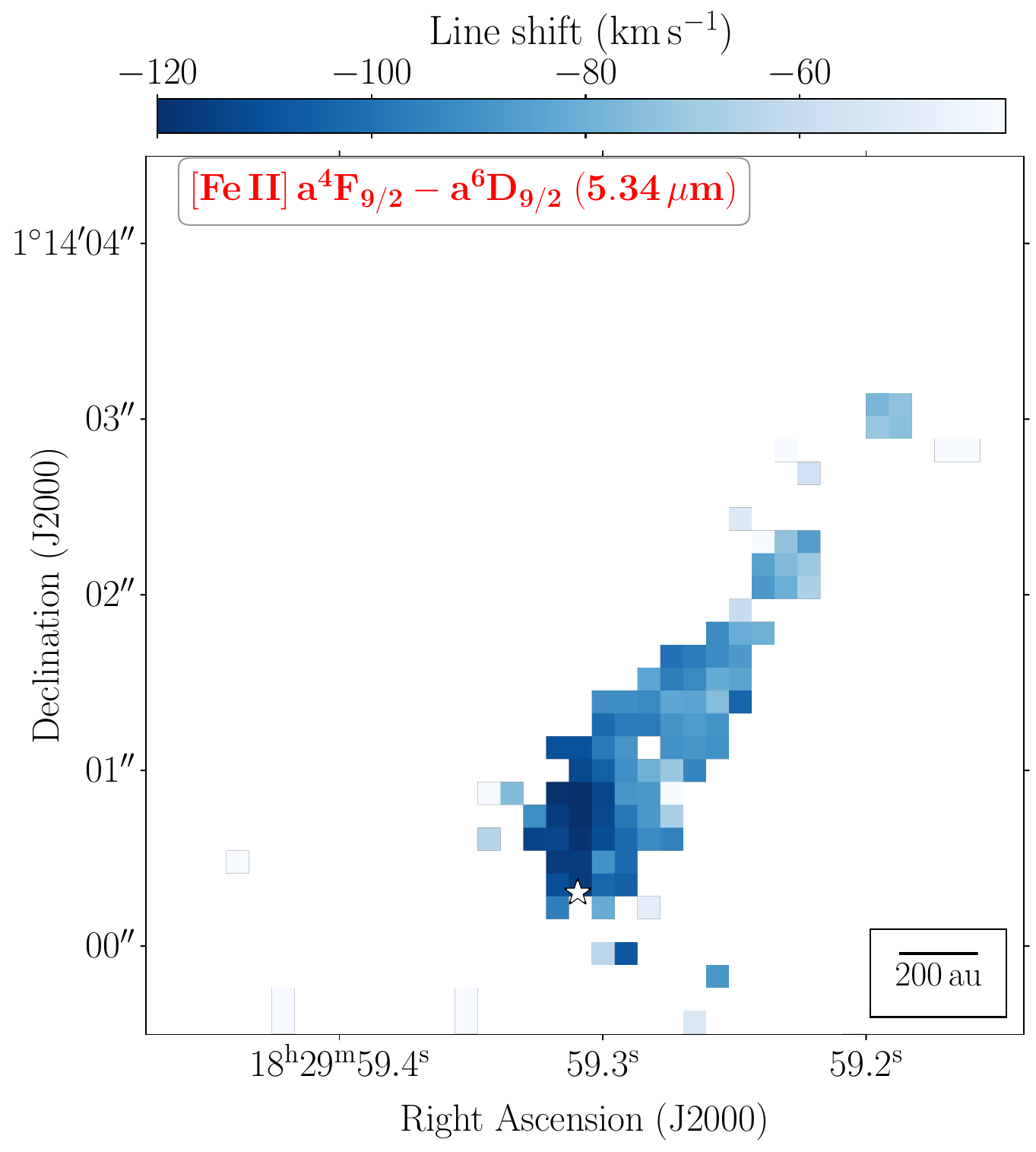}}
\vspace{-0.3cm}
\caption{\small Velocity shift maps of the \HtonetoOOthree, CO 1$\rightarrow$0 P(24), and \FeMIRI lines, whose emission maps are shown in Figure \ref{fig:emission_line_maps} for the \Ht and CO lines. The velocities have been corrected for the systemic velocity of the SMM3 core (\ie 7.75 km\,s$^{-1}$). 
The velocity stratification of the jet is clearly seen, with the $\rm [Fe\,{\small II}]$ jet exhibiting the highest velocity, surrounded by the CO fundamental emission, and then the \Ht emission, which is the slowest.}
\label{fig:line_shift_maps}
\end{figure*}

Figure \ref{fig:line_shift_maps} presents maps of LOS velocity shifts with respect to the systemic velocity of the SMM3 core obtained from the Gaussian fits' centroid of the \HtonetoOOthree, CO 1$\rightarrow$0 P(24) (de-blended from the CO 2$\rightarrow$1 P(18) line), and \FeMIRI (at 5.34\,$\mu$m) spectral lines. We note that the \FeII line used here is from the MIRI CH1-short observations of SMM3 \citep{vanDishoeck2025}. We chose this line because the NIRSpec \FeII line of Figure \ref{fig:emission_line_maps} lies among a forest of faint CO fundamental emission lines, which can affect the precision of the line velocity shift determination. \HtonetoOOthree is shifted by values between $\sim-40\,$ and $\sim-20\,$km\,s$^{-1}$ from the systemic velocity of the SMM3 core (\ie 7.75 km\,s$^{-1}$), CO 1$\rightarrow$0 P(24) by $\sim-$70 to $-60\,$km\,s$^{-1}$, and \FeII by $\sim-110\,$km\,s$^{-1}$. These velocities values (still uncorrected for the jet inclination with respect to the LOS) confirm that the gas probed by the \Ht, CO, and \FeII transitions belongs to the high velocity jet ejected by the SMM3 protostar. 
Figures \ref{fig:emission_line_maps} and \ref{fig:line_shift_maps} thus suggest the jet system as traced by the \Ht, CO ($\Delta\,v\,=\,1$), and \FeII emission lines is stratified both in location and velocity with the lower velocities being wider (\Ht) and the higher velocities being more collimated (\FeII). 

Outside the jet opening angle, the \Ht emission extends farther and shows smaller velocity shifts, ranging from $\sim-$15 to $\sim-$10 km\,s$^{-1}$ with respect to the protostar. We also notice an asymmetry in the velocity shift of the collimated \Ht jet by $\sim 5-10$ km\,s$^{-1}$ across the jet, the Western side being the fastest.
This strongly suggests that the offset with respect to the millimeter CO cavity indicates either a movement of the jet with time, or an asymmetry within the cavity itself (see Section \ref{sec:disc_ejection_theories} and Appendix \ref{app:large_scale_outflow}).

\subsubsection{Stratification in collimation and velocity of the SMM3 blueshifted NIR jet}
\label{sec:results_jet_collimation}

\begin{figure*}[!tbh]
\centering
\includegraphics[scale=0.55,clip,trim= 0.0cm 0.0cm 0.0cm 0.0cm]{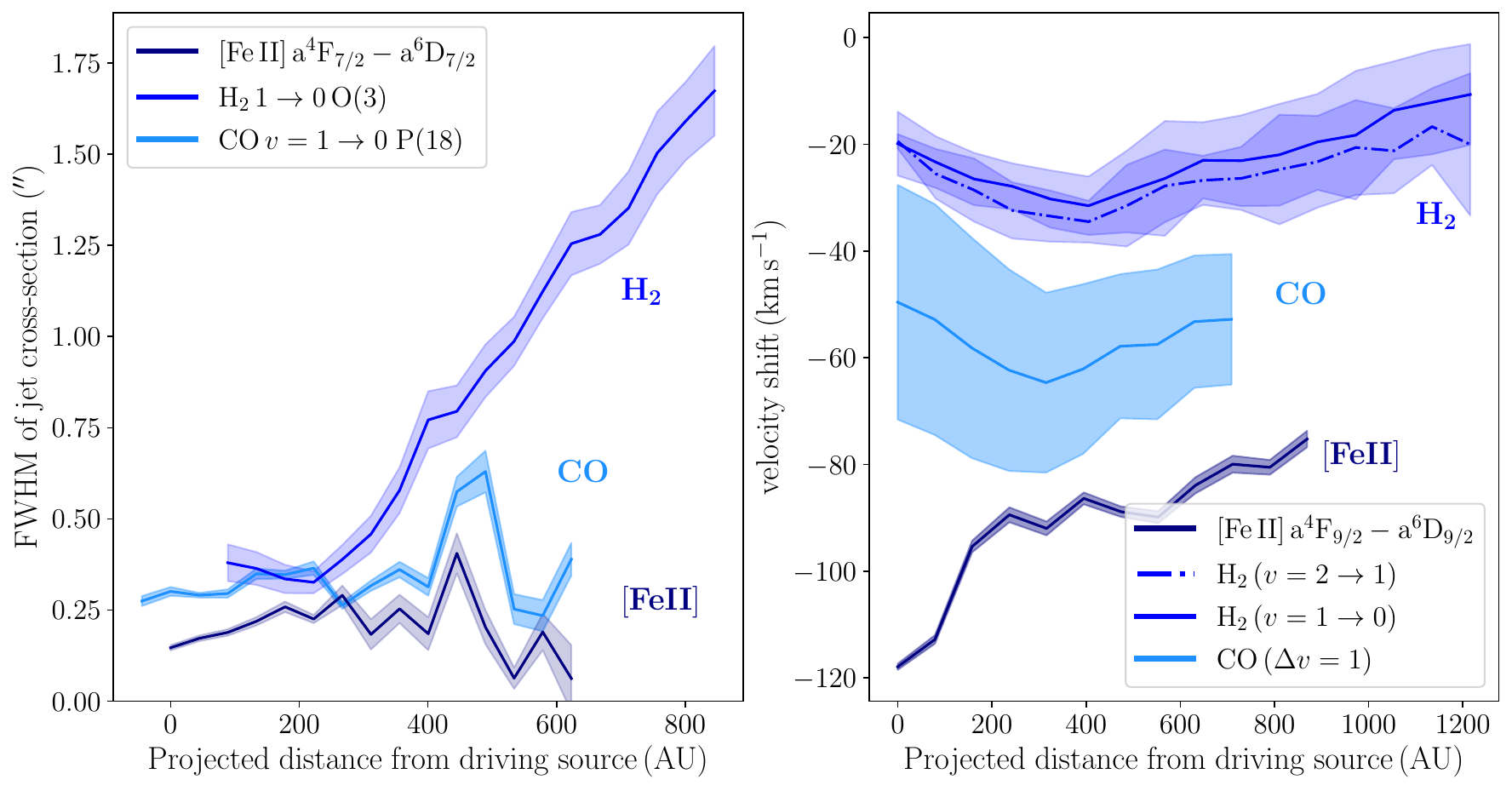}
\vspace{-0.3cm}
\caption{\small Characteristics of the NIR lines tracing the blueshifted jet of SMM3. 
\textit{Left panel:} FWHM of the jet cross-sections calculated from the line emission maps of the \HtonetoOOthree (2.8025 $\mu$m; blue lines), CO 1$\rightarrow$0 P(18) (4.8336 $\mu$m; light blue line), and \FeNS (4.8891 $\mu$m; dark blue line) spectral lines, as a function of the projected distance from the SMM3 protostar. The cross-sections are deconvolved from JWST's PSFs.
\textit{Right panel:} LOS velocity shift of the \Ht, CO and \FeII emission lines plotted as a function of the projected distance from the SMM3 protostar. We show the mean velocity of the detected \Ht ($v\,=\,1\rightarrow0$) lines (solid blue), \Ht ($v\,=\,2\rightarrow1$) lines (dot-dashed blue), CO ($\Delta\,v\,=1$) lines (light blue), and a single \FeII line (\ie \FeMIRI, in dark blue). These velocities are calculated with respect to the systemic velocity of the SMM3 core, and are not corrected for the inclination of the jet. \Ht exhibits a weaker collimation than CO, that is wider than \FeII. Similarly, \Ht is the slowest and the \FeII the fastest gas, while the velocity of the CO gas lies in between. In both panels, the shaded area represent the uncertainty of the plotted quantities.
}
\label{fig:jet_vel_width}
\end{figure*}

To quantify further the stratification exposed above, we now measure the cross-sections and velocity along the jet for each of the three phases we previously identified with the \Ht, CO, and \FeII emission lines. We start by determining the position angle (PA) of the SMM3 blueshifted jet in the plane-of-the-sky (POS), using the CO 1$\rightarrow$0 P(18) emission line map. For a given map rotation angle, we extract the emission across horizontal cross-sections taken along a range of distance from the SMM3 protostar in the rotated image. Each cross-section is fit with a 1D Gaussian, from which we retain the position and broadening. The PA of the SMM3 jet is found by minimizing the standard deviation calculated among the set of positions values of all the 1D Gaussians obtained for a given PA. We find the PA of the SMM3 jet is $-38.5^{+0.4} _{-1.2}$$^\circ$ East of North, whose uncertainty was obtained using a bootstrap method. We then rotate the image by this PA to compute the FWHM of the cross-sections orthogonal to the jet axis in the \HtonetoOOthree, CO 1$\rightarrow$0 P(18), and \FeNS emission line maps, as a function of distance from the SMM3 protostar. 
Finally, the respective FWHM of the JWST NIRSpec PSFs (taken from \citealt{DEugenio2024}) are subtracted in quadrature from these cross-sections measurements.
The obtained FWHM are shown in the left panel of Figure \ref{fig:jet_vel_width}. The CO and \FeII emission width are constant along the jet, with \FeII being clearly more collimated with a typical width of $\sim100\,$AU. The width of the \Ht emission increases with distance from the SMM3 protostar, hence the ``V''-shape like structure identified earlier. \Ht and CO share a similar level of collimation toward the first $\sim$200 AU, and past this point \Ht is less collimated than the CO. Fitting a linear function to the evolution of the FWHMs of the cross-sections along the jet, 
we compute opening angles of $40.4\pm 1.9^{\circ}$, $4.2\pm 3^{\circ}$ from the slopes of these functions for these \Ht and CO lines, respectively, while no slope fit converges for the \FeII line.

We then compare the LOS velocity shifts of these three different tracers. The extraction of all the detected \Ht lines along the jet is developed in Appendix \ref{app:H2_jet}. We average the velocities of the \Ht $v\,=\,1\rightarrow0$ and $v\,=\,2\rightarrow1$ transitions together. While this difference lies within the uncertainties, the mean velocity of the $v\,=\,2\rightarrow1$ transitions are systematically faster than that of the $v\,=\,1\rightarrow0$ transitions by $\sim$5 km\,s$^{-1}$. The mean \Ht$v\,=\,1\rightarrow0$ velocities initially slowly accelerate down to $-35$ km\,s$^{-1}$ with respect to the systemic velocity of the SMM3 core at 400 AU from the protostar, and then slow down to $-20$ km\,s$^{-1}$ at 1000 AU from the protostar. We note that the velocity shifts of the NIRSpec and MIRI pure-rotational lines (\ie $v\,=\,0\rightarrow0$ transitions) have slightly lower velocity shifts of $-20$ km\,s$^{-1}$ (although with larger uncertainty as for the MIRI lines due to lower S/N than our NIRSpec data).
The extraction of the CO ($\Delta v\,=\,1$) lines is done in a similar way to \citet{LeGouellec2025} and is presented in Appendix \ref{app:CO_jet}. The mean value of the CO lines LOS velocity shifts is $\sim-55\,$km\,s$^{-1}$ and is constant with distance along the jet (the large uncertainties due to line blending preclude better precision).  
Finally, we extract the \FeMIRI line with a set of apertures along the jet and also derive its velocity shift (the details on the extraction of the atomic species is presented in Appendix \ref{app:atomic_jet}). The \FeII velocity difference with respect to the SMM3 protostar slows down with increasing distance from it, with velocity shift values evolving from $\sim-120$ to $-80$ km\,s$^{-1}$. These velocities are reported in the right panel of Figure \ref{fig:jet_vel_width}. From the two panels of this Figure we thus conclude that the gas phases probed by the \Ht, CO, and \FeII lines are successively faster, in addition to being more collimated. The jet of SMM3 thus consists of a stratified medium whose different layers are successively traced by different NIR tracers of different velocity and level of collimation across the jet propagation axis.

\subsubsection{Constraining the dynamics of the multi-phase ejected material}
\label{sec:results_jet_energetics}

We now constrain the dynamics of this multi-phase ejected material of the blueshifted jet, by computing both the mass ejection rate $\dot{M}_{\textrm{jet}}$, and the jet force (or momentum flux) $F_{\textrm{jet}}$ (multiplying $\dot{M}_{\textrm{jet}}$ by the gas velocity of the corresponding gas phase). Given the velocities measured in Section \ref{sec:results_jet_collimation} of the different NIR lines tracing the blueshifted material, we will consider they belong to the ejected jet, while we will also analyze the ALMA CO data to measure the dynamics of the colder, outflowing entrained gas. Before computing these quantities, we must correct for the jet inclination with respect to the LOS, and reevaluate all the measured emission line fluxes (of \Ht, CO, and atomic species) with respect to the foreground extinction.

The system inclination is estimated from the high-angular resolution ALMA 1.3 mm continuum data presented in Section \ref{sec:results_nircam_alma} that spatially resolves the thermal dust continuum emission of the disk. We fit the disk emission map with a 2D Gaussian fit in the image plane using the CASA \texttt{imfit} task. From the ratio of the fitted major to minor axis, we obtain an inclination of 62.8$\pm1^{\circ}$ (where 90$^{\circ}$ means that the disk is seen edge-on). 
We note that \citet{Yildiz2015} estimated the system inclination to be 50$\pm20^{\circ}$ from APEX CO millimeter maps (selecting the best choice between 10, 30, 50, and 70$^{\circ}$ inclination values), which was the value used by \citet{vanDishoeck2025}.
We chose the inclination calculated from the 1.3 mm continuum emission to correct the measured jet emission line velocity shifts for projection effects.
This implies that we assume the jet has the same inclination as the disk with respect to the POS, which is not necessarily true. In fact, the POS jet position angle is misaligned by 11.4$^{\circ}$ from the POS disk minor-axis position angle, suggesting that the jet precesses or is intrinsically misaligned with the disk rotation axis. Using a $0-15^{\circ}$ range as the possible jet-disk misalignment, and the apparent 2D misalignment measured between the jet and disk inclination, we perform a Monte Carlo simulation to estimate the most probable distribution of the jet inclination. We find that adopting an uncertainty of $6.4^\circ$ on the inclination adequately accounts for the uncertainty in the jet's inclination with respect to the LOS.

We measure the foreground extinction of the blueshifted jet using the line flux ratio of all different pairs of \Ht ($v=1\rightarrow0$) lines arising from the same upper ro-vibrational level among our NIRSpec data. Comparing the observed to theoretical line flux ratio (using the computations of \citealt{Roueff2019}), we calculate an $A_K$ extinction along the jet, decreasing from $\sim2.5$ mag at the base of the jet to $\sim1.5$ mag 1200 AU from the IR source (see Appendix \ref{app:H2_jet}). We adopt the KP5 extinction law from \citet{Pontoppidan2024}, which is well adapted to embedded protostellar envelopes, since it reproduces the dense cloud extinction curve of \citet{Chapman2009a}. It was computed with \texttt{OpTool} \citep{Dominik2021}, from the optical constants of \citet{Zubko1996,Draine2003} and incorporates the optical constants for mantles of H$_2$O, CO$_2$, and CO ice.

\paragraph{Ejected material probed by \Ht lines}
From the determination of the \Ht excitation along the jet (see Appendix \ref{app:H2_jet}), we derive the mass ejection rate carried by the \Ht structure we clearly identified in the NIRSpec data. The \Ht gas can be considered optically thin, meaning that the \Ht line flux is proportional to the column density of molecules in the upper states of the transitions. The column densities of the hot and warm components can be measured from a rotational diagram. Added together ($N_{\textrm{H}_2} = N_{\textrm{H}_{2},\,\textrm{hot}}+N_{\textrm{H}_{2},\,\textrm{warm}}$), we thus compute the total \Ht column density from all the \Ht lines extracted from both the MIRI and NIRSpec lines (see Appendix \ref{app:H2_jet}). We then compute the mass ejection rate of the gas phase probed by the \Ht lines from the following relation:
\begin{equation}
\dot{M}_{\textrm{jet},\,\textrm{H}_2}\,=\, 
\mu_{\textrm{H}_2} m_{\textrm{H}} \times N_{\textrm{H}_2} \times A \times (v_{\textrm{jet},\,\textrm{H}_2}/\delta R) \,\,,
\end{equation}
where $\mu_{\textrm{H}_2}$ (=2.8, \citealt{Kauffmann2008}) is the mean molecular weight, $A$ is the area of the aperture extraction circular kernel, $\delta R$ is the dynamical distance (the aperture diameter de-projected from the LOS with the system inclination, see aperture extraction detail in Appendix \ref{app:H2_jet}), and $v_{\textrm{jet},\,\textrm{H}_2}$ is the velocity of the \Ht gas taken as the mean of the \Ht $v\,=\,1\rightarrow0$ transition line velocities (taken from Section \ref{sec:results_jet_collimation} and shown in Figure \ref{fig:jet_vel_width}, and de-projected from the LOS with the system inclination).

\begin{figure*}[!tbh]
\centering
\includegraphics[scale=0.55,clip,trim= 0.0cm 0.0cm 0.0cm 0.0cm]{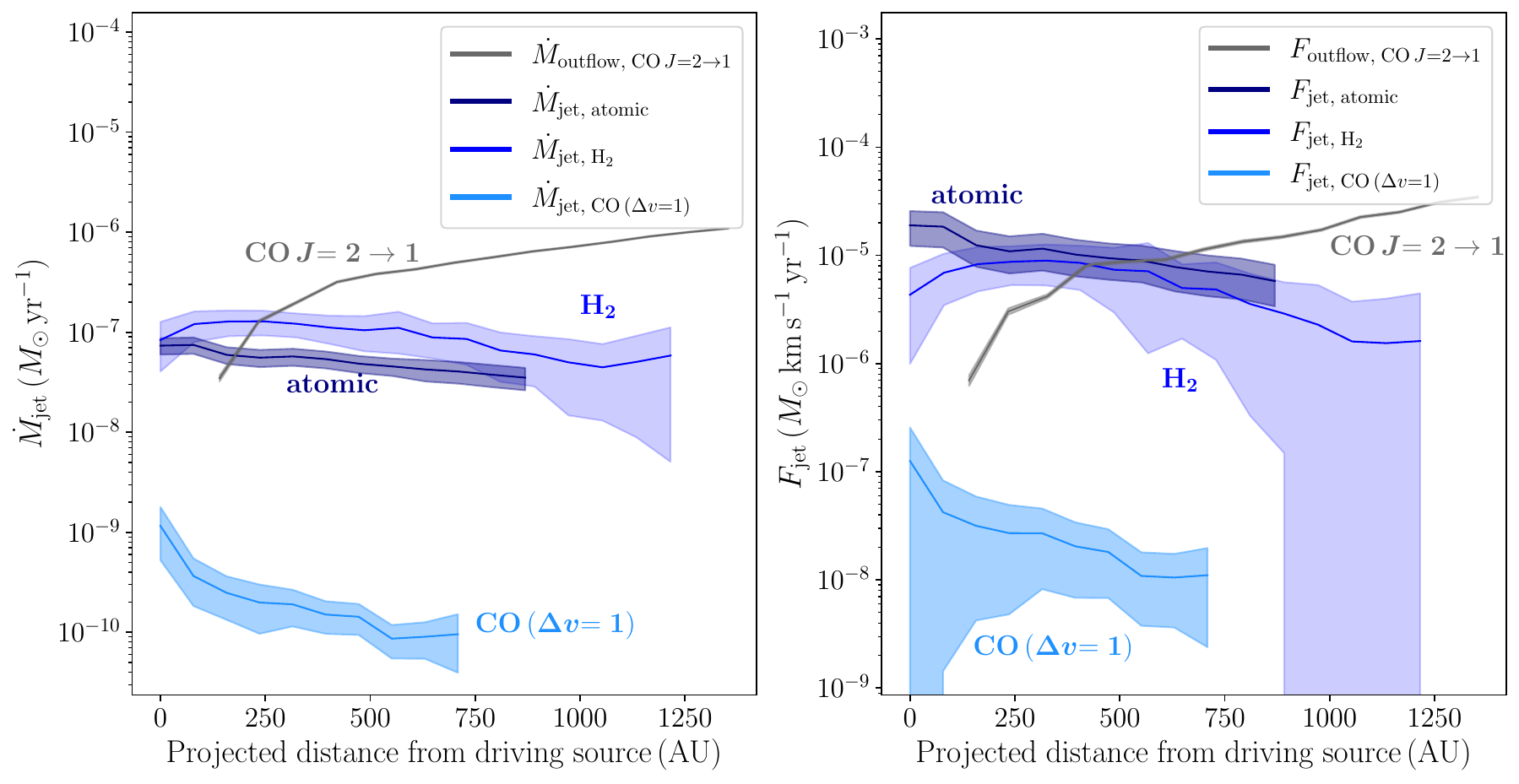}
\vspace{-0.3cm}
\caption{\small Dynamics of the different phases of the SMM3 blueshifted jet and outflow. 
\textit{Left panel:} Mass ejection rate of the jet phases probed by the \Ht (blue), CO (light blue), and atomic (dark blue) spectral lines, and of outflow probed by the CO sub-millimeter (grey).
\textit{Right panel:} Jet force of the phases probed by the \Ht (blue), CO (light blue), and atomic (dark blue) spectral lines, and outflow force probed by the CO sub-millimeter (grey).
In both panels, the shaded area represents the uncertainty of the plotted quantities.
While, the \Ht jet carries higher mass than the atomic jet, the atomic jet is slightly larger the \Ht jet force. The medium probed by the CO fundamental lines represents a negligible amount of jet ejected mass and force.}
\label{fig:jet_energetics_all_components}
\end{figure*}

\paragraph{Ejected material probed by CO ($\Delta v\,=\,1$) lines} 
We also carry out an analysis of the excitation of the CO fundamental ro-vibrational lines to estimate the mass ejection rate and force carried by the fast CO ro-vibrational emitting gas. We develop our approach in Appendix \ref{app:CO_jet}, which is to fit the extracted rotational diagram of the CO ($\Delta v\,=\,1$) lines along the jet with isothermal LTE slab models, parametrized by the CO column density $N_{\textrm{CO}}$, the radius of the surface emitting area $R_{\textrm{CO}}$, and the gas temperature $T_{\textrm{CO}}$. 
Similar methods were used in recent studies attempting to analyze the CO fundamental line forest in YSOs \citep{Francis2024,Salyk2024,Pontoppidan2024a,LeGouellec2025,DicksonVandervelde2025}. 
The emission is found to be partially optically thick, with typical column density values $\sim\,10^{17}-10^{18}\,\textrm{cm}^{-2}$, and kinetic temperatures of $\sim\,1500-2000$K.
Thanks to the partial optically thickness, we are able to lift the degeneracy between surface emitting area and column density, since not all lines are similarly affected by optical thickness effects \citep{Blake2004,Salyk2009,Brown2013}. 
We compute the rate of total mass ejection carried by the gas phase probed by the CO ($\Delta v\,=\,1$) lines from the following equation:
\begin{equation}
\dot{M}_{\textrm{jet},\,\textrm{CO}}\,=\, 
\mu_{\textrm{H}_2} m_{\textrm{H}} \frac{N_{\textrm{CO}}}{X_{\textrm{CO}}} \times \pi R_{\textrm{CO}}^{2} \times (v_{\textrm{jet},\,\textrm{CO}}/\delta R) \,\,,
\end{equation}
where
\begin{equation}
X_{\textrm{CO}}\,=\,\frac{n_{\textrm{CO}}}{n_{\textrm{H}_2}}
\end{equation}
is the abundance factor of CO with respect to \Ht (set to 10$^{-4}$; \citealt{Frerking1982b}), $v_{\textrm{jet},\,\textrm{CO}}$ is the velocity of the CO gas (taken from Section \ref{sec:results_jet_collimation} and shown in Figure \ref{fig:jet_vel_width}, and de-projected from the LOS with the system inclination), and $m_{\textrm{H}}$ is the proton mass.

\paragraph{Ejected material probed by atomic species} 
In addition, we calculate the mass ejection rate carried out by the central atomic jet following the analysis methods of \citet{CarattioGaratti2024} and \citet{vanDishoeck2025}. We use the following relation:
\begin{equation}
    \dot{M}_{\textrm{jet},\,\textrm{atomic}}\,=\, 
    \mu_{\textrm{H}} m_{\textrm{H}} \times n_0 \times \pi R_{\textrm{jet},\,\textrm{atomic}}^{2}
     v_{\textrm{jet},\,\textrm{atomic}}\,\,,
\end{equation}
where $\mu$ (=1.35) is the mean atomic weight, $R_{\textrm{jet},\,\textrm{atomic}}$ is the atomic jet radius (using the cross-sections measured for the \FeNS line in Section \ref{sec:results_jet_collimation}, and deconvolved by the JWST PSF at 4.89 $\mu$m), $v_{\textrm{jet},\,\textrm{atomic}}$ is the velocity of the atomic jet (taken from Section \ref{sec:results_jet_collimation} and shown in Figure \ref{fig:jet_vel_width}, de-projected from the LOS with the system inclination). $n_0$ is the volume density of the pre-shock gas (reported in Appendix \ref{app:atomic_jet}), and is estimated from the comparisons of the shock model grid of \citet{Hollenbach1989} with different MIR lines such as the \SI line at 25.249 $\mu$m, \ClI line at 11.33 $\mu$m, and the \NeII line at 12.81 $\mu$m. 

\paragraph{Material probed by the cold entrained outflow}
Finally, we calculate the energetics of the cold and entrained molecular outflow traced by the CO $J\,=\,2\rightarrow1$ emission line observed by ALMA and shown in Figure \ref{fig:nircam_alma_images} and \ref{fig:emission_line_maps}, seen at LOS velocities of $-10$\,km\,s$^{-1}$ from the source \citep{Tychoniec2021}. 
No counterpart of the fast and collimated CO ro-vibrational emission is seen in the CO $J\,=\,2\rightarrow1$ emission line.
We follow the approach of recent papers calculating $N_{\textrm{CO}}$ from (sub-)millimeter rotational transitions of spectrally resolved CO lines across outflow lobes \citep{Dunham2014c,Tychoniec2019,HsiehCH2023,Dutta2024,BlazquezCalero2026}. We obtain the map of $N_{\textrm{CO}}$ following the methodology explained by \citep{Mangum2015}, measuring the CO mass in every pixel of the map, for every channel, assuming LTE excitation conditions, and a CO excitation temperature of 50\,K, and summing over all channels. The mass outflow rate map is obtained taking into account the CO-to-\Ht abundance of 10$^{-4}$ \citep{Frerking1982b}, and the dynamical time of every pixel. The outflow force map is obtained multiplying the mass outflow map by the mass-weighted velocity in every pixel. 
The pixels with mass outflow rate and outflow force values are then sorted as a function of distance from the central protostar and summed within given radial bins. 
For each radial bin, we then scale the mass outflow rate and outflow force by the ratio of the pixel dynamical time to annuli dynamical time.

We adopt aperture-based extraction for the JWST infrared lines, whose emission is barely spatially resolved and remains collimated along the jet, and pixel-based extraction for the spatially resolved, more extended and conical ALMA CO emission. Despite these different extraction approaches, both yield consistent mass-loss rates: the gas mass scales with the emitting surface area, while the corresponding dynamical timescale scales with the extent of the sampled region along the jet (assuming a constant velocity). Their ratio, therefore, does not depend on the adopted spatial binning provided that the binning is consistently defined for each dataset, which is the case here (the ALMA annulus width and the Nyquist-sampled IR aperture spacing are the same).

We note that beam dilution can strongly affect such results, since beam dilution due to a low beam-filling factor cannot be distinguished from low optical depth. This likely explains why \citet{Yildiz2015}, using unresolved CO maps obtained with the APEX telescope, derived values an order of magnitude larger than ours. However, we note that some CO flux is filtered out by the ALMA interferometer, although the cavity width does not exceed the maximum recoverable scale of these ALMA data. We also note that the compact CO structure (which has been identified in \citealt{Tychoniec2021}) seen with ALMA at $\sim\,-44\,$km\,s$^{-1}$ from SMM3 rest velocity lies at 11$^{\prime\prime}$ (\ie $\sim\,4900\,$AU in the plane of the sky) from the driving source, which is not covered by the NIRSpec and MIRI data, and thus not discussed here.

Figure \ref{fig:jet_energetics_all_components} presents the dynamics of the different phases of the SMM3 blueshifted jet, \ie phases probed by the \Ht, fundamental CO and atomic spectral lines. The \Ht jet carries mass at a slightly higher rate than the atomic jet. However, because of its much higher velocity, the atomic phase exhibits a higher force $F_{\textrm{jet}}$ than the \Ht component. The mass ejection rate and force probed by the jet component traced by the CO fundamental ro-vibrational lines are surprisingly $\sim2-3$ orders of magnitude lower than that of the \Ht and atomic phases, suggesting that the corresponding phase does not drive the jet (see Section \ref{sec:disc_ejection_theories} for a discussion about this result). 
The mass outflow rate of the entrained outflow probed by the ALMA CO $J\,=\,2\rightarrow1$ emission line increases with distance from the driving source and quickly overcomes the mass ejection rate carried out by the \Ht phase. It ends up being about one order of magnitude larger at 1250 AU from the center than \Ht. The resulting force of the outflow probed by this CO sub-millimeter line also exhibits a clear increasing trend, and dominates over the jet force only for distance from the driving source larger than $\sim\,600$\,AU.

\subsection{Inner disk and accretion tracers}
\label{sec:results_accretion}

\subsubsection{Detection of \HI emission lines and CO overtone in emission}
\label{sec:results_accretion_HI}

\begin{figure*}[!tbh]
\centering
\subfigure{\includegraphics[scale=0.255,clip,trim= 0cm 0.0cm 2.5cm 2cm]{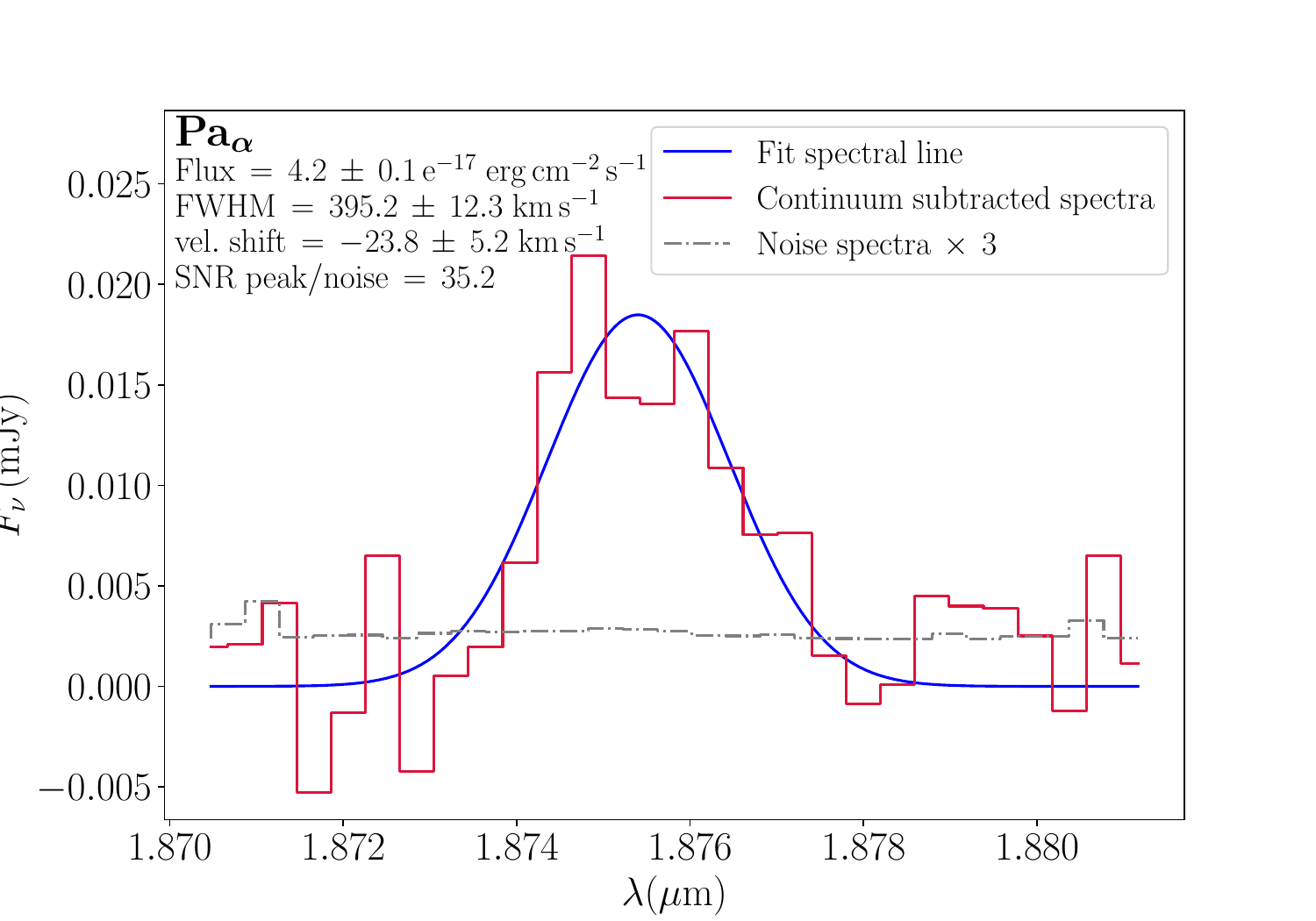}}
\subfigure{\includegraphics[scale=0.255,clip,trim= 0cm 0.0cm 2.5cm 2cm]{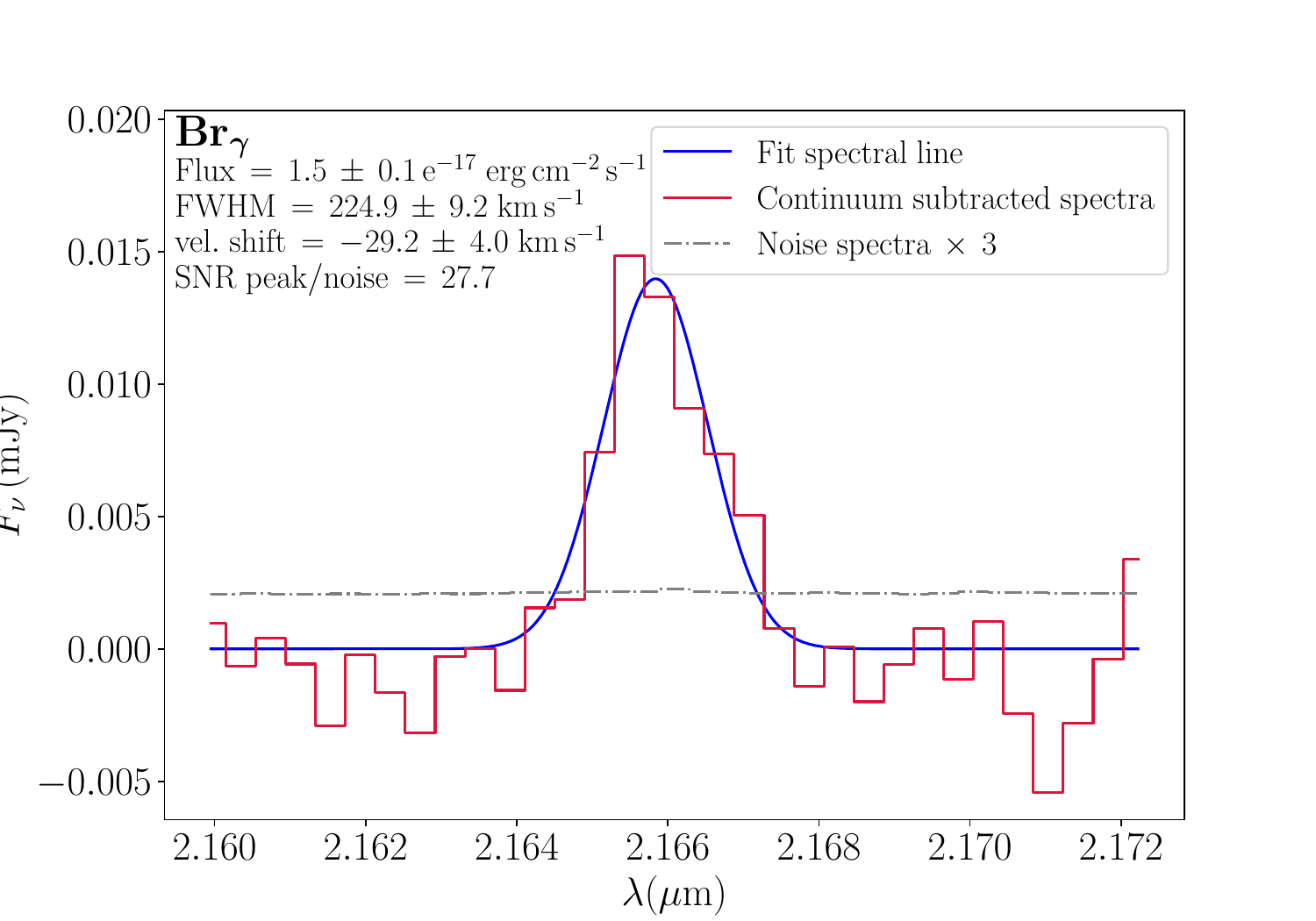}}
\subfigure{\includegraphics[scale=0.255,clip,trim= 0cm 0.0cm 2.5cm 2cm]{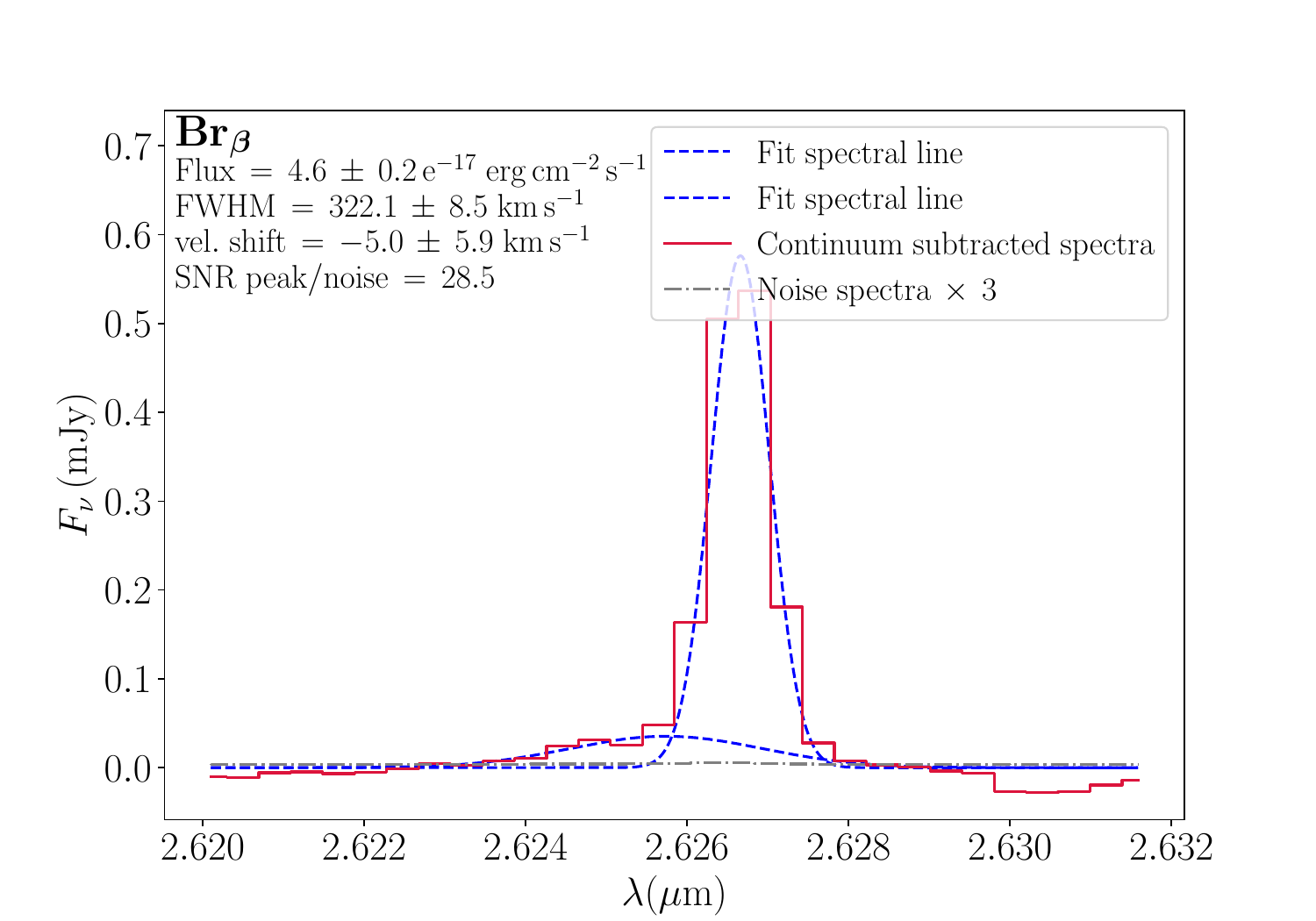}}
\vspace{-0.3cm}
\caption{\small On-source extraction and fitting of the three detected \HI emission lines, \Paalpha, \Brgamma, and \Brbeta. Each panel shows the continuum subtracted spectra in red, the Gaussian fit in blue, and the noise spectra $\times3$ in grey. \HtonetoOOtwo is blended with \Brbeta and both lines are fitted together (the brightest one of the two is the \Ht line). The results of the spectral line fit of each \HI line are written in each panel. The line velocity shifts have been corrected for the velocity of the SMM3 protostellar core of $v_{\textrm{sys}}\,=\,7.75$\,km\,s$^{-1}$.}
\label{fig:HI_extracted_lines}
\end{figure*}

The focus in this Section is on the detection of the emission lines in SMM3 that are thought to trace the inner disk and accretion processes. We detect three \HI emission lines \Paalpha, \Brgamma, and \Brbeta (\Bralpha falls in the gap between the NIRSpec NRS1 and NRS2 detectors, when using the high spectral resolution grating). Figure \ref{fig:HI_extracted_lines} shows their Gaussian fit onto the spectra extracted on the IR source. \HtonetoOOtwo is blended with \Brbeta and both lines are fitted together with a double Gaussian profile; for this reason its line velocity information is uncertain. We also notice that the \Paalpha line is detected throughout all the coverage of the NIRSpec IFU, probably due to foreground cloud/nebulosity contribution (same problem was seen with the MIRI \HI emission line studies of \citealt{ReyesReyes2026} for high-mass sources). Before fitting \Paalpha, we thus subtract the spectrum on-source with a ``background'' spectrum extracted toward the edge of the IFU to the North-East of the protostar, where we do not expect scattered light from the blueshifted cavity (\ie precisely the area where no \Ht emission is seen in the left panel of Figure \ref{fig:emission_line_maps}). \Paalpha and \Brgamma have a consistent radial velocity shift of $-24$ and $-29$ km\,s$^{-1}$ (correcting for the LSRK velocity of the SMM3 protostellar core of $v_{\textrm{sys}}\,=\,7.75$\,km\,s$^{-1}$), respectively. 

NIR hydrogen emission lines are thought to be related with the accretion processes \citep{Hartmann1994,Calvet1998,Najita1996a}. More specifically, spectroscopic studies determined that these line profiles are associated with the accretion column of material departing from the inner disk and falling onto the central protostar \citep{Hartmann2016}, either governed by the stellar magnetic field strength and morphology \citep{Bouvier2007,Bouvier2007a}, or via a boundary layer accretion process \citep{Basri1989,Valenti1993}. However, the association of \HI emission lines with winds, or shocks within jets, has also been discussed since extended \HI emission detected toward the high-velocity (\ie $50-100$ km\,s$^{-1}$) winds/jets has been observed toward protostars \citep{Beck2010,CarattioGaratti2016, Harsono2023, Wojtczak2023, GarciaLopez2024, Federman2024, Narang2024}. \Brgamma was previously detected toward a number of Class 0 protostars \citep{Laos2021,LeGouellec2024a} and on average these lines do not exhibit strong velocity shifts (\ie less than $\sim30\,$km\,s$^{-1}$ to the systemic velocity) with respect to the source velocity, contrary to Class I protostars that tend to exhibit systematic blueshifted \Brgamma emission \citep{LeGouellec2024a}.

\begin{figure*}[!tbh]
\centering
\subfigure{\includegraphics[scale=0.285,clip,trim= 3.0cm 0.0cm 5cm 0.0cm]{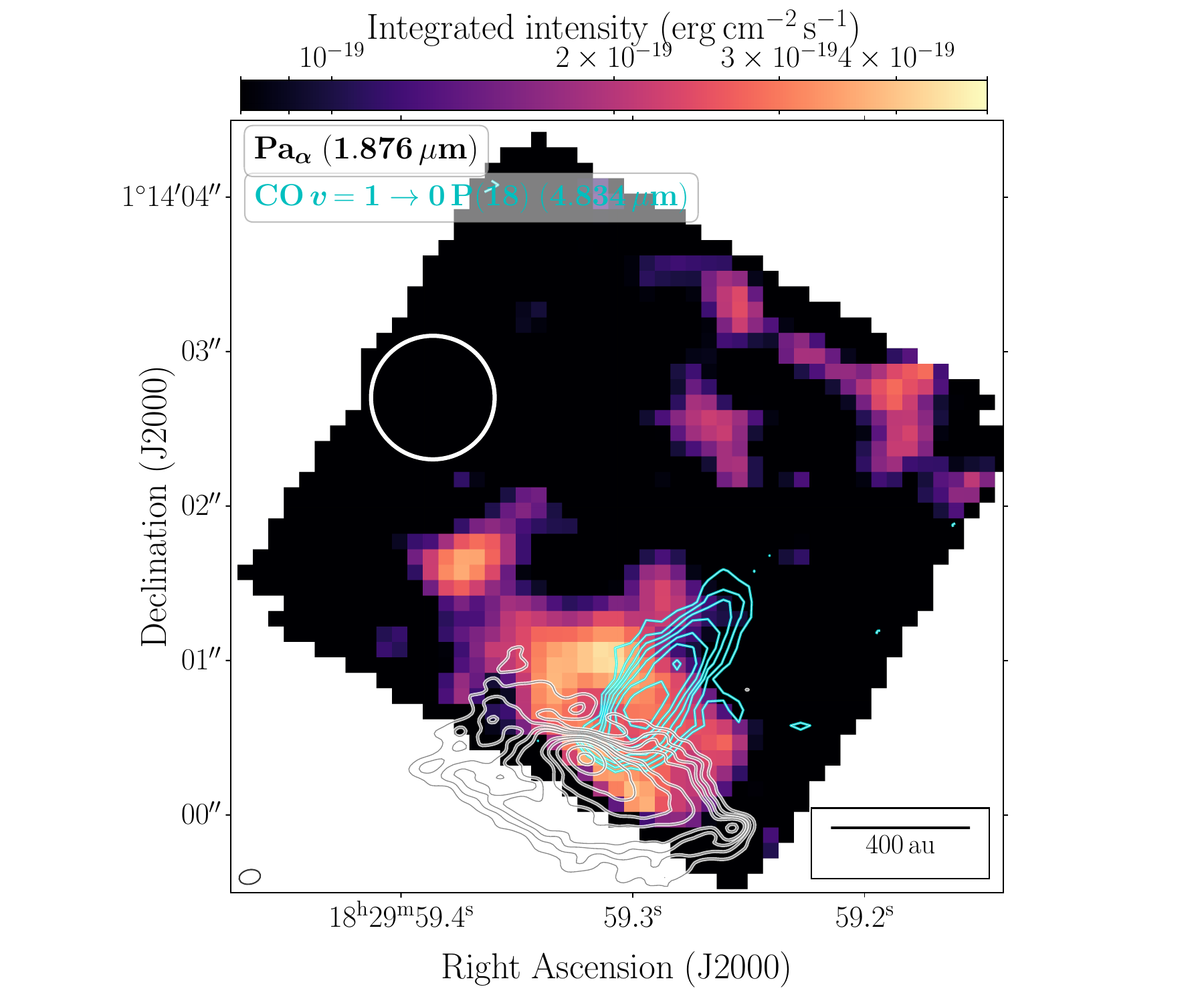}}
\subfigure{\includegraphics[scale=0.285,clip,trim= 5.6cm 0.0cm 5cm 0.0cm]{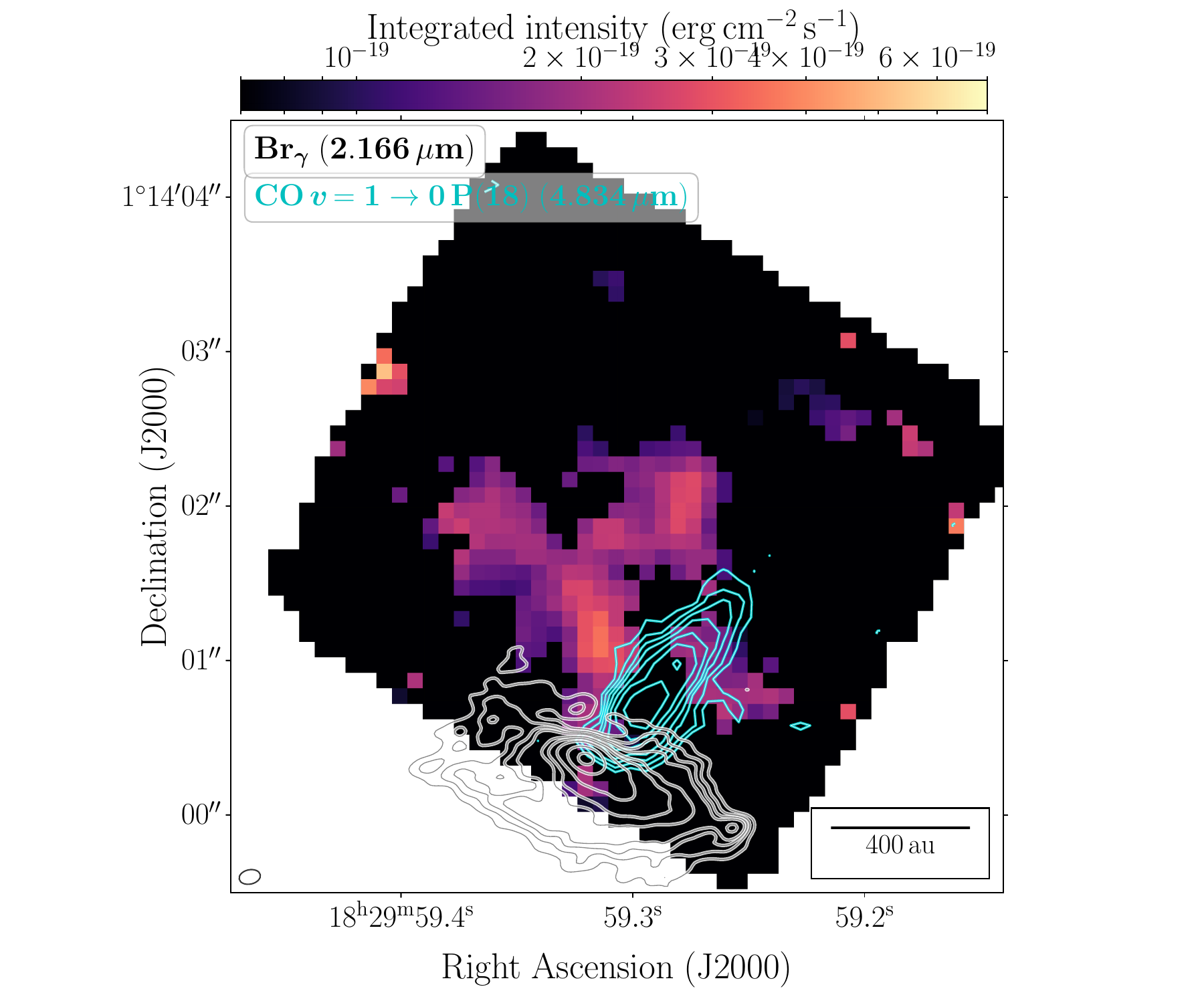}}
\subfigure{\includegraphics[scale=0.285,clip,trim= 5.6cm 0.0cm 5cm 0.0cm]{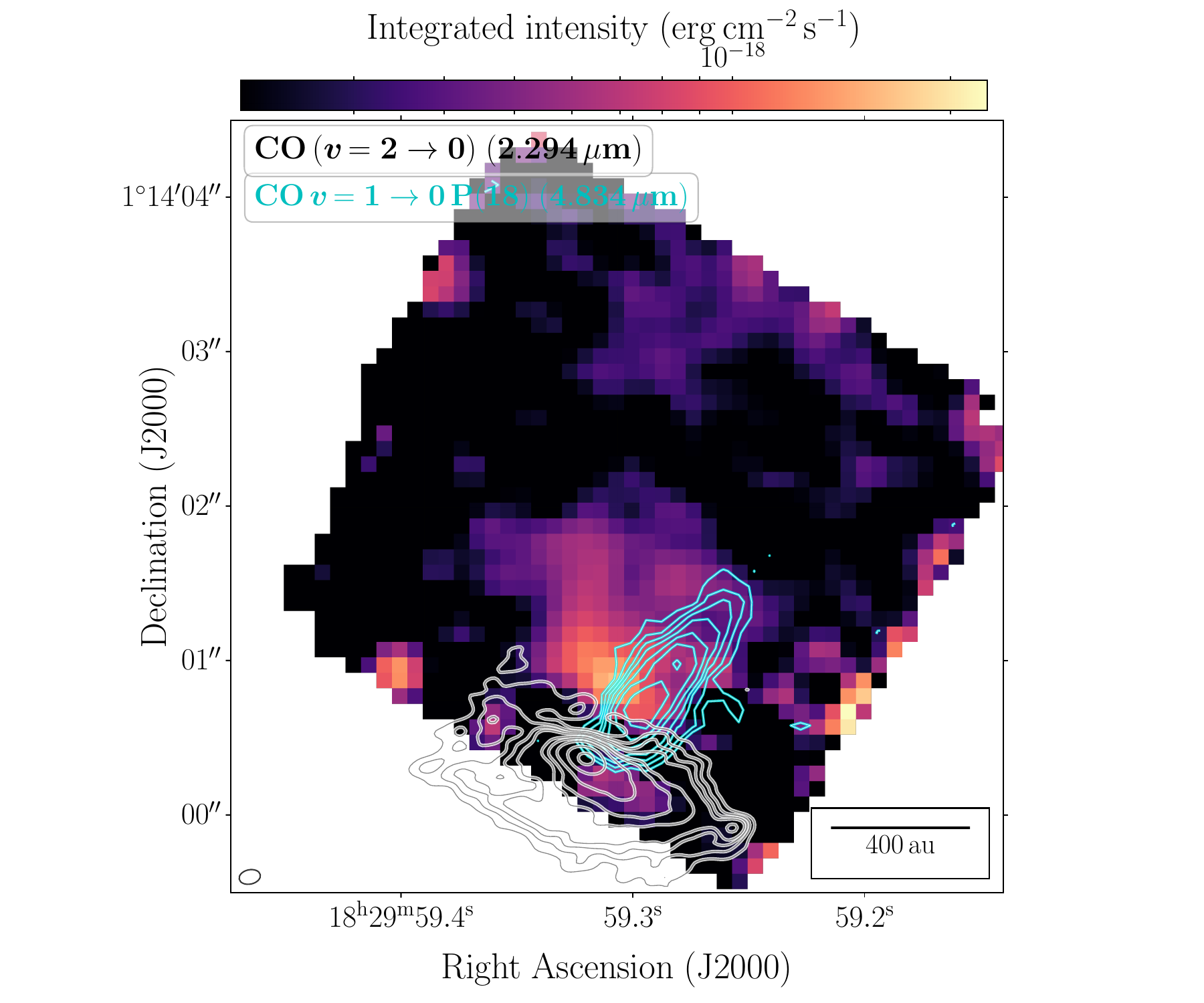}}
\vspace{-0.3cm}
\caption{\small Emission line maps extracted from the NIRSpec IFU data of SMM3. From left to right are shown \Paalpha, \Brgamma, and  CO first overtone band ($\Delta\,v=2\rightarrow0$), seen in emission. The white circle in the left panel corresponds to the aperture used to subtract background emission to the \Paalpha line.
These three emission maps are not associated with the jet morphology. They rather seem to originate from the inner regions of the core and are scattered out in the blueshifted cavity. These maps have been convolved by a 0.1$^{\prime\prime}$ $\sigma$ 2D kernel to increase the signal-to-noise ratio. 
}
\label{fig:accretion_tracers_maps}
\end{figure*}

To extract the 2D emission of \Brgamma and \Paalpha, we first convolve the IFU with a $\sigma=0.1^{\prime\prime}$ 2D Gaussian kernel (while the telescope diffraction limit is $\sim0.08^{\prime\prime}$ at these wavelengths) to increase the signal-to-noise ratio. The maps, which remain low-SNR, are shown in Figure \ref{fig:accretion_tracers_maps} (the background level of \Paalpha emission is subtracted from the map). These \HI emission lines are seen above the mm disk, share the same peak location as the NIR continuum emission shown in Figure \ref{fig:nircam_alma_images}, and their extent is not associated with the jet morphology. They thus seem to originate from the inner regions of the core and are scattered out of the blueshifted cavity. One could ask whether the blueshift of these two \HI emission lines is affected by the velocity of the material onto which the NIR light is scattered on. The ALMA \cotwotoone emission seen at the base of the cavity has velocity of $-10$ to $-20$ km\,s$^{-1}$. It is possible to imagine that the corresponding dust would move at the velocity of this cold molecular gas, \ie a few km\,s$^{-1}$ less than the velocity of the jet. An intrinsic origin of the \HI emission lines' blueshift is thus still possible \citep{Dougados1992}.

We also detect the first four CO overtone bands (i.e., blended ro-vibrational lines of $\Delta v=2$), which originate from high column density ($N_{\textrm{CO}}\,\sim\,10^{20}-10^{22}$\,cm$^{-2}$) and hot gas (2000$-$5000\,K), typically attributed to the inner disk \citep{Carr1993,Najita1996b,Bik2004,Aspin2010}, or the base of a wind \citep{Carr1989}. Such emission has been seen in several YSOs \citep{Connelley2010,RamirezTannus2017}, but with a clear higher frequency toward Class 0 protostars \citep{LeGouellec2024a}. It is considered to be a prototypical feature of an accretion-heated inner disk given its systematic detection toward EXLup-like systems during outburst \citep{Lorenzetti2009,Kospal2011,CarattioGaratti2017}. 

We extract the first CO overtone band image (\ie the $v=2\rightarrow0$ transitions) by subtracting the continuum extrapolated toward longer wavelengths from a fit to the continuum emission shortward of 2.29 $\mu$m, following the same prescription as for the continuum subtraction described above. The resulting map is presented in the right panel of Figure \ref{fig:accretion_tracers_maps}. The emission morphology also suggests it is dominated by scattered-light since it peaks at the same location and shares the same spatial morphology as the NIR continuum and NIR \HI emission lines. We also observe that the shape of the bandhead profile does not change over the spatial extent of the emission area.
We thus note a strong difference between the spatial morphology of the CO overtone emission with that of the CO fundamental emission, this latter being clearly detected toward the collimated jet (see Section \ref{sec:results_jet_collimation}). 
Since the CO overtone emitting area is more embedded and traces denser material because of its higher critical density, it could originate from the inner disk and be related to the accretion activity of the system.
Strong blending of the CO overtone lines due to the limited spectral resolution of NIRSpec makes it difficult to measure the velocity centroid of the lines without a proper modeling of the CO excitation and geometry of the emitting area, as well as higher spectral resolution observations.

\subsubsection{Constraining the accretion luminosity from \HI emission lines}
\label{sec:results_accretion_HI}

The luminosity of \HI emission lines is traditionally used to estimate the accretion luminosity (\Lacc) in YSOs, \ie the energy radiated away in the UV by the shock of the gas column being accreted onto the (proto)star. In order to quantify this luminosity in embedded systems where the UV light is obscured, scaling relations between the \HI emission line luminosity and the UV-excess-based \Lacc have been built toward Classical T Tauri Stars (CTTSs) \citep{Muzerolle1998,Alcala2017,Fiorellino2025}. This accretion luminosity is then taken as a proxy for the release rate of gravitational potential energy undergone by the accreted gas moving from the inner circumstellar disk to the (proto)stellar surface \citep[\eg][]{Gullbring1998}. Applying these scaling relations to protostars requires consideration of several questions that must be explored when investigating protostellar accretion with NIR spectra, \eg whether \HI emission line luminosity can be reliably measured, and whether their accretion mechanism(s) yield the same relation between these line luminosities and \Lacc.

\begin{figure*}[!tbh]
\centering
\includegraphics[scale=0.6,clip,trim= 0cm 0.0cm 2.5cm 2cm]{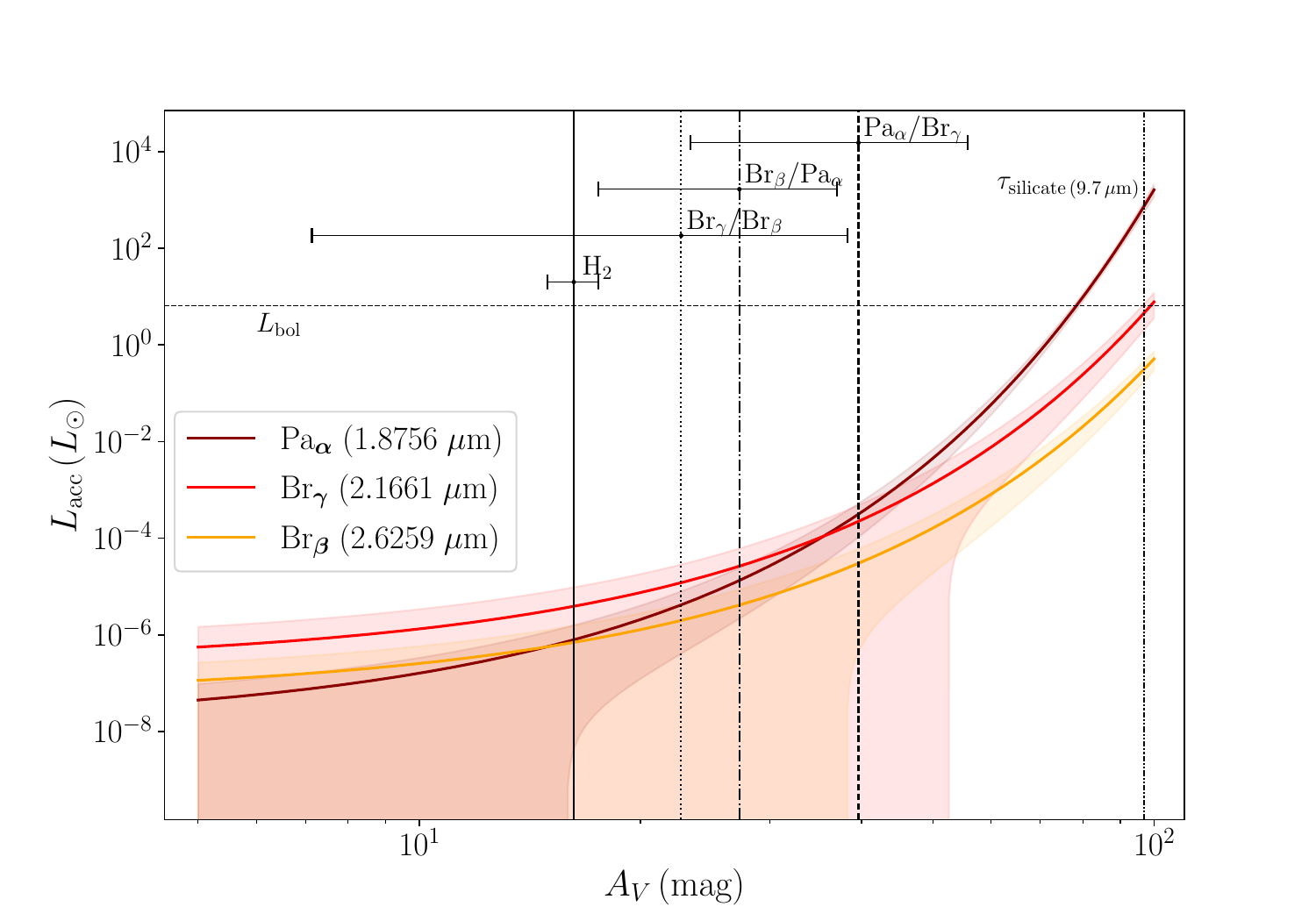}
\vspace{-0.3cm}
\caption{\small Estimations of the accretion luminosity \Lacc as a function of extinction affecting the HI emission lines \Paalpha, \Brgamma, and \Brbeta. We use the scaling relations between \Lacc and $L_{\textrm{\HI}}$ of \citet{Alcala2017,Rogers2025a}. The bolometric luminosity of SMM3 is indicated by the horizontal dashed line. The solid vertical line indicates the extinction obtained from \Ht line ratio at the base of the jet. The dotted, dash-dotted, and dashed vertical lines indicate the extinction obtained from de-reddening the measured \Brgamma/\Brbeta, \Brbeta/\Paalpha, \Paalpha/\Brgamma line ratio to the intrinsic mean values from \citet{Rogers2025a}, respectively. The double-dotted-dashed vertical line is the extinction derived by \citet{Nazari2026} using the depth of the MIRI 9.7 $\mu$m silicate absorption feature.
The vertical locations of the labels of these latter vertical lines are arbitrary.
}
\label{fig:Lacc_vs_extinction}
\end{figure*}

To this end, we plot in Figure \ref{fig:Lacc_vs_extinction} the accretion luminosities obtained from the three \HI lines we detect in SMM3, as a function of the extinction used to correct measured fluxes into intrinsic fluxes (using the extinction law from \citealt{Pontoppidan2024}), using the scaling relations of \citet{Alcala2017} for \Brgamma and of \citet{Rogers2024a,Rogers2025a} for \Brbeta and \Paalpha. We note that the results by \citeauthor{Rogers2024a} were obtained with low-metallicity PMS stars, and results must be interpreted with caution. The goal is here to explore whether the luminosity of the \HI lines we detect in SMM3 are consistent overall with the expected accretion luminosity of the source.

We first notice analyzing Figure \ref{fig:Lacc_vs_extinction} that the three curves do not intersect at the same location. Despite the large uncertainties (obtained propagating the uncertainties on the extracted flux and scaling relation coefficients), the extinction at the \Brgamma-\Paalpha intersection is not consistent with that of the \Brbeta-\Paalpha intersection.
The \Brbeta line extraction can be still affected by the blending with the neighboring \Ht line, but \Brgamma and \Paalpha are clearly detected, and their intersection corresponds to a \Lacc value several orders of magnitude lower than $L_{\textrm{bol}}$ (of 6.7 $L_\odot$ for SMM3, taken from the SED modeling of \citealt{Pokhrel2023} and rescaled to our adopted distance of 445 pc; see Section \ref{sec:SED}).
Indeed, the bolometric luminosity of Class 0/I protostars is expected to be dominated by accretion luminosity \citep{Testi2025}. However, the observed distribution of bolometric protostellar luminosities does not necessarily reflect this expectation, given the typical estimated lifetimes of these evolutionary stages \citep{Hartmann2025}.

Figure \ref{fig:Lacc_vs_extinction} thus suggests that our flux correction adopting a given extinction law is not appropriate to the \HI lines originating from the immediate surroundings of the central protostar. The extinction at the base of the \Ht jet self-consistently computed in Appendix \ref{app:H2_jet} from the expected \Ht line ratio gives a visual extinction of 15.7 mag. We expect the \HI emission to be affected by a greater extinction, since we expect it to originate from deeper regions. Assuming that the excitation properties of the gas responsible for the \HI circumstellar emission is similar in protostars compared to CTTSs, we can also use the ratio of \HI lines as a proxy for their extinction. Deriving extinction from intrinsic \HI line ratios has already been used in the literature and gave consistent results with respect to complementary methods of estimating extinction \citep{Beck2007,Edwards2013,Rogers2024a,Fiorellino2025,Testi2025}. However, this approach relies on the assumption of similar \HI excitation conditions across protostars (suggested by the constant \HI line ratio in \citealt{Testi2025}, for example), and should ideally be complemented by modeling the intrinsic line ratios as a function of gas temperature and density, to account for potential degeneracies between excitation and extinction. Since our observations do not cover \Bralpha and we do not detect \Pfgamma, the only published sample of \HI line ratios in YSOs that includes the three \HI lines we detect in SMM3 is that of \citet{Rogers2025a}, who observed a sample of pre-main-sequence (PMS) stars with the micro-shutter assembly (MSA) on board JWST NIRSpec. They fit the extinction along with the stellar effective temperature and veiling to model their NIR spectra and provided the intrinsic luminosity of the \Paalpha, \Brgamma, and \Brbeta lines. With three vertical lines, we place in Figure \ref{fig:Lacc_vs_extinction} the values of extinction that are necessary for the three line flux ratio (each pair among \Paalpha, \Brgamma, and \Brbeta) to match the corresponding intrinsic ratios measured in \citet{Rogers2025a}. Despite the large uncertainties (obtained propagating the standard deviation of the \citealt{Rogers2025a} measurements as the uncertainty on the mean line ratio), this technique indeed suggests that the \HI suffer from greater extinction than the \Ht lines at the base of the jet. Although these greater extinction values may not be totally reliable for SMM3 because we used measurements from PMS stars, they still cannot account for the accretion luminosity expected in this system given its bolometric luminosity. We also note that the on-source (\ie on the IR continuum emission peak) visible extinction measured from the silicate absorption band at 9.7\,$\mu$m gave $A_V\sim97\pm13$ mag in \citet{Nazari2026} is much larger than the extinction of \HI lines estimated above. This also highlights that the \HI emission is not transmitted directly through the disk and envelope high column density LOS material, but rather scattered toward upper layers.

We thus conclude that scattering significantly affects the determination of the intrinsic \HI line fluxes, and that the measured extinctions from \HI line ratios are primarily due to foreground material down to the last scattering surface. Using lines close in wavelength makes this approach more robust, as their photons are expected to follow similar paths and probe comparable last scattering surfaces. This assumption may break down for lines widely separated in wavelength, which can probe different scattering surfaces and further complicate the extinction determination. 
The amount of the \HI scattered emission also depends on the geometry of the outflow cavity, and scattering properties of the cavity walls.
Similar conclusions have been seen in Class 0/I protostars recently observed with the JWST \citep{Harsono2023,Delabrosse2024,LeGouellec2025,Drechsler2026}. Methods using isochrones (or a birthline), similar to those proposed in \citet{Antoniucci2008,Fiorellino2021,Fiorellino2023}, to properly account for the full attenuation of the circumstellar regions of Class I protostars are most likely not applicable to NIR-veiling-dominated Class 0 protostars. These sources are usually not detected shortward of 1.7 $\mu$m, where the $H$- and $J$-band fluxes can significantly help assess the stellar flux, and assuming that they are on the birthline arguably represents too strong an assumption.
Extreme care must thus be used when measuring extinction of emission lines emanating from the deepest regions of a protostellar embedded system, where scattered light can totally dominate the NIR light.

\section{Analyzing the contribution of scattered light with SED modeling}
\label{sec:SED} 

In this Section, we stress the importance of quantifying the contribution of scattered light in the NIR when studying highly embedded protostars via radiative transfer modeling. The scope of this work is not to propose a precise modeling of the SED of SMM3, since we will see that the degeneracies remain important. Our goal is to rather illustrate the point raised in Section \ref{sec:results_accretion_HI}, that the dominance of scattered light in the NIR makes our measurement of foreground extinction (via \Ht or \HI line ratio, for example) not a reliable measurement of the total attenuation of the stellar and circumstellar emission. 

The synergy of ALMA high angular resolution interferometric observations with the JWST infrared spectroscopy data presented in this work allows us to break down several degeneracies inherent to SED modeling, and thus to revisit previous attempts of SED modeling that lacked the information available now. One degeneracy is the inverse dependency of the system inclination on the foreground extinction. This dependence largely affects the resulting NIR scattered light obtained in a SED model. In their SED modeling, \citet{Furlan2016} and \citet{Pokhrel2023} implemented a foreground extinction as a free parameter in order to take into account the contribution of the hosting molecular cloud in the front of the protostar. \citet{Pokhrel2023} obtained a good fit to the SED of SMM3 (named eHOPS-aql-86 in their work), however, they reported values of 18.2$^{\circ}$ and 63.5 mag for the system inclination and foreground visual extinction, respectively. These values largely contradict the inclination we constrain from the ALMA observations resolving the disk (\ie 62.8$^{\circ}$), and the foreground extinction we measure from the \Ht line ratio of $A_K\sim1.5-2.5$ mag (see Appendix \ref{app:H2_jet}; equivalent to visual extinctions of $A_V\sim9.9-16.5$ mag using the \citealt{Pontoppidan2024} law). 
Broad SED models thus often misinterpret the orientation of sources \citep{Furlan2016,Federman2023a,Pokhrel2023}.
However, we note that the disk inclination we derive from the ALMA high angular resolution observation is uncertain due to the simple thin, planar, disk model we adopt. 
Additional physics such as optical depth effects and/or dust settling and scale height can affect the shape of the disk observed with ALMA \citep{Yang2017BHR,Dullemond2018,ZhangY2018a}.
We thus explore this parameter in our modeling setup.
We also have a good idea of the geometry of the outflow cavity from the ALMA and scattered light images. 
We will explore how these observational constraints lift up the dependency between inclination and extinction and attempt to quantify the contribution from NIR scattered light in the SED of the SMM3 protostellar system.

\subsection{Modeling setup}
\label{sec:mcfost_modeling}

A large literature has previously explored the problem of radiative transfer on models of Young Stellar Objects \citep{Whitney2003a,Crapsi2008,Tobin2008,Tobin2013,Whitney2013}, their SED catalogs and classification \citep{Robitaille2006,Robitaille2017,Furlan2016,Pokhrel2023,Richardson2024}, and more recently the modeling of their snowlines and ice absorption bands \citep{Harsono2015,Murillo2022,Nazari2022,Sturm2023c,Bergner2024,Martinien2025,Thompson2026}. We chose to use the 2D version of the MCFOST radiative transfer code (\citealt{Pinte2006,Pinte2009}; v. 4.1.10) to compute a grid of models consisting of images of the system from NIR to millimeter wavelengths, in order to construct a representative view of the SMM3 system. MCFOST offers the useful option to keep the memory of every photon's origin when computing the ray tracing, \ie whether it has been directly transmitted from the emitting source or scattered, and whether it is a stellar photon or thermally emitted by a dust grain. We follow the implementation of the analytic model of a disk+envelope+cavity system in MCFOST of \citet{Ellithorpe2019}. 

\paragraph{Disk property} 
We adopted a power-law distribution for the disk surface density profile, $\Sigma (r) \propto 1/r$, with sharp inner and outer edges. 
We assumed a Gaussian vertical density profile, which is appropriate for a vertically isothermal disk in hydro-static equilibrium. 
The disk vertical scale height $H$ is parametrized by $H(r)\,=\,H_0 (r/r_0)^{\beta}$ where $H_0=10$ au, $r_0=100$ au, and $\beta$ is the flaring index, taken as 1.125, such as the disk gas density $\rho_{\textrm{disk}}$ as a function of radius $r$ and height $z$ is given by:
\begin{equation}
\rho_{\textrm{disk}}(r,z)\,=\,\rho_{0,\textrm{disk}} \,\frac{(r/r_0)^{-1}}{H(r)}\, \textrm{exp} \left[-\frac{1}{2}\left(\frac{z}{H(r)}\right)^{2}\right],
\end{equation}
where the scaling factor $\rho_{0,\textrm{disk}}$ is determined by MCFOST such that the disk has a given dust mass $M_{\textrm{disk,dust}}$ between the  inner and outer disk radii $R_{\textrm{disk,in}}$ and $R_{\textrm{disk,out}}$.

\paragraph{TSC envelope}
We parametrize the density distribution of a collapsing, rotating envelope using the well-known models of non-spherical, idealized singular isothermal sphere, self-similar collapse developed by \citet{Ulrich1976,Shu1977,Cassen1981,Terebey1984}, \ie the so-called Terebey–Shu–Cassen (TSC) type envelope.
The analytic expression for the envelope gas density $\rho_{\textrm{env}}$ as a function of radius $r$ and polar angle $\theta$ is:
\begin{multline}
\rho_{\textrm{env}}(r,\theta)\,=\,\frac{\dot{M}_{\textrm{env}}}{4\pi \sqrt{G M_{\star} R^{3}_{\textrm{c}} }}
\left( \frac{r}{R_{\textrm{c}}}\right)^{-3/2} \\
\times \left(1+ \frac{\mu}{\mu_0}\right)^{-1/2} 
\left( \frac{\mu}{\mu_0} + \frac{2 \mu_0 R_{\textrm{c}}}{r} \right)^{-1} 
\,\,,
\end{multline}
where $\dot{M}_{\textrm{env}}$ is the total envelope mass infall rate onto the disk, $M_{\star}$ is the stellar mass, $G$ is the gravitational constant, and $R_{\textrm{c}}$ is the centrifugal radius, which represents the point where infalling particles land onto the equatorial plane due to the balance between rotating and infalling motions and thus reflects the angular momentum of the system. The envelope is considered between the inner and outer radii $R_{\textrm{env,in}}$ and $R_{\textrm{env,out}}$, and the total envelope mass scales with $\dot{M}_{\textrm{env}}$. 
We note that while the $\dot{M}_{\textrm{env}}$ parameter dictates the envelope mass, it is not meant to reflect the true supply of mass to the inner region, or the mass accretion rate onto the star. We calculate the envelope gas mass for each model summing over the mass in every cell from $R_{\textrm{env,in}}$ to $R_{\textrm{env,out}}$.

The variables $\mu=\textrm{cos}\,\theta$ and $\mu_0=\textrm{cos}\,\theta_0$, where $\theta_0$ is the polar angle at which each fluid element leaves the rarefaction wave. Before evaluating the density at every coordinates, one has first to solve for the following parabola equation since $\mu$ is a function of $r$, $\mu_0$ and $R_{\textrm{c}}$:
\begin{equation}
\mu^{3}_0 + \mu_0\left(\frac{r}{R_{\textrm{c}}} -1\right) - \mu\left(\frac{r}{R_{\textrm{c}}}\right)\,=\,0\,\,.
\end{equation}

\paragraph{Cavity opening}
As indicated by the NIRCAM images of SMM3 in Figure \ref{fig:nircam_alma_images}, much of the NIR light escapes throughout the blueshifted outflow cavity. We define a bipolar cavity from the envelope density grid by adopting a minimum value of $\theta_0$ when describing the infall streamlines with the TSC model. We then carve out the density above a parabolic surface described by the power-law exponent $\xi$ following the relation: $|z| >  z_0\times \left(\tilde{r}/r_0 \right)^{\xi}$, where $r_0=R_{\textrm{env,out}}\,\textrm{sin}\,\theta_0$, $z_0=R_{\textrm{env,out}}\,\textrm{cos}\,\theta_0$, and $\tilde{r}=z\,\textrm{tan}\,\theta$ \citep{Whitney2003a,Furlan2016}. We adopt a fixed density of $n_{\textrm{H}}=10^{3}$\,cm$^{-3}$ for the carved out cavity material to attenuate UV photons propagating through the cavity \citep{Spaans1995}.

\paragraph{Dust and ice properties}
We use a mixture of H$_2$O:CO$_2$:CO (100:32:46) for the ice component of one third in total volume fraction of the solid phase, built from optical constants from the pure CO ice component taken from \cite{Palumbo2006}, and the optical constants made available by the work from \citet{Dartois2022}, who used the set of ice optical constants from ice film laboratory experiments that analyzed co-deposited CO$_2$/H$_2$O mixtures in the near to mid-infrared (a CO$_2$ mixture 50\% from their work and a CO$_2$/H$_2$O 15\% ice mixture from \citealt{Ehrenfreund1996a}). The far-infrared water ice optical constants adopted are from \citet{Trotta1996}, while the millimeter and UV to visible optical constants are interpolated from pure H$_2$O ice literature data \citep{Warren1984}. The other two thirds of volume fraction in the solid phase is a mixture of silicates and graphite developed from \citet{Draine1984} to match the interstellar dust properties, including a porosity of 25\%. We used the Bruggeman rule effective medium theory to compute the effective refractive index, assuming that all icy grains are spherical and homogeneous using the Mie theory for the phase function of diffusion. A 100:1 gas-to-dust mass ratio is adopted. 

The grain size distributions are defined between $a_{\textrm{min}}$ and $a_{\textrm{max}}$, with a MRN size distribution following $n(a)\textrm{d}a \propto a^{-3.5}\textrm{d}a$. In the disk, we fix $a_{\textrm{min,disk}}=0.01\,\mu$m and $a_{\textrm{max,disk}}=200\,\mu$m, and in the envelope $a_{\textrm{min,env}}=0.01\,\mu$m and $a_{\textrm{max,env}}=10\,\mu$m, following the evidences of dust grain growth in protostellar systems from measurements of 
polarized dust emission \citep{Valdivia2019,LeGouellec2019a,Hull2020a},
millimeter dust emissivities \citep{Miotello2014,Galametz2019,Cacciapuoti2025,Maureira2026},
and from predictions of numerical simulations of protostellar collapse \citep{Bate2022,Lebreuilly2023a,Bate2026,Lombart2026}. The dust grains are assumed to be in radiative equilibrium and local thermodynamic equilibrium (LTE).

The central source of photons is taken as a stellar spectrum of $M_\star = 0.5$ $M_\odot$ (see Appendix \ref{app:SED} for a justification) and $R_\star= 3$ $R_\odot$, represented by a NextGen stellar atmospheric model \citep{Allard2012} of $T_\star$ effective temperature, that is scaled by MCFOST so that the total central luminosity is set by the two input parameters $R_\star$ and $T_\star$. 
The choice of stellar radius is motivated by the birthline track of \citet{Palla1993} given the stellar mass of $\sim0.4-0.5\,M_\odot$ we constrain for SMM3. From the birthline, the stellar temperature should be $\sim3750$\,K. Similarly to \citet{Furlan2016}, we vary the value of $T_\star$ in the grid of models above this latter value in order to account for the additional source of energy from the accretion onto the central protostar. We thus do not distinguish between the accretion and photospheric components of the spectrum, but instead parameterize them in terms of a single central luminosity.

The determination of all the parameters describing such embedded protostellar system is a notorious degenerate problem, and converging toward a single model is difficult. We therefore decide to restrict the parameter space and fix as many parameters as possible. We use the ALMA observations \citet{Tychoniec2021,HsiehCH2024} to constrain a first idea of the disk inclination and mass. The disk radius is set to 320 AU. We present in Table \ref{t.SED_parameters} all the parameters adopted from these observational constraints that are used to build our grid of radiative transfer models.


\begin{table}
\nolinenumbers
\centering
\small
\caption[]{Radiative transfer model grid parameters}
\label{t.SED_parameters}
\setlength{\tabcolsep}{0.4em} 
\begin{tabular}{ccc}
\hline \hline \noalign{\smallskip}
&Fixed parameters&   \\
\noalign{\smallskip}
\hline
\noalign{\smallskip}
$M_\star$ & 0.5 & $M_\odot$\\ 
\noalign{\smallskip}
$R_\star$ & 3 & $R_\odot$\\ 
\noalign{\smallskip}
$R_{\textrm{disk,in}}$&0.05&AU\\
\noalign{\smallskip}
$R_{\textrm{disk,out}}$&320&AU\\
\noalign{\smallskip}
$R_{\textrm{env,in}}$&1&AU\\
\noalign{\smallskip}	
$R_{\textrm{c}}$&100&AU\\
\noalign{\smallskip}	
\hline \hline \noalign{\smallskip}
&Explored parameters &   \\
\noalign{\smallskip}
\hline
\noalign{\smallskip}
$T_\star^{\textrm{a}}$ & 5, 5.5, \uline{6}, 6.5, 7, 7.5, 8&$10^{3}$\,K\\
\noalign{\smallskip}
$M_{\textrm{disk,dust}}$&0.7, 1, 3, \uline{7}& $10^{-3}\,M_\odot$\\
\noalign{\smallskip}	
$\dot{M}_{\textrm{env}}$& 0.4, 1, \uline{3}, 5 , 7, 9, 11 & $10^{-5}\,M_\odot$yr$^{-1}$\\     
\noalign{\smallskip}	
$R_{\textrm{env,out}}$&\uline{3}, 5, 7& $10^{3}$\,AU\\
\noalign{\smallskip}	
$\theta_0$&10, \uline{20}, 30&$^{\circ}$\\
\noalign{\smallskip}
$\xi$&1.2, 1.4, \uline{1.6}, 1.8&\\
\noalign{\smallskip}	
inclination& 55.5, \uline{60.7}, 65.7, 70.5&$^{\circ}$\\
\noalign{\smallskip}
\hline
\end{tabular}
\tablecomments{\small Parameters used to built the grid of SED models of Ser SMM3. The parameters underlined are those of the SED shown in Figure \ref{fig:best_SED}.
$^{\textrm{a}}$The corresponding central luminosity values are 5.1, 7.4, 10.5, 14.5, 19.5, 25.7 and 33.2 L$_\odot$.
}
\end{table}

\begin{figure}[!tbh]
\centering
\includegraphics[scale=0.4,clip,trim= 0.2cm 0.1cm 0.0cm 0.2cm]{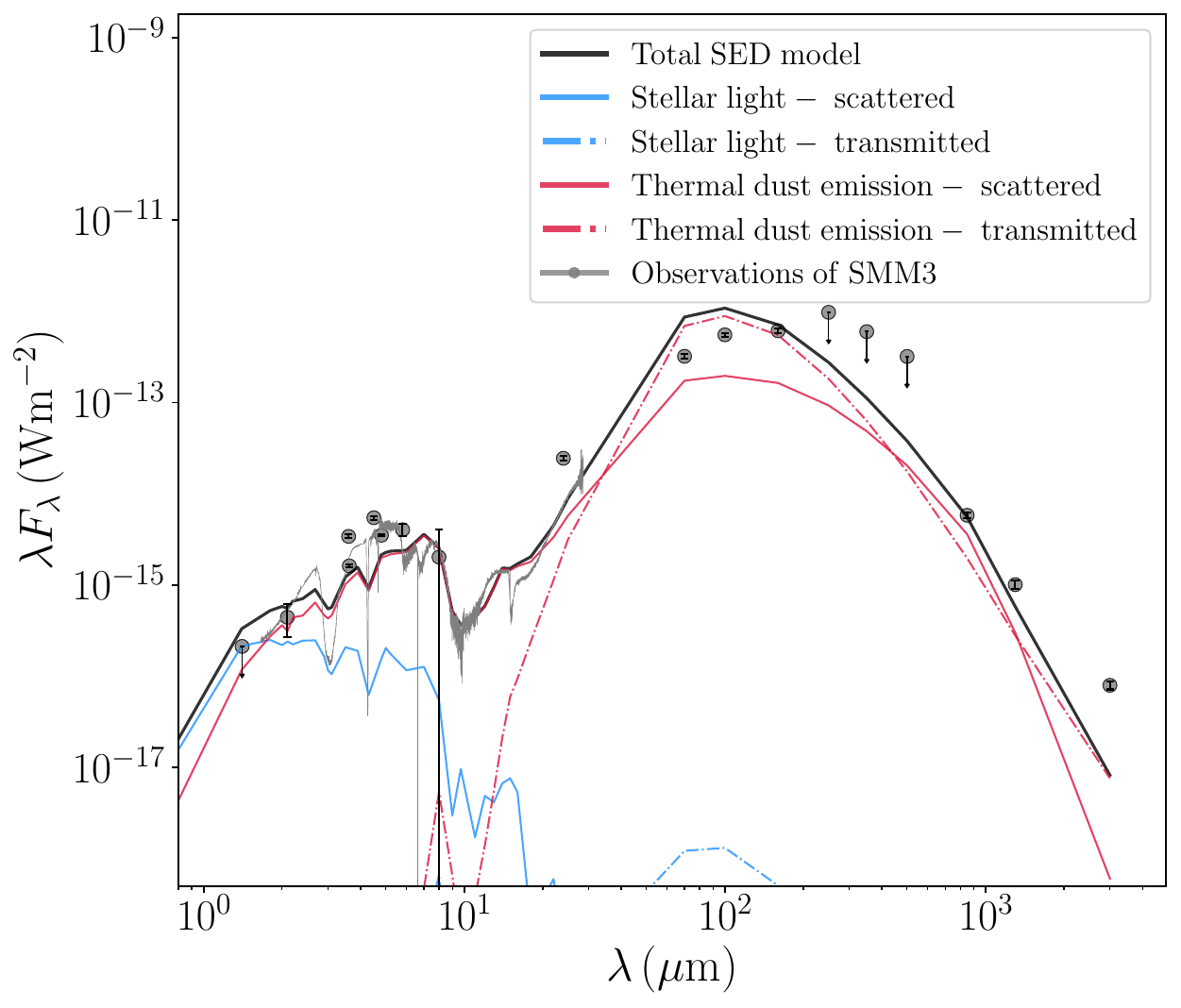}
\caption{\small Best SED model of SMM3 within our grid of radiative transfer models. All the parameters of this model are outlined in Table \ref{t.SED_parameters}. The total SED (solid black line) of this model is decomposed from the different contributions of stellar photons (blue lines) vs. photons from dust thermal emission (red lines), and whether the photons have been scattered (solid lines) or if they were directly transmitted (solid-dashed lines). We see that in this model, the flux emitted by the protostellar system emitted at wavelengths shortward of $30\,\mu$m is largely dominated by scattered light, and that the dust thermal emission dominates over the stellar light longward of $2\,\mu$m.}
\label{fig:best_SED}
\end{figure}


\subsection{Results from the SED modeling}  
The SED of the radiative transfer model of highest likelihood is shown in Figure \ref{fig:best_SED}, and its corresponding model parameters are underlined in Table \ref{t.SED_parameters}. 
In addition to the JWST data, we use the FIR and sub-millimeter (\textit{Herschel} and JCMT) photometry reported by \citet{Pokhrel2023}, and the ALMA millimeter fluxes from \citet{Tychoniec2021} to construct the modeled SEDs.
The Appendix \ref{app:SED} presents the exploration of the grid the parameter likelihood distributions. 
The grid of models has difficulty in reproducing both the millimeter emissivities and the IR light. If the millimeter emissivities are matched (\ie fixing values of $\dot{M}_{\textrm{env}}\,\geq\,$$10^{-4}\,M_\odot$yr$^{-1}$), the NIR light captured within the central aperture of 540 AU diameter (chosen to match the extraction area of the JWST spectra) lies $\sim$1.5-2 orders of magnitudes below the JWST spectra. 
This is why the model grid does not clearly favor one inclination among the explored values; while the best model has a consistent inclination with respect to the inclination estimated from the apparent geometry of the ALMA disk 1.3\,mm dusty emission (\ie 60.7$^{\circ}$)
Our TSC approach is likely too simple as it does not provide a physical solution to the problem of a magnetized, rotating, collapsing core. Envelope flattening and inhomogeneities in the spatial distribution of envelope density structures (as pointed out by several recent interferometric observations; see \citealt{Pineda2023} for a review) likely play a role in setting the amount of IR light that can escape, alongside the total FIR and millimeter emissivities in the line of sight.

The best model exhibits a large envelope mass infall rate of 3$\times10^{-5}\,M_\odot$yr$^{-1}$, a small radius of 3000\,AU. This disk is likely optically thick and his mass hardly constrained. 
Its cavity opening angle $\theta_0$ is 20$^\circ$, which matches well the cavity seen in scattered light in the NIRCAM images.
The 3mm flux is poorly reproduced, which can be explained by a potential free-free emission contribution to the 3mm flux not taken into account \citep{Tychoniec2018b}. 
The total disk+envelope gas mass of this model is 1.2 $M_\odot$, which matches well the value found in \citet{Pokhrel2023}, despite their somewhat different model parameters. This illustrates that the far-IR/sub-mm SED efficiently constrains the dust mass, whereas geometry effects such as the inclination mainly affect the scattered NIR light, where JWST provides strong constraints. We note that \citet{Kristensen2012} constrained an envelope mass of 3.2 $M_\odot$ for SMM3, using the DUSTY code \citep{Ivezic1997} to perform a 1D spherically symmetric dust radiative transfer of an envelope modeled by a power-law density profile, until the 10\,K temperature radius (which extends further than our model). This difference with our model is explained by our implementation of a disk, a self-consistent TSC envelope solution, and an outflow cavity. They also did not include observational data shortward of 60 $\mu$m, while in our case the JWST IR data essentially constrain the envelope mass, which determines how much IR light can escape. Although the disk strongly affects the spatial distribution of extinction, the cavity opening favors the escape of NIR scattered light, which should also better reflect the reality than the DUSTY solution.

The best model implements a central blackbody temperature of 6000\,K, that corresponds to a total luminosity $L_{\textrm{tot}}$ (representing the star+accretion radiation energy) of 10.5 $L_\odot$, which is larger than the observed bolometric luminosity of 6.7 $L_\odot$ (scaling the results from \citealt{Pokhrel2023} to our adopted distance for Serpens). This can be explained by the flux loss we suffer from setting a given aperture extraction region, but also stresses that a fraction of energy escapes throughout outflow cavities without heating the core and thus escape from our observations, for systems of sufficient high inclination \citep{Furlan2016,Pokhrel2023}. 
Thus, radiative-transfer modeling can provide additional constraints on the accretion luminosity by determining the central luminosity that best reproduces the SED, which may exceed the inferred bolometric luminosity \citep[\eg see][]{Young2005,Robitaille2007}. We note that \citet{Pokhrel2023} obtained a total luminosity of 6.4 $L_\odot$ (rescaled to 445 pc), most likely because of the near-face-on inclination (18$^\circ$) favored by their SED fit; this again highlights the value of the ALMA constraint on the disk inclination.

We see in Figure \ref{fig:best_SED} the different contributions to the total SED of stellar photons and the photons from dust thermal emission, and whether these photons have been scattered or if they were directly transmitted. The flux emitted by the protostellar system (dust+stellar radiation) emitted at wavelengths shortward of $30\,\mu$m is largely dominated by scattered light, and the dust thermal emission (\ie due to both absorption of star light and radiation of locally produced heat energy) dominates over the stellar light longward of $2\,\mu$m. This strengthens our hypothesis that most of the NIR light originating from the star and circumstellar regions, like the potential accretion columns and their \HI emission line radiation, 
can only be analyzed down to the last scattering surface. The dust grains' albedo thus sets the escape fraction of the NIR light, that then gets extincted by LOSs above/below the envelope/disk mid-plane. In that regard, the level of envelope flattening and the height above the mid-plane where the NIR light escapes dictates the apparent level of extinction \citep{Hodapp2026}. 

We can also use our best SED model and compute the total attenuation affecting the (circum)stellar photons, given that we know of both the implemented blackbody in the corresponding radiative transfer, and the final contribution of these photons to the SED. We find that the stellar light is affected by $\sim$ 7.7 mag, 7.2 mag, and 6.7 mag of extinction at the respective wavelengths of the \Paalpha, \Brgamma, \Brbeta lines (corresponding to $V$-band extinction values of 39.3, 45.9, and 54.5 mag respectively; see Figure \ref{fig:Lacc_vs_extinction} for a comparison with the extinction probed by \Ht lines). These values are higher than those calculated in Section \ref{sec:results_accretion_HI}, and thus translate into higher values of $L_{\textrm{acc}}$. However, given the fact that the fit of the best model to the observed SED is not good enough (referring to our incapacity for the model framework to perfectly reproduce both the JWST spectra and the FIR and millimeter emissivities), we cannot take these extinction measurement for granted truth and conclude on the accretion luminosity of SMM3 from these \HI lines. The higher 3 mm millimeter flux with ALMA than those we model should also translate into even higher envelope mass and extinction. 
In fact, these new $L_{\textrm{acc}}$ values computed with the \HI lines' attenuation measured in the best SED model still correspond to accretion luminosities largely lower than the bolometric luminosity (\ie $\ll\,$1\,L$_\odot$). This can be due to additional sources of extinction in the inner regions and the geometry of density structures affecting the escape of scattered light, that is not taken into account in our radiative transfer model. Alternatively, we also discuss the capacity of these \HI lines to accurately trace the accretion energy of embedded systems in Section \ref{sec:disc_Macc_vs_Mejec}.

We stress that, for embedded protostars, an approach combining the modelling of NIRSpec and MIRI spectra with high-angular-resolution ALMA observations can provide a robust methodology to estimate the total attenuation of circumstellar emission lines. This method explicitly accounts for the role of scattering, which is crucial when studying the accretion/ejection activity of these systems. In principle, such an approach, which simultaneously models the IR and millimeter emission, can also provide constraints on the dust properties of protostellar envelopes, notably through the reproduction of the silicate absorption feature in the MIRI wavelength range and the millimeter dust emissivity spectral index measured with ALMA and NOEMA. However, this would require a dedicated exploration of the dust grain properties and their evolution in dense protostellar environments, which is beyond the scope of the present study. We therefore adopt a simple and illustrative dust prescription for the SMM3 circumstellar environment, rather than attempting to derive its dust properties self-consistently. In particular, our adopted dust model differs from the KP5 dust prescription of \citet{Pontoppidan2024a}, notably in its grain size distribution and treatment of ice-coated grains, resulting in differences in the detailed reproduction of the SED and ice absorption features. Nevertheless, additional modeling using the KP5 dust prescription shows that the total attenuation at the wavelengths of the three \HI accretion lines agrees within 15\% with our standard model, leaving our main conclusions regarding the inferred accretion luminosities unchanged (see Appendix \ref{app:SED} for further details).



\section{Discussion}
\label{sec:discussion}

\subsection{Constraints on the mass accretion of SMM3}
\label{sec:disc_Macc_vs_Mejec}

A star located on the birthline of \citet{Palla1993} of a mass of $0.4-0.5\,M_\odot$ (\ie the dynamical mass we constrained for SMM3) corresponds to a luminosity of L$_\star\sim\,1.8-2.8\,L_\odot$ (and roughly to a $3 R_\odot$ radius). The accretion luminosity obtained subtracting this latter luminosity from the total central luminosity $L_{\textrm{tot}}=10.5\,L_\odot$ of the best SED model of SMM3 would yield an accretion luminosity of L$_{\textrm{acc}}\sim\,7.7-8.7\,L_\odot$, and a mass accretion rate of $\dot{M}_{\textrm{acc}}\,\sim\,1.6-2.3\times10^{-6}\,M_\odot\,\textrm{yr}^{-1}$ for this range of stellar mass, where we used the relation that links the mass-accretion-rate-related release of gravitational potential to the accretion luminosity \citep{Hartmann1994,Gullbring1998} for a stellar radius $R_\star$ of 3$R_\odot$, and a disk truncation radius of 3$R_\star$. Additionally, the detection of CO overtone emission in SMM3, \ie a NIR spectral characteristic that seems to be prototypical of Class 0 systems \citealt{LeGouellec2024a}, suggests that this system is indeed actively accreting.    
However, we note that using evolutionary tracks implementing a constant accretion rate such as those of \citet{Palla1993} does not reflect the complex effects of accretion history onto stellar properties (\citealt{Siess1997,Baraffe2017,Kunitomo2017,Amard2023,Jorgensen2026}; see also the recent works about 3D MHD simulations of low-mass protostar formation such as \citealt{Bhandare2020,Ahmad2024}).
The estimates of mass accretion rates in SMM3 cited above correspond to a ejected-to-accreted mass ratio of $\sim\/1/10$, where we summed the 3 phase components of the jet-based ejected mass computed in Section \ref{sec:results_jet_energetics}. This result is consistent with the related literature of Class 0/I protostellar systems \citep{Ellerbroek2013,LeeCF2020}.

Estimating the mass accretion rate of embedded protostars is a challenging process, given that the UV-radiated accretion energy is totally extincted and thus cannot be calibrated against the luminosity of the common emission lines tracing the accretion. In this regard, exploring the synergies between the observational diagnostics that constrain the SED-modeled total central luminosity (\ie the dynamical mass from molecular emission line tracing the disk Keplerian kinematics, disk inclination, and geometry of the protostellar system's density structures such as outflow cavities) can provide a complementary view that of the measurement of the luminosities and kinematics of the infrared accretion tracers (\HI lines, CO overtone bands). Determining the accretion luminosity of Class 0 protostellar systems from infrared \HI emission lines relies on our capacity to accurately correct for the total attenuation along the infrared photons' path. It was shown above that in SMM3, the dominance of scattered light (up to $\sim30\,\mu$m) needs to be taken into account and hinders us from using the intrinsic \HI line ratio. The use of a grid of radiative transfer models that estimates the total attenuation of (circumstellar) photons is a promising solution, but requires fine-tune modeling of the spatial distribution of the different density substructures and dust grain properties (that set notably the albedo, and infrared extinction slope) of the different elements of the system (disk, envelope, outflow cavities). These requirements can explain why in SMM3, the corrected \HI line luminosities are still lower than expected. 

Another hypothesis is that in this system \HI lines are intrinsically sub-luminous. 
Indeed, the scaling relations from the literature that link \HI line luminosities with $L_{\textrm{acc}}$ were calibrated against PMS stars and not Class 0 protostars, where the potentially different accretion mechanism(s) may affect such scalings \citep{LeGouellec2024a}. These PMS-calibrated scaling relations also often lack coverage of the $L_{\textrm{acc}}\,\geq 1\,L_\odot$ regime \citep{Muzerolle1998,Alcala2017,Tofflemire2025,Fiorellino2025,Shridharan2025}, which is characteristic of Class 0 systems. Higher spectral resolution of these infrared accretion tracers are required to meticulously investigate the kinematics of the \HI and CO overtone emitting gas in Class 0s, and build up an accretion scenario to be compared to more evolved systems. For example, with the current JWST NIRSpec data we cannot reliably determine whether the blueshifted \HI emission is from a wind component or an infalling-component-related redshifted absorption. The blueshift is indeed high and may not be explained in its entirety by a Doppler shift off scattering surfaces moving upward in the blueshifted outflow cavity. There are also some hints of a double peak profile in the \Paalpha emission line, which higher spectral resolution observations could further investigate.

Finally, we note that time variability in the accretion ejection process can also affect these diagnostics, since the different datasets we built the SMM3 SED from were obtained at different epochs. In fact, the spatial morphology of the large-scale (\ie 1000-8000 AU) blueshifted outflow as seen in the ALMA CO data of \citet{Tychoniec2021} and the JWST NIRCAM images of \citep{Green2024} show hints of time variability. More especially, the NIR images clearly show a successive east–west alternation of arc-shape shock working surfaces, regularly distributed from the driving SMM3 protostar (see Appendix \ref{app:large_scale_outflow}). This may suggest that accretion is also variable over time, meaning that our \HI line-based accretion estimate may depend on the timing of the observations within stochastic variations between burst and quiescent phases.
However, while predicted by theory \citep[\eg][]{Pantolmos2020}, the link between accretion and ejection variability remains not fully established \citep{Hodapp2026}.
Additionally, comparing our JWST NIRSpec data with the Keck MOSFIRE data presented in \citet{LeGouellec2024a} (see Appendix \ref{app:NIR_variability}, Figure \ref{fig:spec_source_Keck}), we find that the source shows a stronger NIR excess in 2022 than in 2023, with a different $K$-band spectral slope. More generally, studying the time variability of the accretion and ejection processes in these Class 0 systems at NIR wavelengths would provide valuable complementary diagnostics of protostellar evolution. Indeed, single-epoch observations systematically miss the time-dependent behavior of these processes and therefore provide only a partial view of the overall mass and angular-momentum budget.

\subsection{The Jet/wind stratification of SMM3 analyzed in light of mass-ejection theories}
\label{sec:disc_ejection_theories}

\subsubsection{SMM3 blueshifted jet stratification}

We saw in Section \ref{sec:results_jet_collimation} that the SMM3 blueshifted jet exhibits a clear stratification, \ie relative level of collimation, between the different NIR gas tracers of \Ht, CO, and \FeII emission lines and their respective velocity. Additionally, the \Ht pure rotational emission lines traced by MIRI \citep{vanDishoeck2025}, and the ALMA rotational CO ($2\rightarrow 1$) data cube also show a net wider spatial extent, and lower velocity than these NIR tracers. This latter one is likely to trace the entrained low-velocity wind and/or envelope swept-up by the central higher velocity ejected gas. Our analysis of the ALMA rotational CO emission, together with previous sub-millimeter CO studies of SMM3 \citep{Yildiz2015}, yields mass-outflow rates that are higher than the mass-ejection rate derived from our NIR observations. This suggests that entrained molecular gas may represent a substantial fraction of the total mass carried by jet/outflow systems.

As discussed in the analysis of the DG Tau B and TMC1 Class I protostars by \citet{Delabrosse2024} and \citet{Tychoniec2024}, the envelope and low-$J$ pure-rotational \Ht lines seem to be far away from the central high velocity jet. These \Ht pure rotational lines could have a contribution from the entrained envelope, although they trace a medium that is $\sim$10\,km\,s$^{-1}$ faster than the CO millimeter line in SMM3, and only marginally slower ($\sim$5-10\,km\,s$^{-1}$) than the ro-vibrational NIR \Ht lines, as for the LOSs along the NIR \Ht jet. The \Ht ro-vibrational lines should not have envelope contribution since it is much more collimated than the millimeter CO gas and \Ht pure-rotational lines.
Interestingly, if we extract the \Ht lines from the NIRSpec data cubes with apertures located further away from the central jet (opening the ``V''-shape structure aperture extraction displayed in Figure \ref{fig:H2_apertures_jet}), we obtain lower \Ht velocities by $\sim10$\,km\,s$^{-1}$, and cooler excitation temperatures by $\sim$200\,K and $\sim$500 \,K, for the warm and hot components, respectively. This material thus also traces outflowing gas, but at lower velocities, which is consistent with the velocity stratification we observe.

Such stratification has been observed with JWST toward more evolved Class~I protostars and Class~II objects \citep{Delabrosse2024,Tychoniec2024,Pascucci2025,Narang2026b}. However, compared with recent JWST studies of low-mass Class~0/I jets and outflows where CO fundamental ro-vibrational emission seems associated with shocks along with \Ht emission \citep{CarattioGaratti2024,Federman2024,Rubinstein2024,Narang2024,LeeS2026,Narang2026a,Hodapp2026,Tychoniec2026}, this is, to our knowledge, the first clear identification of such CO emission tracing a continuous, collimated, high-velocity protostellar jet. More specifically, the CO emission traces a jet component exhibiting an intermediate degree of collimation and velocity between the \Ht ro-vibrational layer and the central atomic jet. We note that HH~30 also exhibits a collimated jet traced by \FeII, enclosed by a wider-angle emission component seen in \Ht and CO\,$v=1\rightarrow0$; however, contrary to SMM3, the \Ht emission in HH~30 lies interior to the CO cone. Observations of wind-related CO fundamental absorption in Class~I and Class~II systems, which is thought to arise from a wider-angle component than the CO jet observed in SMM3, reveal lower Doppler shifts but line broadenings consistent with CO tracing high-velocity gas \citep{Herczeg2011}. The detection of both collimated and wide-angle CO components across different evolutionary stages may therefore indicate that CO survives over a broad range of physical conditions within protostellar winds and jets. This further supports the idea that molecular and atomic ejecta trace different layers of a common jet/wind structure.

The critical number density of the CO\,$v=1\rightarrow0$ lines can be estimated with their typical Einstein coefficients ($A_{ij}$), and the collisional rate coefficients ($\gamma_{ij}$) with the most likely collider element, from the typical ratio $A_{ij}/\gamma_{ij}$. For the CO\,$v=1\rightarrow0$ ladder we trace with NIRSpec, the Einstein coefficients are typically $\lesssim20\,$s$^{-1}$, and following the results from \citet{Thi2013}, the typical collisional rate coefficients with \Ht as a primary collider and for temperatures around $\sim\,1000-2000$K equals to $\sim10^{-13}-10^{-12}\,$cm$^{3}$\,s$^{-1}$. This yields a typical critical number density of $\leq 2\times10^{13}-2\times10^{14}$\,cm$^{-3}$. \citet{Rubinstein2024} argued that these densities are too high for vibrational excitation in the outflows, and that the ro-vibrational CO emission they observe in their sample must come from the denser inner disk, whose emission gets scattered in the cavities. However, the velocity and morphology of the SMM3 CO fundamental emission clearly points toward a jet origin, as opposed to the spatial extent of the accretion tracers we detect (\HI emission lines and the CO overtone emission). These latter ones exhibit a circumstellar origin whose light is scattered. The molecular jet emission in SMM3 must thus be explained with a stratified picture in density and temperature, as well as with the appropriate irradiated shock chemistry. However, we emphasize that this environment hosts shocks propagating at velocities of $\lesssim30$\,km\,s$^{-1}$ (see Section~\ref{sec:disc_shock_model_comp}), which are capable of generating their own radiation field \citep{Lehmann2020,Lehmann2022}. 
Following the approach of \citet{Goicoechea2026}, a shock velocity of $30$ km\,s$^{-1}$ and pre-shock density of $10^{4}$ cm$^{-3}$ would yield a shock-induced FUV radiation field $G_0^{\rm{shock}}$ of $\sim$ 50.
In addition, the high-velocity jet is directly exposed to external radiation produced by accretion onto the central source. Under such conditions, the UV and infrared radiation field is also expected to contribute to the excitation of the CO ro-vibrational emission through IR pumping \citep{GonzalezAlfonso2002,Blake2004,Buiten2024}. Evidence for this mechanism has recently been reported in the CO emission of the Class~0 protostar S68N \citep{LeGouellec2025}, as well as in SO$_2$ observations toward the Class~0 protostar NGC~1333 IRAS~2A \citep{vanGelder2024a}. However, the CO excitation in SMM3 appears to differ from that in S68N. In SMM3, a fit using an isothermal single-slab component model provides satisfactory results, whereas sub-thermal excitation of the $v_{u}\geq2$ levels was observed in S68N.

Finally, the morphology of the SMM3 jet and outflow may provide further evidence for jet precession, which could also influence the entrainment of the surrounding molecular gas. Precession of protostellar jets has been reported in several sources (e.g. \citealt{Podio2016,Lefevre2017,Bajaj2025,Federman2026}) and can result from tidal interactions between a circumstellar disk and a companion on a non-coplanar orbit, which induces disk precession and consequently evolution in the jet launching direction with time (e.g. \citealt{Terquem1999,Masciadri2002}). In particular, \citet{Federman2026} report evidence of jet precession and deflection in the Class 0 source B335, illustrating how changes in the jet propagation direction can lead to complex jet/outflow morphologies. As the jet propagates through the outflow cavity, such changes in its direction may also cause it to interact with the cavity walls, potentially producing localized shocks and asymmetric heating of the surrounding material. Similar asymmetries in the morphology of outflow cavity walls have been reported in Orion protostars by \citet{Habel2021}. This scenario may also apply to SMM3: the large-scale bending of the CO outflow, together with the lateral structures observed along the blueshifted jet in the NIRCam images, suggests that the jet may undergo some degree of precession (see Appendix \ref{app:large_scale_outflow}). Interestingly, both the \Ht and \FeII emission also exhibit a similar increase in radial velocity with distance from the driving source, of approximately 10 km\,s$^-1$ over 500 AU, which could potentially reflect changes in the jet orientation due to precession along the line of sight. Furthermore, the NIRCam F480M image shows a possible asymmetry between the two sides of the blueshifted outflow cavity, with its south-western edge appearing brighter. This could reflect enhanced shock heating resulting from the interaction of a precessing jet with the cavity wall, although this interpretation remains tentative. Such interactions could contribute to the asymmetric entrainment of the surrounding molecular gas.

\subsubsection{Comparing the \Ht excitation with grid of shock models}
\label{sec:disc_shock_model_comp}

Similarly to the recent JWST literature analyzing the jet/outflow system of low-mass Class 0/I protostars, we compare the JWST NIRSpec and MIRI detected emission lines to grids of shock models, \ie the shock model grid of \citet{Hollenbach1989} for the jet atomic phase \citep{CarattioGaratti2024,vanDishoeck2025,Devaraj2026}, and the grid of \citet{Kristensen2023} for the molecular phase traced by the \Ht pure-rotational and ro-vibrational lines \citep{LeGouellec2025,Navarro2025,Skretas2025,Devaraj2026}. Details on these comparisons are presented in Appendices \ref{app:H2_jet} and \ref{app:atomic_jet}, for the molecular phase traced by the \Ht lines and the atomic phase, respectively.

The atomic lines (\ie the \SI line at 25.249 $\mu$m, \ClI line at 11.33 $\mu$m, and the \NeII line at 12.81 $\mu$m) yield the following shock properties of pre-shock density of $\sim\,6-8\times10^{4}\,$cm$^{-3}$ and shock velocity $\sim\,35-45\,$km\,s$^{-1}$.
The \Ht excitation can be well reproduced shocks of moderate velocity of $\sim\,10-30\,$km\,s$^{-1}$, weakly magnetized with $b\leq1$ (although poorly constrained; with $b\,=\,B\,(\mu \textrm{G})/\sqrt{n_{\textrm{H}}\,(\textrm{cm}^{-3})}$), of pre-shock density of $\sim\,10^{4}-10^{5}\,$cm$^{-3}$, and with a clear preference for significant external irradiation with $10^{2}-10^{3}$ of $G_0$ values favored (several shock types are compatible, \ie $C-$, $CJ-$, $C^\star$, and $J$ type; see Appendix \ref{app:H2_jet}). The radiation field likely originates from the central protostar and the associated accretion energy radiated away, with local shocks potentially providing an additional contribution. 

We can compare these results with other JWST observations of protostellar shocks. The jet toward the SC source of the very embedded S68N Class 0 protostar presented by \citet{LeGouellec2025} exhibits more energetics shocks that impinge directly on the denser outflow cavity walls seen in dust emission with ALMA, while in SMM3 our results suggest we trace the shocks between the central atomic jet and the low-velocity wind filling up the low-density wide-angle outflow cavity. With only MIRI observations of the wide-angle \Ht wind of a sample of Class I protostars, \citet{Skretas2025} seemed to favor low-velocity $C-$ type shocks, while the shocks appears more energetics in the Class 0/I protostar L1527 \citep{Devaraj2026}. In their analysis of the more evolved Class I protostar HH 46, \citet{Navarro2025} found that the \Ht emission from that source arises from expanding bow shocks between the jet and/or wide-angle winds interacting with the ambient medium and cavity walls. SMM3, by contrast, lacks clear evidence of the distinct bow-shock morphologies observed toward HH 46.
There thus seem to be fundamental differences in the properties of the jet IR tracers between Class 0 and more evolved Class I protostars. Younger sources exhibit \Ht emission related to higher energies and more collimated material along the central atomic jet (\eg HH 211, \citealt{Ray2023,CarattioGaratti2024}), while in more evolved sources the \Ht emission and cavity widen, and the jet is no longer molecular.
Serpens SMM3 seems to belong to the former category, especially given its ro-vibrational CO and \Ht collimated jet emission.
Such a scenario, in which the hot material we observe is swept up by internal jet shocks, also appears consistent with recent ALMA observations of colder molecular gas spatially associated with jet bow shocks \citep{BlazquezCalero2026,Tafalla2026}.

We also stress that the shock models in the \citet{Kristensen2023} grid that best reproduce the JWST observations do not necessarily reach stationarity within timescales compatible with the spatial extent of the \Ht and CO emission we observe in the IFU data. While we do select shock models that have a typical width consistent with the molecular jet emission of SMM3, this is not done all the time in the literature (see more details in Appendix \ref{app:H2_jet}). Shock structures of short dynamical timescales in SMM3 ($\ie\,\leq\,100$ yrs) propagating at the base of the protostellar jet may not have reached stationarity yet. To reliably interpret these JWST data, developing non-stationary shock models will thus be necessary \citep{Lesaffre2004a,Lesaffre2004b}, but this lies beyond the scope of this work.

The origin of the CO fundamental lines raises several interesting questions regarding the nature of shocks propagating along the blueshifted jet of SMM3. CO and \Ht\footnote{We also note that CO$_2$ gas is observed in the MIRI observations at 15 $\mu$m, with a clear elongation along the jet, and blueshifted velocities. However, the lower angular resolution hinder us from comparing its collimation with the NIRSpec CO and \Ht.} could trace the same shocks, fundamentally oblique, at different depths along the shock propagation axis, \ie at different density, velocity, and temperature. The critical number density of the CO fundamental lines is higher than \Ht (although IR-pumping would lower this density criteria). A dense and thin (and indicated by the small equivalent surface area of the slab models obtained in Appendix \ref{app:CO_jet}) layer of gas close to the shock front would be bright in CO, and then all the post-shock regions at the downstream of the shocks would be dominated by \Ht emission. Such common shock origin of \Ht and CO ro-vibrational is meant to be verified with radiative transfer calculation post-processing the shock model calculations (providing local temperatures and densities of the different species) such as the recent \citet{Kristensen2023} grid. Such work will require to self-consistently computing the transfer of the CO IR line forest and excitation mechanisms (collisions, UV- and IR-pumping; \citealt{Krotkov1980,vanDishoeck1988,Brittain2007}), along the shock propagation axis. This will determine whether the molecular layer we see around the atomic jet is part of the same shock expanding outward, or if these layers are intrinsically launched separately from different regions of the launching zone in the disk. In other words, if the molecular gas is entrained/post-shock material, or if it originates from the disk at different radii. The recent analysis of the HH211 jet performed by \citet{CarattioGaratti2024} proposed that the sub-dominance of the energetics of the atomic jet component with respect to the \Ht jet component supports the latter scenario. Other Class 0/I protostars seem to rather favor the former scenario \citep{Federman2024}, suggesting that the relative contribution of entrained post-shock material and independently launched molecular gas may depend on a combination of evolutionary stage, mass-ejection rate, system geometry, magnetic-field strength, and the coupling between the disk and stellar magnetic fields, making the problem intrinsically complex.

\subsubsection{Comparisons with literature mass-ejection theories}

A proper physical-chemical modeling is required to quantitatively interpret the strong collimation and stratification in velocity and chemical tracers observed in the blueshifted jet of SMM3. In particular, such modeling would be needed to assess how the distinct molecular and atomic jet components relate to the different proposed jet-launching mechanisms, including magneto-hydrodynamic (MHD) disk winds \citep{Pelletier1992,Pudritz2007,Konigl2010,Salmeron2011}, winds launched at the interface between the stellar magnetosphere and the inner disk \citep{Shu1988,Shu1994,Shu2000,Najita1994,Shang2007,Zanni2013}, and accretion-powered stellar winds \citep{Matt2005,Matt2008,Romanova2005}. From our observations, several results can help to discuss the ejection mechanism at play, \ie the magnetic lever arm parameter, spatial origin of the molecular jet, and the specific angular momentum of the jet.

From the jet analysis and SED modeling of the system realized above we estimate a $\dot{M}_{\textrm{acc}}$/$\dot{M}_{\textrm{jet}}$ ratio of $\sim\,9-12$, which approximate the magnetic lever arm parameter, that relates the extracted angular momentum and magnetic poloidal acceleration assuming no angular momentum loss and energy conservation along the streamline of ejection \citep[\eg][]{Shu2000,Ferreira2006,Pudritz2007}. Using Equation 4 of \citet{LeeCF2020}, and a total jet velocity of 260\,km\,s$^{-1}$ (\ie the LOS velocity shift of \FeII of 120\,km\,s$^{-1}$ at the base of the jet in Figure \ref{fig:jet_vel_width}, before ballistic deceleration, de-projected for the system inclination), this corresponds to a range of jet launching radius of $6.7\pm2.3\,R_\star$ (still adopting $R_\star = 3\,R_\odot$, an inclination of $62.8\pm6.4^{\circ}$, and $M_\star=0.45\pm0.1\,M_\odot$).

The presence of molecules (especially CO) along the high-velocity jet can also provide important constraints on the spatial origin of the ejected material. Dust grains are not expected to survive in the innermost regions between the stellar magnetosphere and the inner disk edge due to the high temperatures. If the ejecta are dust-free, FUV irradiation is no longer efficiently shielded, promoting the photodissociation of molecules, while the formation of \Ht on dust-grain surfaces --- to which the chemistry and survival of CO are closely linked --- can be strongly hindered. Nevertheless, physical-chemical studies have shown that molecule formation and survival remain possible even in irradiated, dust-poor jets \citep{Raga2005,Tabone2020}. The presence of refractory material in the atomic jet such as Fe and Ni also suggests that dust must be involved at some location of the jet launching and/or propagation process, but no dust emission is seen in the jet in the MIRI data \citep{Tychoniec2026}.
In their physical-chemical dusty MHD jet/wind model, \citet{Panoglou2012} predicted that for a typical mass loss rate of 1 to 5 $\times10^{-6}\,M_\odot\,\rm{yr}^{-1}$ and velocities up to $\sim100\,\rm{km}\,\rm{s}^{-1}$ representative of Class 0 protostars, CO gas launched from $0.2-1$ AU radius should at least partially survive photodissociation thanks to the wind-attenuated self-shielding of \Ht and CO. Such mass loss rates are higher than the jet mass loss rate of SMM3, but the densities encountered in the jet (see Appendices \ref{app:H2_jet} and \ref{app:atomic_jet}) at a few hundreds of AU are comparable to these \citet{Panoglou2012} models.
Intrinsic ejection of \Ht and CO in SMM3 thus remains plausible, but remains to be quantitatively explored.

One could also ask whether the CO and \Ht ro-vibrational layers observed in SMM3 may originate farther out in the disk, \ie beyond the dust sublimation radius, launched by MHD disk-wind where small dust grains can be lifted and shield molecules from the stellar and accretion UV field. 
However, de-projected velocities of the \Ht and CO ($v=1\rightarrow0$) lines seem be too high to come from a pure disk wind driving scenario since their launching radius would be much further from the atomic jet launching radius. Therefore, at least a partial entrainment (if not intrinsically launched) of surrounding molecular gas by the atomic jet must be invoked, through the shock interaction layers with the envelope, circumstellar, or lower-velocity wind \citep{Raga1993,Tabone2018,Liang2020,Rabenanahary2022}. 
Such entrainment would affect mainly the CO, which is confined to the continuous collimated jet, whereas the \Ht is more widely distributed. CO may be able to survive the conditions encountered along the high-velocity jet, while the \Ht in the jet region could be dissociated by radiation and shocks. This hypothesis does not explain why there is no extended ro-vibrational CO observed at wider opening angles co-spatial to the \Ht emission.
A jet component propagating shocks in a collimated high velocity structure has thus to be taken into account alongside a potential disk wind in order to properly model the physics and chemistry (\ie molecules abundances, excitation, and radiative transfer) of the SMM3 jet system \citep{Tabone2018,Rabenanahary2022}. 
In addition, contrary to HH~211 \citep{CarattioGaratti2024} and L1448-mm (Navarro et al. in prep), where mass ejection appears to be pulsed, producing knotty jet emission in the \Ht and CO IR lines, SMM3 exhibits a continuous spatial distribution of these IR emission lines within the spatial extent of the NIRSpec field of view, suggesting a steady-state launching scenario within the dynamical timescales we probe.

Finally, we highlight that measurements of the rotation of the different phases of the NIR jet via high spectral resolution integral field spectroscopy would be extremely valuable to constrain further the launching mechanisms and potentially the total angular momentum extracted from the inner regions by the jet. This would be highly complementary to recent ALMA measurements \citep{LeeCF2017c,Louvet2018,deValon2020,deValon2022,LópezVázquez2024a,LópezVázquez2024b,Kim2026}, and tentative HST detections of jet rotation \citep{Bacciotti2002,Coffey2007}.
The current VLT-ERIS and forthcoming capabilities of ELT-METIS would enable such measurements thanks to higher spectral resolution, and the uniqueness of the SMM3 NIR jet can represent an interesting target to explore launching mechanisms.

\subsection{Evolutionary status of the SMM3 system}
\label{sec:disc_evolution_SMM3}

Our analysis suggests that SMM3 is broadly consistent with a late Class~0 protostar. The best-fit SED model indicates the presence of a still massive envelope, whose mass remains larger than that of the central protostar, satisfying one of the main criteria defining the Class~0 evolutionary stage \citep{Andre2000}. At the same time, the mass accretion rate derived from the total luminosity of the best SED model appears significantly lower than expected for a system surrounded by $\sim1\,M_{\odot}$ material. In this context, it is noteworthy that \citet{Hartmann2025} recently argued that many Class~0 protostars may in fact exhibit relatively low accretion luminosities. Our SED modeling indicates that the intrinsic central luminosity required to reproduce the observations is larger by a factor of $\sim2$ than the observed bolometric luminosity, implying that a substantial fraction of the accretion energy is not reprocessed and/or obscured before escaping the system, notably throughout outflow cavities. This effect may naturally contribute to the systematically low protostellar luminosities discussed by \citet{Hartmann2025} (see also \citealt{Palau2024}).

The evolutionary interpretation of SMM3 is nevertheless complicated by the strong impact of geometry on SED-based classifications. Highly inclined systems can mimic younger evolutionary stages because of enhanced extinction and scattered-light effects \citep{Young2005,Crapsi2008,Federman2023a}. In this regard, the combination of SED modeling with ALMA measurements of the disk inclination, resolved extinction profiles, and scattered-light via near-infrared imaging provides a critical approach to break degeneracies between inclination and evolutionary stage. Although SMM3 exhibits a high inclination and a mass accretion rate intermediate between typical Class~0 and Class~I values, the substantial envelope mass still favors a late embedded phase rather than a genuine Class~I source. The mass infall rate derived from our best-fitting radiative transfer model is four times higher than the value inferred from the 1.3 mm ALMA 12-m-to-ACA flux ratio (i.e. the ratio of small- to large-scale flux, which is $\sim0.8$ in SMM3), following the method of \citet{Federman2023a}. This discrepancy suggests that the best-fitting model requires a larger fraction of the total envelope mass to be concentrated at small scales than would be expected from the envelope mass estimated for SMM3.

Assuming the current accretion rate derived in Section~\ref{sec:disc_Macc_vs_Mejec}, the central protostar could not have assembled its present mass within the typical duration of the Class~0 stage, of order $\lesssim10^{5}$ yr. This strongly suggests that the source experienced higher accretion rates in the past, consistent with a scenario in which protostellar accretion is intrinsically time variable \citep{Fischer2023,ContrerasPena2025b}, or much higher at the beginning of Class 0 stage. Such an evolutionary picture may also be reflected in the outflow properties of SMM3. Compared with systems such as HH~211 \citep{CarattioGaratti2024} and HH~46 \citep{Navarro2025}, the atomic jet in SMM3 carries energetics comparable to those traced by the \Ht component, suggesting that SMM3 is a Class 0 source that may be transitioning toward an outflow structure more typical of Class~I protostars, where the atomic jet progressively becomes more dynamically important relative to the molecular component.

\section{Conclusions and summary}
\label{sec:ccl}

We analyze new James Webb Space Telescope NIRSpec 1.7–5.3\,$\mu$m observations of the SMM3 Class 0 protostellar object located in the Serpens Main star forming region. This source exhibits the prototypical characteristics of young protostellar embedded systems, and both of its NIR-based accretion and ejection tracers are analyzed concurrently.
Our conclusions and results concerning this protostar are summarized as follows:
\begin{itemize}

\item The SMM3 blueshifted NIR high velocity jet exhibits a clear stratification in both velocity and collimation, progressing from the fast and highly collimated atomic jet, to the intermediate CO fundamental ro-vibrational component, and finally to the slower and wider-angle \Ht emission surrounding the jet axis. A collimated fast ($\sim\,80-120$ km\,s$^{-1}$ line-of-sight velocity shift) central jet is seen with the \FeII lines. The CO fundamental ro-vibrational lines ($\Delta v$=1) also exhibit a fast central collimated structure (line-of-sight velocity shift of $\sim\,55$ km\,s$^{-1}$). Then, the \Ht ro-vibrational lines exhibits a narrow "V"-shape structure surrounding the collimated high-velocity jet, at line-of-sight velocity shift of $\sim\,20-40$ km\,s$^{-1}$. 

\item The \Ht Near-IR ro-vibrational emission lines seem to trace the shock interaction layers between the high velocity atomic jet and the low-velocity winds filling out the outflow cavity. The shock modeling of the \Ht emission suggests the shocks are marginally magnetized ($b\leq1$ with $b\,=\,B\,(\mu \textrm{G})/\sqrt{n_{\textrm{H}}\,(\textrm{cm}^{-3})}$), of pre-shock volume density $n_{\textrm{H}}\,\sim10^{4}-10^{5}$ cm$^{-3}$, externally irradiated with $G_0\sim10^{2}-10^{3}$, and low-velocity shocks $\sim\,10-30$ km\,s$^{-1}$.

\item The CO fundamental ro-vibrational lines trace an intermediate layer in the high-velocity jet between that of the ones traced by the \Ht ro-vibrational lines and the \FeII lines. We model these CO emission lines along the jet with LTE isothermal slab models, and found the emission is optically thick, with typical column density values $\sim\,10^{17}-10^{18}\,\textrm{cm}^{-2}$, and kinetic temperatures of $\sim\,1500-2000$K.

\item The force and mass budget carried out by the atomic and \Ht components of the jet dominate over the CO ro-vibrational. The average total mass ejection rate of the SMM3 blueshifted jet is $\sim1.9\times10^{-7}\,M_{\odot}\,\textrm{yr}^{-1}$.

\item The morphology of the accretion tracers detected in emission (\ie \Brgamma, \Paalpha, \Brbeta \HI emission lines, and CO overtone ro-vibrational lines of $\Delta v$=2) suggests that they consist mostly of scattered light emanating from the unresolved central regions of the disk. \HI emission lines share a consistent velocity shift with one another, of $-24$ to $-30$\,km\,s$^{-1}$. The line width of the \HI emission lines (\ie $\geq\,200$ km\,s$^{-1}$) is consistent with material originating from the innermost regions of the disk. The luminosity of the \HI emission lines de-reddened from their intrinsic flux ratio correspond to an accretion luminosity that is too low compared to the luminosity of the core, suggesting that most of the NIR flux is scattered, and that we could only correct for the extinction using \HI line ratios down to the last scattering surface.

\item We model the SED and Near-IR images of the SMM3 Class 0 protostellar core with a disk+envelope description using the MCFOST radiative transfer code. The system inclination, cavity geometry, the total mass and luminosity are well constrained by the synergy of the JWST and ALMA high resolution datasets. We find that the Near-IR is dominated by scattered light, which heavily biases the estimation of the intrinsic luminosity of the \HI emission lines coming from the most embedded regions. The central total luminosity constrained from the grid of radiative transfer models (\ie $10.5\,L_\odot$) yields a mass accretion rate estimate of $\dot{M}_{\textrm{acc}}\,\sim\,1.6-2.3\times10^{-6}\,M_\odot\,\textrm{yr}^{-1}$. 

\item We estimate the fraction of scattered light from the best radiative transfer model and estimate what could be the total attenuation affecting the NIR accretion tracers. This allows us to obtain higher attenuation of the \HI lines than that inferred from de-reddening their line flux ratio, but still lower compared to the expected accretion luminosity. This suggests that the \HI lines could be intrinsically under-luminous in SMM3 compared to what is expected from existing PMS-calibrated scaling relations between the \HI line and accretion luminosities. Alternatively, these relations may not be applicable to this Class 0 protostar.

\item While more detailed modeling is required to model the extinction from radiative model solutions, we highlight the high-complementarity of extinction measurements performed with the analysis of the 9.7 $\mu$m silicate absorption.

\item The properties of the SMM3 protostar constrained in this paper are consistent with this system being a late Class 0 protostar. It has already acquired a large fraction of its extrapolated final mass and its mass accretion rate was likely higher in the past.

\end{itemize}



\newpage
\begin{acknowledgments}
\indent
\textit{Acknowledgments:}
The authors thank B. Godard, S. Cabrit, C. Dougados for fruitful discussions. 
The authors thank Marcia Rieke for providing time from the NIRCam GTO allocation to make the observations presented and analyzed here (from JWST GTO program 1186). 
The authors thank Keith Miller and the Science Engagement Lab at Caltech / IPAC for the illustration presented in Figure \ref{fig:scheme_smm3}.
V.J.M.L.G. acknowledges support by the Spanish program Unidad de Excelencia María de Maeztu CEX2020-001058-M, financed by MCIN/AEI/10.13039/501100011033, and by the MaX-CSIC Excellence Award MaX4-SOMMA-ICE. 
V.J.M.L.G. acknowledges support by the European Research Council (ERC) under the European Union’s Horizon 2020 research and innovation program (grant agreement No. 101098309 - PEBBLES).
T.P.G. acknowledges funding support from the Next Generation Space Telescope Flight Investigations program (now JWST) via NASA WBSs 411672.07.04.01.02 and 411672.07.05.05.03.02.
A.C.G. acknowledges support from PRIN-MUR 2022 20228JPA3A ``The path to star and planet formation in the JWST era (PATH)'' funded by NextGeneration EU and by INAF-GoG 2022 ``NIR-dark Accretion Outbursts in Massive Young stellar objects (NAOMY)'', and by Large Grant INAF-2024 ``Spectral Key features of Young stellar objects: Wind-Accretion LinKs Explored in the infraRed (SKYWALKER)''.
This work was supported by the Thematic Action ``Physique et Chimie du Milieu Interstellaire'' (PCMI) of INSU Programme National ``Astro'', with contributions from CNRS Physique \& CNRS Chimie, CEA, and CNES.
PN acknowledges support from the ESO Fellowship and IAU Gruber Foundation Fellowship programs.
Part of this research by MN was carried out at the Jet Propulsion Laboratory, California Institute of Technology, under a contract with the National Aeronautics and Space Administration (80NM0018D0004).
All the {\it JWST} data used in this paper can be found in MAST: \dataset[10.17909/gcjj-n771]{http://dx.doi.org/10.17909/gcjj-n771}. 
\end{acknowledgments}

\textit{Facilities:} JWST/NIRSpec, JWST/MIRI, ALMA

\textit{Software:}  Astropy \citep{Astropy2013,Astropy2018,Astropy2022}, Specutils, matplotlib \citep{Hunter2007}, numpy \citep{vanderWalt2011,Harris2020}, pandas, scipy \citep{Jones2001,Virtanen2020}, emcee \citep{ForemanMackey2013}, Spectres \citep{Carnall2017} python packages. DS9 \citep{Joye2003}, CDS, VizieR, SIMBAD softwares.

\bibliography{ms}
\bibliographystyle{apj}

\newpage
\clearpage
\newpage


\appendix
\addcontentsline{toc}{section}{Appendix}
\renewcommand{\thesection}{\Alph{section}}

\section{\normalfont{Scheme of the NIR emission tracers of the SMM3 protostellar core}}
\label{app:scheme_SMM3}

\begin{figure*}[!tbh]
\centering
\includegraphics[scale=0.1,clip,trim= 0cm 0.0cm 0cm 0.0cm]{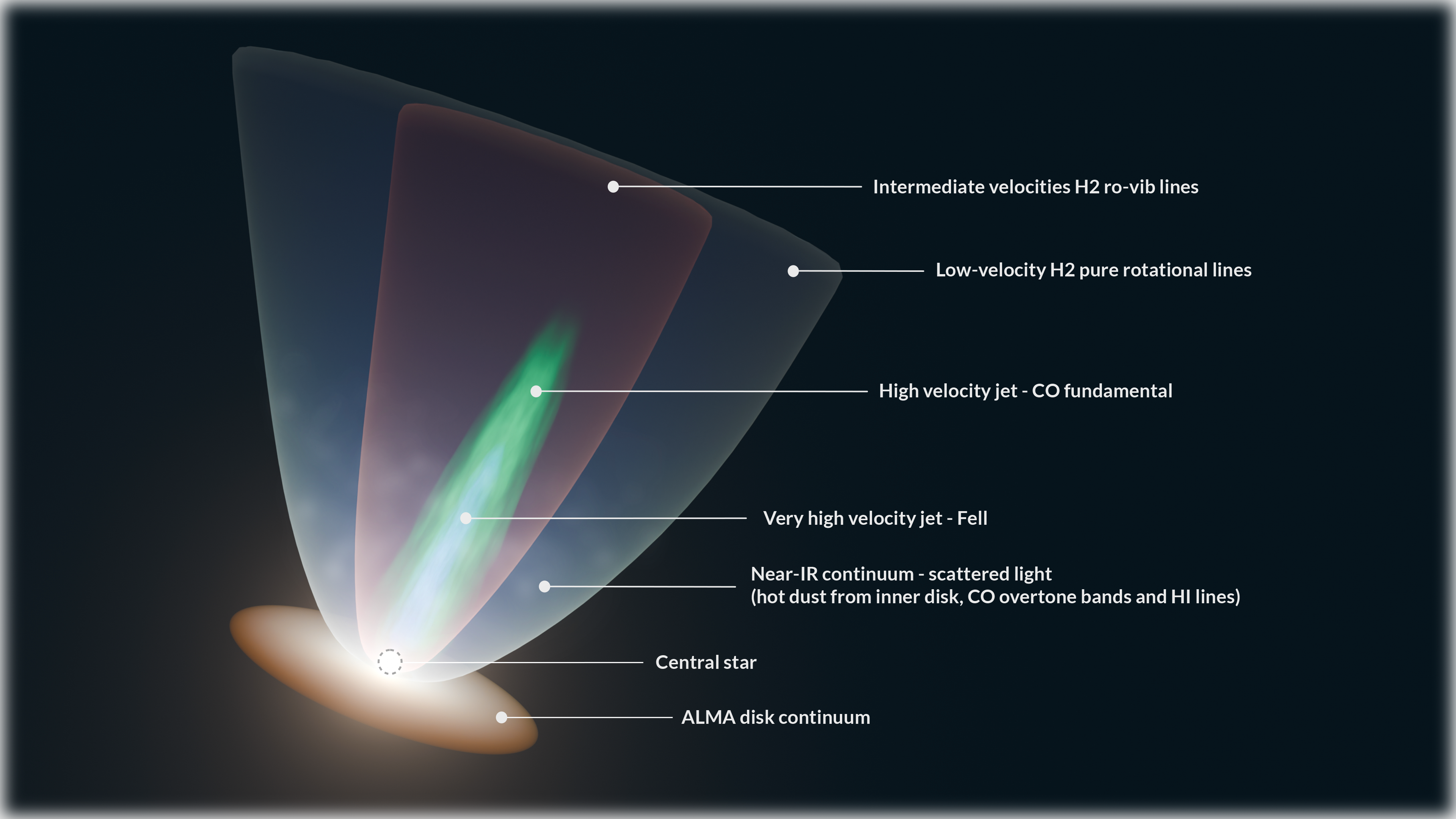}
\vspace{-0.3cm}
\caption{\small Scheme of the NIR view of the SMM3 system. The different ejection tracers and their relative phase probed are particularly highlighted. Image credit: Keith Miller.}
\label{fig:scheme_smm3}
\end{figure*}

Figure~\ref{fig:scheme_smm3} provides a schematic view of the JWST NIRSpec/MIRI emission tracers observed in the SMM3 protostellar core, highlighting the different accretion/ejection tracers and the corresponding region they probe.

\section{\normalfont{Large scale view of the SMM3 protostellar blueshifted flow}}
\label{app:large_scale_outflow}

\begin{figure*}[!tbh]
\centering
\includegraphics[scale=0.5,clip,trim= 3.5cm 0.0cm 5cm 0.0cm]{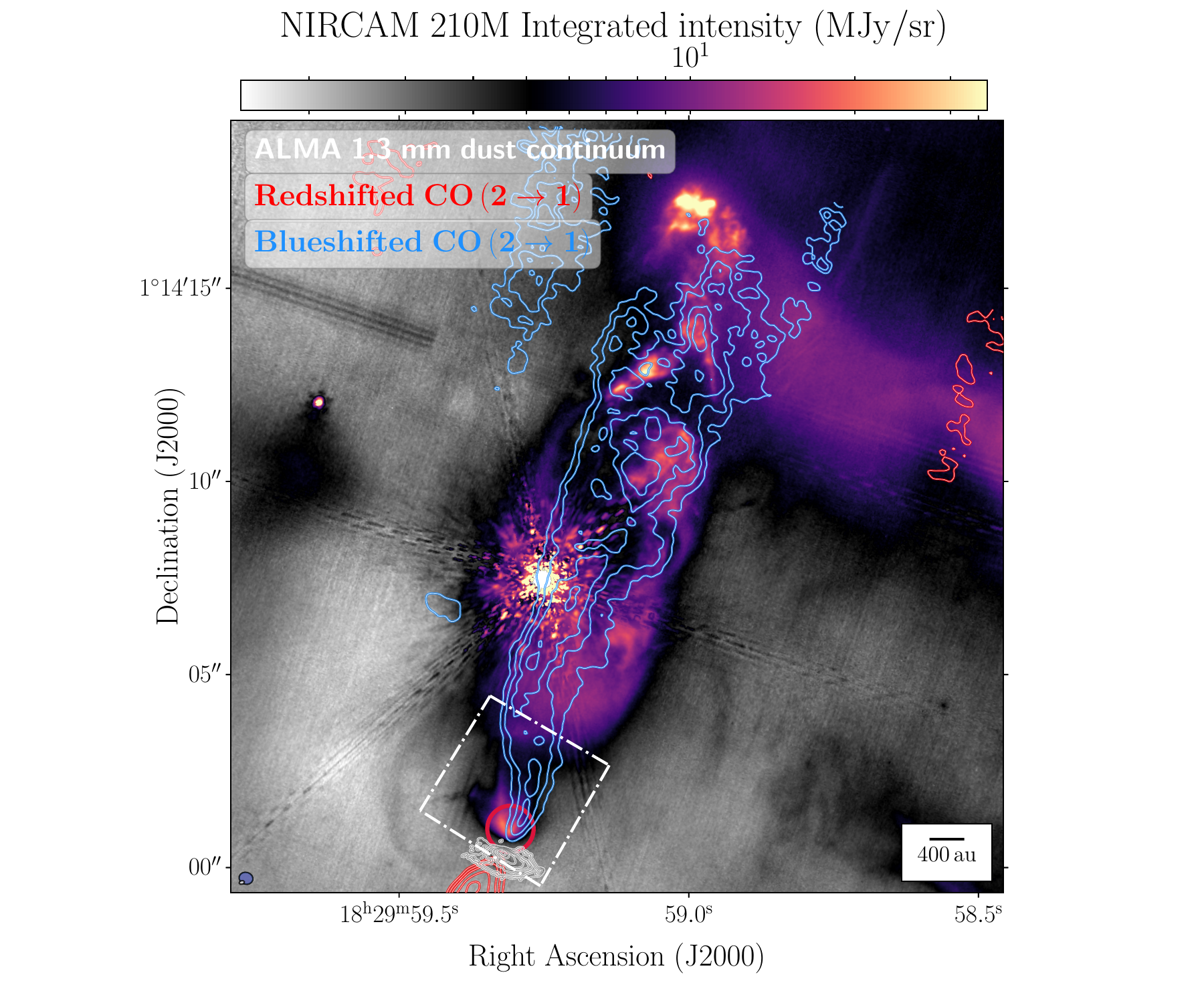}
\vspace{-0.3cm}
\caption{\small NIR view of the SMM3 protostellar core showing the large-scale image of Figure \ref{fig:nircam_alma_images}. The color scale corresponds to the JWST NIRCAM image taken with the F210M filter. The central star's PSF has been subtracted (see text).}
\label{fig:large_scale_nircam_map}
\end{figure*}

We present in Figure \ref{fig:large_scale_nircam_map} the large scale view of the blueshifted outflow and shock structures of SMM3, overlaying the NIRCAM 210M map with the ALMA CO emission. The PSF of the star ($18^{\rm{h}}29^{\rm{m}}59.25^{\rm{s}},\,1^{\circ}14^{\prime}07.48^{\prime\prime}$) has been removed with the VADOR package presented in \citet{Vigoureux2026a} in order to increase the visibility of the blueshifted outflow emission of SMM3. VADOR constructs an empirical model of each diffraction spike directly from the data. After subtracting the sky background (with the spikes and the circumstellar disk masked) and fitting the stellar center and spike orientations, each spike is sampled along a straight band. Each spike is modeled as the product of an amplitude and a transverse profile, both estimated using running medians along the spike, thereby assuming that its profile varies slowly with distance from the star. Close to the star, the granular structure is modeled using the median of corresponding structures from spikes belonging to the same family, at the period and orientation predicted by the spacing of the mirror segments. Overlapping spikes are fitted iteratively, and the final model is projected back onto the image and subtracted. This treatment was also applied on the NIRCAM images shown in Figure \ref{fig:nircam_alma_images}.

The CO outflow exhibits a noticeable bending within the first $\sim2000$--$3000$ AU from the source. In addition, further than $\sim3000$ AU, the NIRCam images reveal a side-to-side alternation of bright structures, most likely associated with \Ht ro-vibrational emission from shocked regions, which also correspond to local enhancements in the CO emission. These structures correspond to $\sim1000\,\rm{yr}$ timescales from the date of launching. Taken together, these morphological features suggest precession of the blueshifted jet, although this interpretation remains to be tested quantitatively, for instance using a companion-induced jet-precession model.

\section{\normalfont{Nature of the Eastern \Ht emission}}
\label{app:H2_east}

We extract the \Ht excitation diagram of the Eastern \Ht emission identified in Figure \ref{fig:emission_line_maps} as an ``arc-shaped structure'', and obtained column densities values of $\sim2\,\times10^{19}$\,cm$^{-2}$ and $\sim10^{17}$\,cm$^{-2}$, and rotational temperatures of $\sim\,700-750$\,K and $\sim\,3000-3200$\,K, for the warm and hot components of the \Ht excitation diagram two-components fit. Line-of-sight velocity shifts (with respect to the rest velocity of SMM3) of the $v\,=\,1\rightarrow0$ emission lines are between $-10$ and $-5$\,km\,s$^{-1}$. As for shock properties, comparisons with the \citet{Kristensen2023} grid (see Appendix \ref{app:H2_jet}) favors low velocity $10$\,km\,s$^{-1}$, intermediate pre-shock density of $10^{4}$\,cm$^{-3}$, irradiated ($G_0\,\geq\,10^{2}-10^{3}$), unmagnetized ($b\,\lesssim\,0.1$) $J$-type shocks.

This structure seems to be oriented toward the central regions of SMM3, and thus is likely to be of intrinsic origin, as we did not find in the field external jet structure aligned with this Eastern \Ht emission. An externally, or internally, irradiated region appears less probable than a low-velocity shock origin because no increase in the continuum level (neither in ALMA nor MIRI data, that would have indicated heated dust) is seen toward this structure with respect to the surrounding of the protostellar cavity, within the sensitivity limit of the NIRSpec data. Indeed, the \Ht excitation seems consistent with being mainly collision driven. A hypothesis could be that non-axisymmetric envelope in-falling streams impact the pseudo disk, \ie the flattened envelope structure along the disk plane, as this structure does not coincide with the spatial extent of the protostellar disk detected in dust thermal emission with ALMA. A low-velocity outflowing origin could also be envisioned, as indicated by the negative velocity shift with respect to the protostar. 
Alternatively, the arc-shaped structure also points toward the central region, and could trace infalling material. Only visible on one side of the source (this statement is confirmed by the NIRCAM data), this \Ht emission highlights the presence of non-axisymmetric structures in the inner envelope density.

\section{\normalfont{Excitation and shock analysis of \Ht along the blueshifted jet}}
\label{app:H2_jet}

\subsection{\Ht extraction and excitation}
\begin{figure*}[!tbh]
\centering
\includegraphics[scale=0.35,clip,trim= 0cm 0.0cm 0cm 0.0cm]{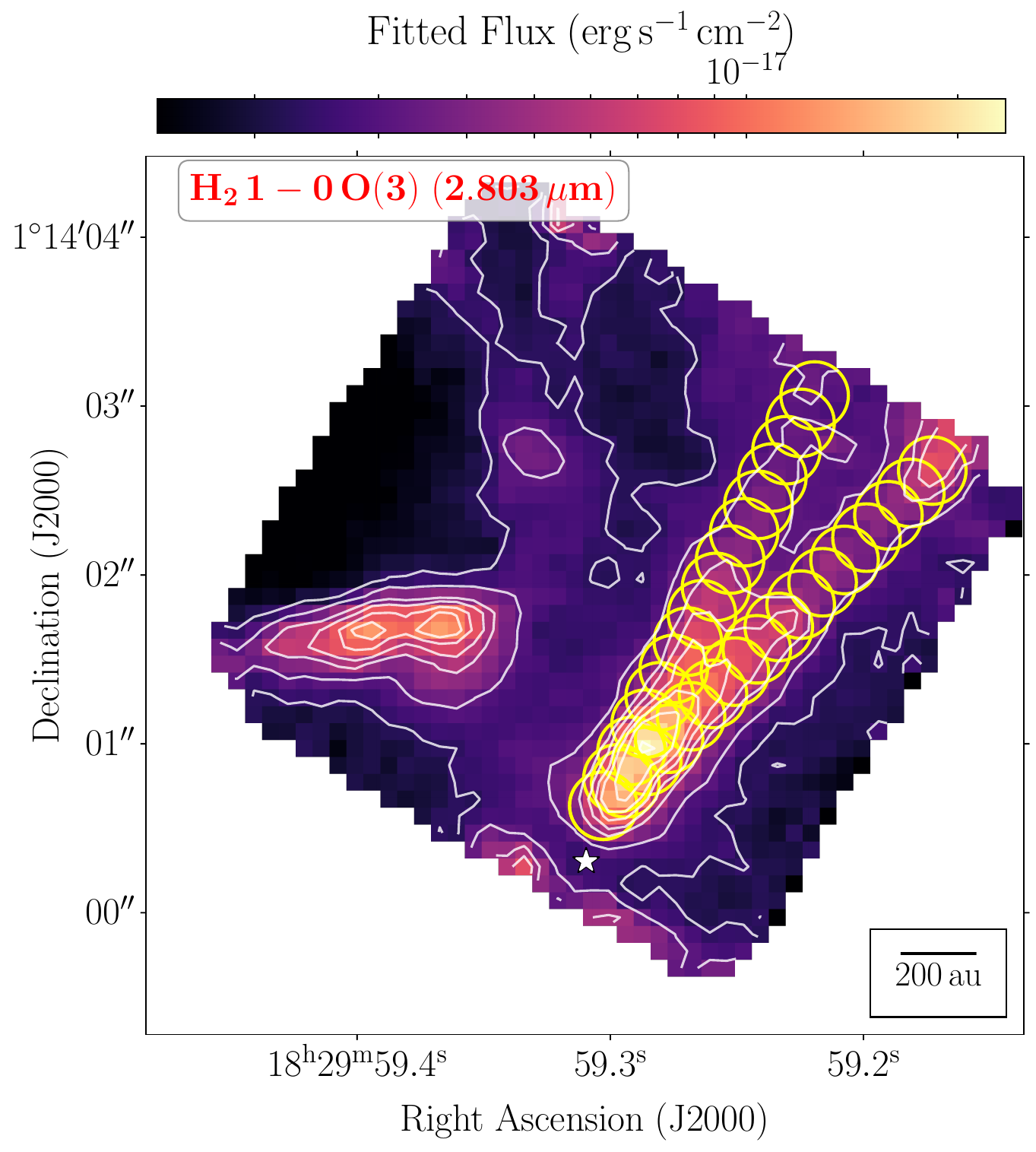}
\vspace{-0.3cm}
\caption{\small Integrated emission map of the \HtonetoOOthree line, from the NIRSpec G235H data. The apertures used to extract the \Ht jet properties are shown in yellow.
}
\label{fig:H2_apertures_jet}
\end{figure*}

The \Ht lines of the SMM3 blueshifted jet are extracted (using the same extraction and identification method as in \citealt{LeGouellec2025}) along a series of circular apertures following the ``V''-shaped structure of the \Ht jet, as are shown in Figure \ref{fig:H2_apertures_jet}. We use both the NIRSpec IFU and MIRI MRS datasets, and the aperture radius is set to 0.2$^{\prime\prime}$ at short wavelengths, up to the wavelength at which this value matches half of the MIRI PSF FWHM reported by \citet{Law2023}, after which the MIRI PSF FWHM is used for aperture size.
Tests were made to see whether larger apertures would best suited, but this choice of aperture size maximizes the \Ht jet flux across the NIRSpec and MIRI emission line spatial extent.
The aperture extraction along the jet is performed using successively a pair of apertures located at equal distances from the driving source (see Figure \ref{fig:H2_apertures_jet}), meaning that the extraction areas are of both apertures are combined along the jet. This enables us to maximize the S/N of the \Ht lines and optimize the \Ht flux retrieval along the \Ht jet.

For each \Ht line, the upper level column density is measured from the line intensity obtained from the observed extinction-corrected continuum-subtracted integrated spectrum surrounding the line, and divided by the aperture kernel area response. We place these upper level column density values as a function of the \Ht lines' upper level energy to construct the excitation diagram along the jet, of which an example is shown in the left panel of Figure \ref{fig:H2_excitation_models}, for a position located at $\sim$\,300\,AU from the base of the \Ht jet (\ie from the first aperture in Figure \ref{fig:H2_apertures_jet}). Figure \ref{fig:H2_excitation_along_jet} shows the the \Ht-based $K$-band extinction (see text of Section \ref{sec:results_jet_energetics}) and two LTE components fit parameters of the \Ht excitation diagrams along the jet, \ie rotational temperature and total column density of the two components. The \Ht-based $K$-band extinction decreases with increasing distance from the central protostar.

The two LTE components fit is obtained with a \texttt{curve_fit scipy} \citep{Virtanen2020} minimization function so that the sum of the two must fit the entire excitation diagram. No specific energy range have been set for each component.
The warm component, mostly accounted by the MIRI-covered pure-rotational lines, has typical temperatures of $\sim\,600-700$\,K and column densities of $\sim0.5-1\times10^{20}$\,cm$^{-2}$, while the hot component, mostly accounted by the NIRSpec-covered ro-vibrational lines, has typical temperatures of $\sim2700-3300$\,K and column densities of $\sim0.5-5\times10^{17}$\,cm$^{-2}$. A soft decreasing trend of \Ht column density is seen with increasing distance along the jet. 
We use these column density and extinction values for the \Ht analysis presented in Section \ref{sec:results_jet}. We do not restrict the parameter fitting space for the ortho-to-para ratios from 0 to 3. We obtain values slightly over 3 for some apertures. The ortho-to-para ratio in itself also depends a lot on the levels/ladders chosen to compute it on. The values of $ortho/para$ ratio vary around 3 along the jet for both components. The shock models that best reproduce our observations have ortho-to-para ratio between 2.5 and $\sim$3.

Comparing our results with those of \citet{Francis2026} who analyzed the MIRI \Ht pure rotational lines they extracted at $\sim700$ AU from the source of the blueshifted jet yields very good consistency. First, \Ht-based $K$-band extinction is interestingly consistent with the extinction of $A_K=1.7\pm0.3$ measured in \citet{Francis2026} at $\sim800\,$AU from the protostar, using the depth of the MIRI-covered \HtOtoOSthree line, which is affected by the strong silicate absorption. Second, we found similar \Ht pure-rotational lines velocities with respect to the source (they found -31 and -16 km\,s$^{-1}$ for their hot and warm component respectively).
Then, very similar column densities are found for the warm component of the \Ht excitation diagram (10$^{19.94}\rm{cm}^{-2}$ in \citealt{Francis2026}). As expected, column densities of the hot component differ a bit (by $\sim0.3$ dex) given the additional constraints we have with the NIRSpec ro-vibrational \Ht lines (not included in the \citealt{Francis2026} analysis). This yields a very similar total \Ht mass ejection rate of $\sim10^{-7}\,M_\odot\,\rm{yr}^{-1}$, confirming that the NIRSpec ro-vibrational lines are subdominant in the total \Ht mass budget. Finally, both the comparison by \citet{Francis2026} between the mass-ejection rate and force derived from the MIRI \Ht lines and those inferred from single-dish millimeter CO observations \citep{Yildiz2015,Mottram2017}, and our comparison between the MIRI+NIRSpec \Ht lines and ALMA millimeter CO observations, lead to the same conclusion: the entrained outflow gas traced by millimeter CO lines dominates the mass and momentum budget compared to the jet-ejected gas.

\subsection{Comparisons with shock models}
\begin{figure*}[!tbh]
\centering
\subfigure{\includegraphics[scale=0.48,clip,trim= 0cm 0.0cm 0cm 0.0cm]{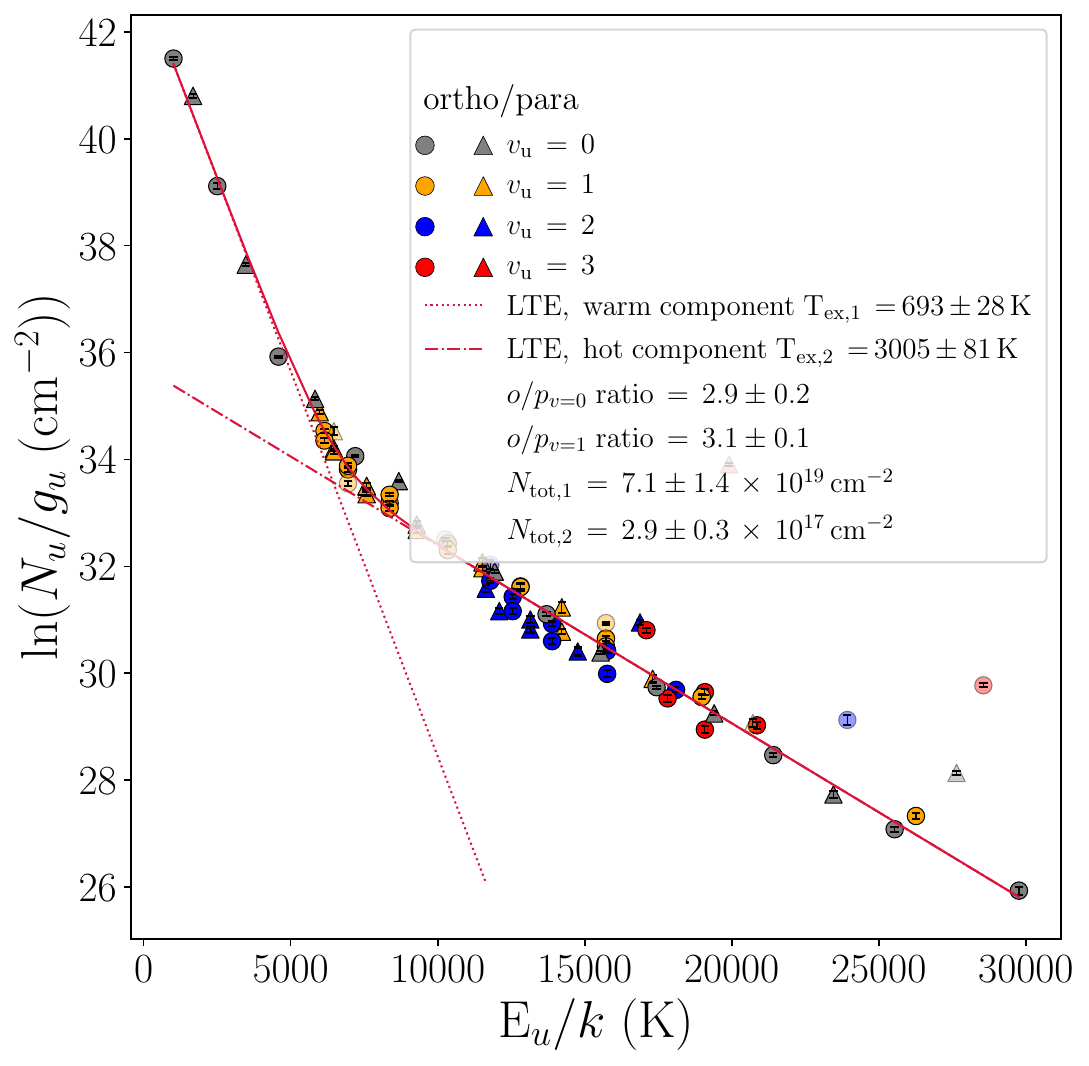}}
\subfigure{\includegraphics[scale=0.48,clip,trim= 0cm 0.0cm 0cm 0.0cm]{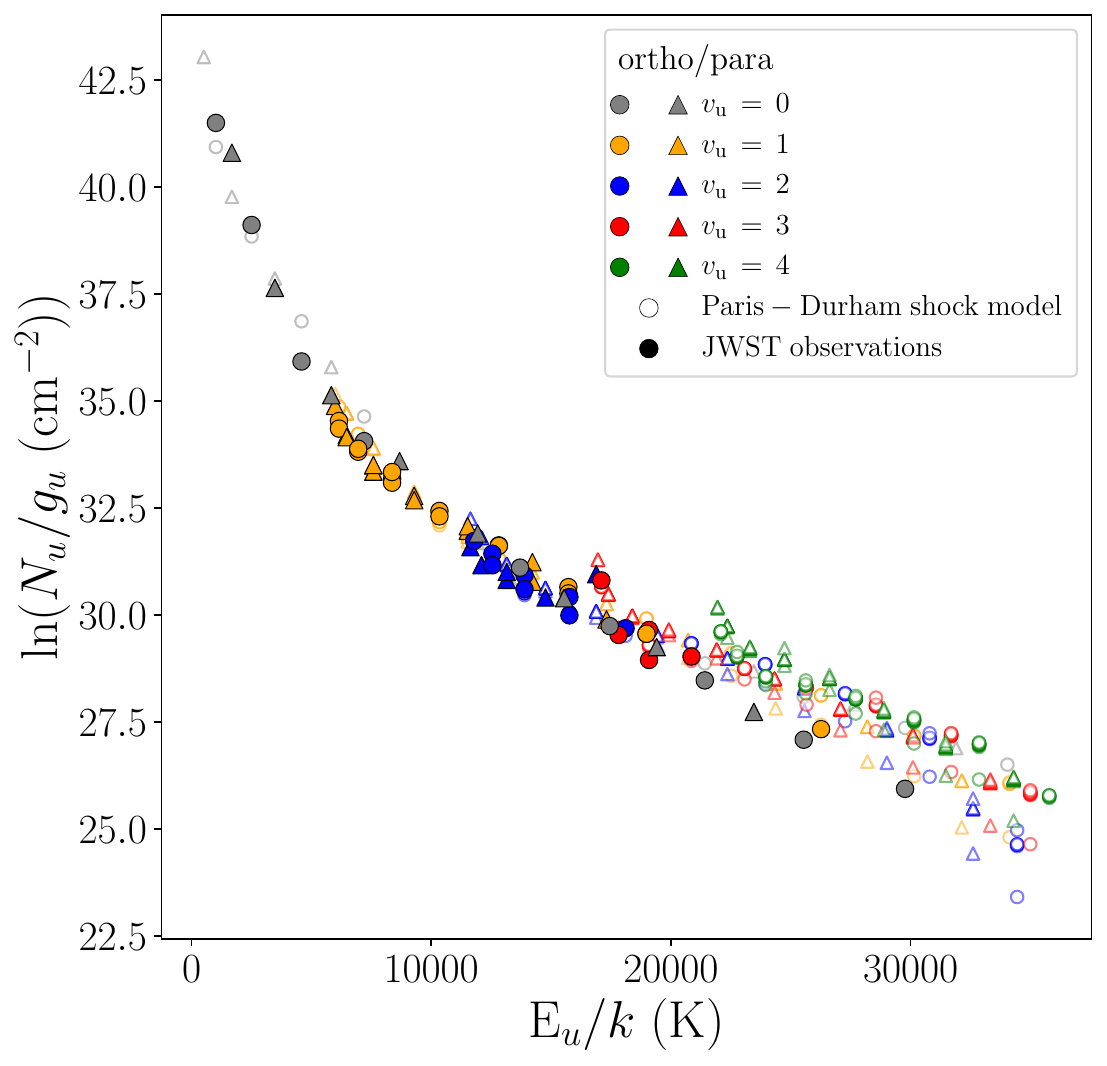}}
\vspace{-0.3cm}
\caption{\small \Ht excitation diagrams computed with extinction-corrected line fluxes obtained at $\sim$\,300\,AU from the base of the \Ht jet (\ie from the first aperture in Figure \ref{fig:H2_apertures_jet}). Each \Ht line is represented by a color point corresponding to the rotational ladder of its upper state (gray for $v_u=0$, orange for $v_u=1$, blue for $v_u=2$, and red for $v_u=3$). Ortho-\Ht lines are represented by circles, and para-\Ht by triangles. The lightly shaded points correspond to \Ht lines located in strong ice absorption bands or are too blended and not separable from another emission line. These lines are not considered in the excitation analysis (i.e., temperature, column density, and $o/p$ ratio).
In the \textit{left panel}, the lines represent the best two-components fit through all of the ro-vibrational transitions, and the corresponding excitation temperatures and total column densities are indicated, alongside the derived $o/p$ ratio.
The \textit{right panel} confronts the observed \Ht lines (plain symbols) to the best model (a $C^\star$-type shock, with $n_H=10^{5}$\,cm$^{-3}$, $v_{\textrm{s}}=10$\,km\,s$^{-1}$, $b=1$, $G_0=10^{3}$, $\zeta_{\textrm{H}_2}=10^{-15}$\,s$^{-1}$, $X(\textrm{PAH})=10^{-7}$) from the \citet{Kristensen2023} grid of Paris-Durham shock models (open symbols). More \Ht transitions than those detected in NIRSpec are shown.}
\label{fig:H2_excitation_models}
\end{figure*}

\begin{figure*}[!tbh]
\centering
\includegraphics[scale=0.5,clip,trim= 0cm 0.0cm 0cm 0.0cm]{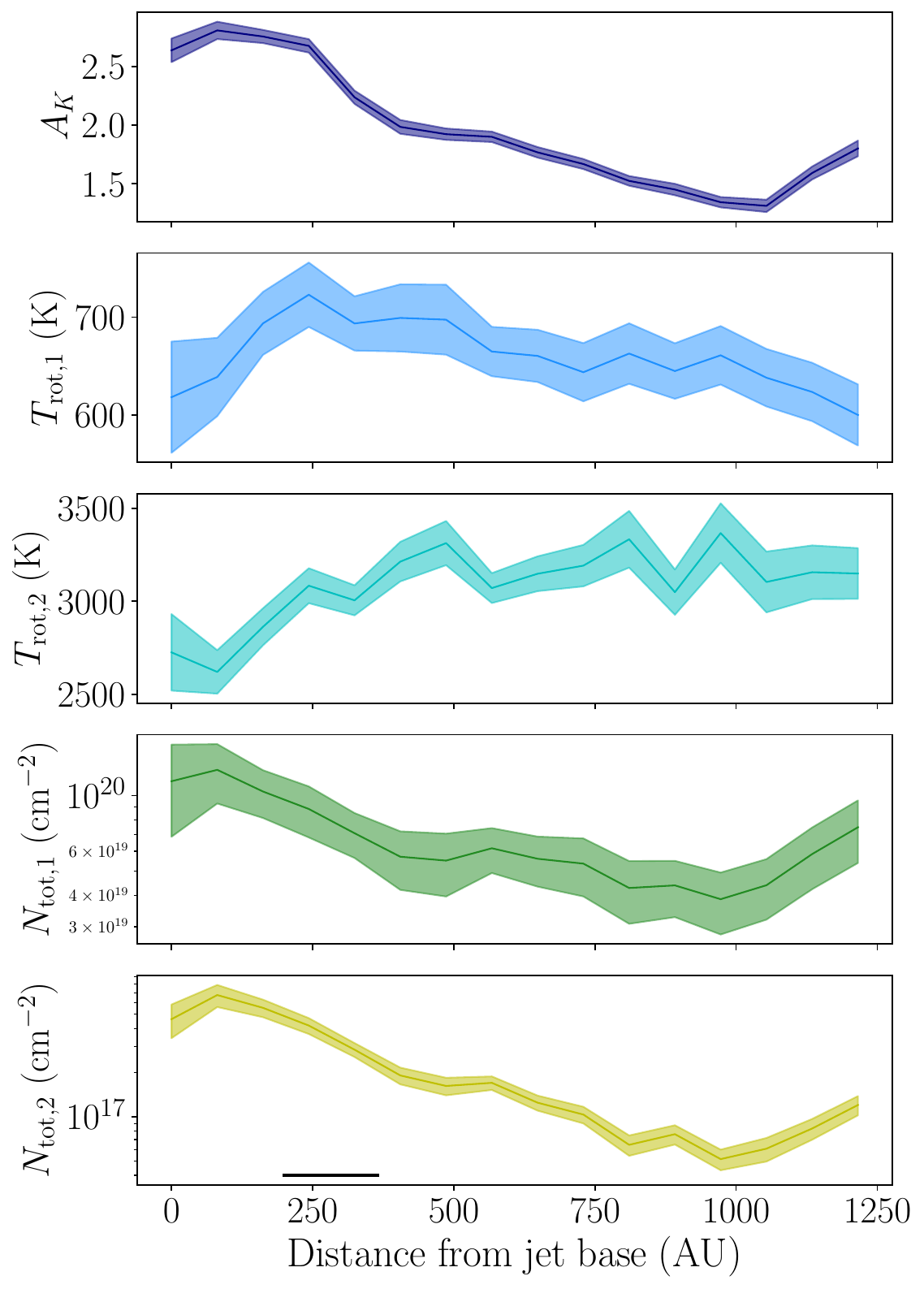}
\vspace{-0.3cm}
\caption{\small Evolution of the \Ht-derived parameters as a function of position along the blueshifted jet of SMM3 (see apertures in Figure \ref{fig:H2_apertures_jet}). Shown top to bottom are the \Ht-based $K$-band extinction, the fitted two-LTE components excitation temperatures and column densities. The shaded area indicates the corresponding uncertainties propagated in the calculation of each parameter. The horizontal black line in the bottom plot shows the aperture size at 5 $\mu$m.}
\label{fig:H2_excitation_along_jet}
\end{figure*}

We then perform a shock model comparisons with the \citet{Kristensen2023} grid, performed with the Paris-Durham shock code \citep{Godard2019}, in order to infer the most probable shock parameters along the jet. We first select the shock models in the grid that have a typical shock width $\leq\,$500\,AU. As defined in \citet{Godard2019}, a 99.9\% threshold on the total shock radiation emission is used to define the shock width in \citet{Kristensen2023}, which encompass most of the \Ht radiative cooling zone. Our NIRSpec observations show that the \Ht layer adopts a ``V''-shaped structure with a typical width that reject a family of shock models, typically less energetic $C$-type shocks. For example, the right panel of Figure \ref{fig:H2_excitation_models} shows the \Ht excitation diagram of the best model at $\sim$\,300\,AU from the base of the \Ht jet. 

\begin{figure*}[!tbh]
\centering
\includegraphics[scale=0.55,clip,trim= 0cm 0.0cm 0cm 0.0cm]{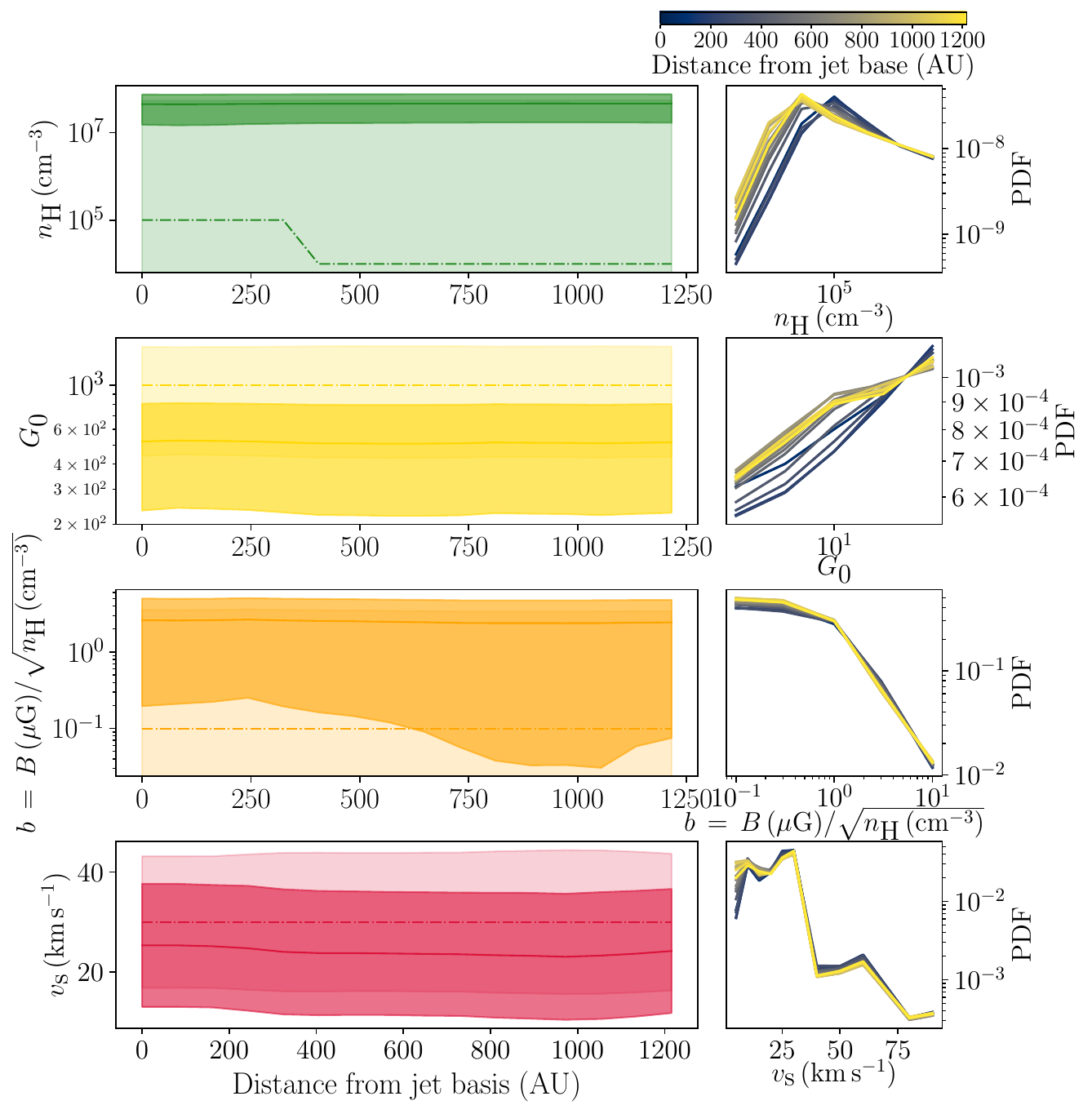}
\vspace{-0.3cm}
\caption{\small Shock model parameter exploration using the grid of \citet{Kristensen2023}. For each spatial location along the molecular jet, the \Ht excitation diagram is compared to every model of the grid, such that a likelihood function is then calculated (see \citealt{LeGouellec2025}). Every row corresponds to one parameter of the model grid. The left panels show the evolution of the mean (solid line) and the maximum (dashed line) of the 1D probability function of a given shock parameter along the jet. The shaded areas show the respective standard deviations, around the maximum and mean values. The right panels show the 1D probability functions for each position along the jet, color-coded as a function of distance from the jet base (\ie the first aperture in Figure \ref{fig:H2_apertures_jet}). The mean and maximum values differ when the 1D probability distribution are not gaussian symmetric.}
\label{fig:H2_shocks_params}
\end{figure*}

The most probable shock parameters along the jet are shown in Figure \ref{fig:H2_shocks_params}. This grid exploration constrains the shocks as being marginally magnetized ($b\leq1$ with $b\,=\,B\,(\mu \textrm{G})/\sqrt{n_{\textrm{H}}\,(\textrm{cm}^{-3})}$), of pre-shock volume density $n_{\textrm{H}}\,\sim10^{4}-10^{5}$ cm$^{-3}$, low-velocity shocks $\sim10-30$ km\,s$^{-1}$, and of substantial external irradiation $G_0\gtrsim10^{2}$. The shock type of the best models typically alternate between $C-$type shocks (sometimes $C^{\star}-$, $CJ-$type) for the $10$ km\,s$^{-1}$ velocity and $n_{\textrm{H}}\,\sim10^{4}-10^{5}$ cm$^{-3}$ pre-shock density shock models, and $J-$type shocks for the $20-30$ km\,s$^{-1}$ velocity and $n_{\textrm{H}}\,\sim10^{5}$ cm$^{-3}$ pre-shock density shock models.
These latter $J$-type shocks have sometimes slightly poorer fits at transition upper energies higher than 25,000\,K in the excitation diagrams than the $C$-type shocks
The shock solutions therefore appear to lie at the interface between two families of shock models: the faster, denser, and less magnetized J-type shocks, and the slower, less dense, and more strongly magnetized C-type shocks.

We note that the two lowest levels of the pure-rotational ladder are likely thermalized to a cooler temperature than the first component (\ie the warm component) temperature we obtain in the two-components LTE fits. Since we cannot measure the \HtOtoOSO line with MIRI, we thus likely underestimate the total \Ht column density. In fact, the best shock models have a total \Ht column density directly measurable in the models) up to $\sim2-3$ times higher than the measured column densities in the JWST observations. 

The evolutionary trend of the 1D probability distribution functions of the $G_0$ and $n_{\textrm{H}}$ shock parameters along the jet (right panels of Figure \ref{fig:H2_shocks_params}) suggests decreasing pre-shock density and external irradiation with increasing distance from the driving source. This is consistent with expectations for a radiation field originating from the protostar and its accretion, as well as with a lower cavity volume density at larger distances. However, we stress that the uncertainties on these shock parameters obtained from their respective probability distribution function are large. \Ht emission lines alone do not seem to constrain efficiently enough the shock parameters. Joint constraints realized thanks to additional infrared shock tracers, such as the CO ro-vibrational lines, noble gas lines (\NeII, \NeIII, \ArII), atomic lines of refractory elements (Fe, Ni), and sulfur lines, would tighten these uncertainties.

We further investigate whether the stationarity of the \citet{Kristensen2023} shock model grid is appropriate for the observed structures by extracting the time-to-stationarity of our best-fitting models. The selected $J$-type shock models typically have time-to-stationarity of $\lesssim100$ years, compatible with the dynamical timescales inferred for the \Ht-emitting gas in SMM3 (of $\sim100$ yr). Some of the best-fitting $C$-type models, however, reach stationarity in longer times, up to $\gtrsim1000$ years, particularly for low-velocity ($10$ km\,s$^{-1}$), low-density ($n_{\textrm{H}}\sim10^4$ cm$^{-3}$) shocks, as previously investigated by \citet{Lesaffre2004a,Lesaffre2004b,Gusdorf2008b}. These timescales raise the possibility that some observed structures are too young for the corresponding shocks to have reached stationarity. 
Nevertheless, the time-dependent calculations of \citet{Lesaffre2004a,Lesaffre2004b} demonstrated that intermediate-age shocks can contain regions locally described by truncated stationary shock structures, even before the entire shock has reached its final stationary configuration. This is particularly relevant to our observations, as the \Ht emission traces only a restricted portion of the shock structure and therefore does not necessarily probe its full spatial and temporal evolution. We thus cannot exclude the possibility that some of the low-velocity, low-density $C$-type shocks that best reproduce our observations have not yet reached stationarity. This interpretation remains subject to the caveat that the \citet{Lesaffre2004a,Lesaffre2004b} calculations do not include external irradiation, which may affect the shock evolution.

While a more quantitative investigation of the time dependence of these shocks and its impact on the observable emission is beyond the scope of this work, it would be valuable it study toward the base of protostellar jets. The questions of shock self-irradiation \citep{Lehmann2020,Lehmann2022,Goicoechea2026}, their complex 3D geometry, and spatial combinations of $J-$ shocks irradiating $C-$ shocks aside, will also modify the picture, which will be the focus of future studies. 
 
\section{\normalfont{CO fundamental emission along the blueshifted jet}}
\label{app:CO_jet}

\begin{figure}[!tbh]
\centering
\includegraphics[scale=0.65,clip,trim= 0cm 0.0cm 0cm 0.0cm]{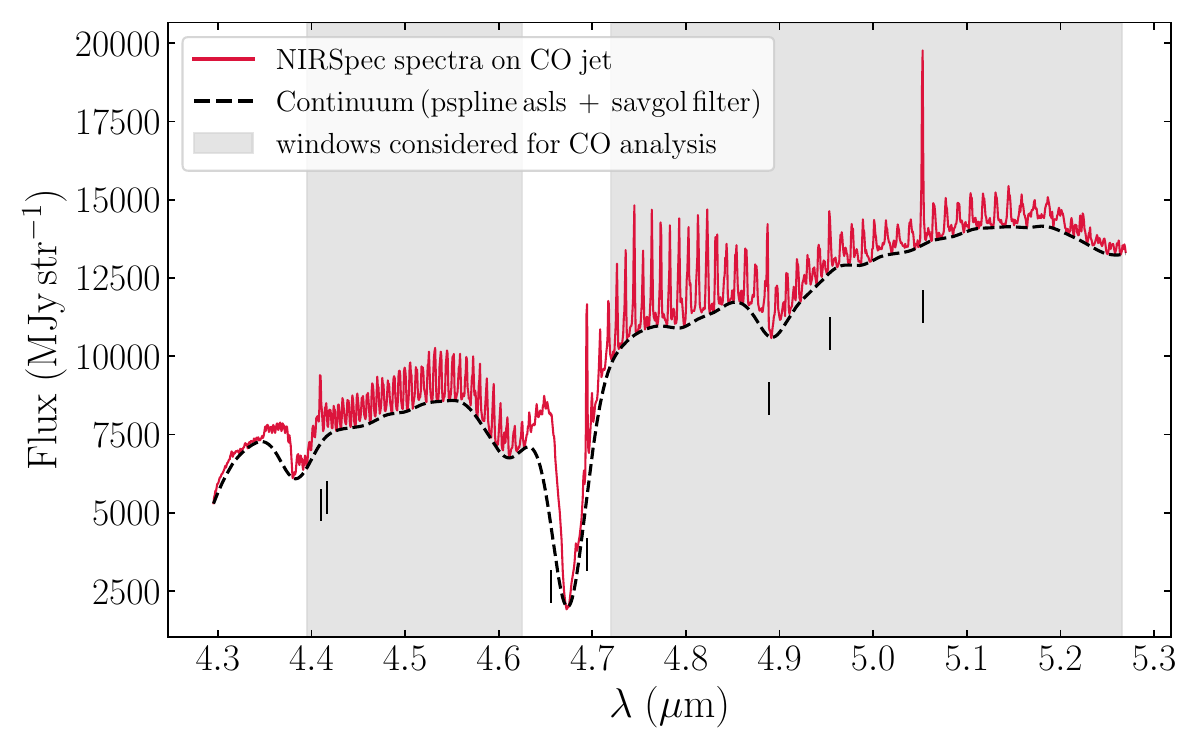}
\vspace{-0.3cm}
\caption{\small NIRSpec spectra extracted at the base of the CO jet. The estimated continuum is shown with the black dashed line. The gray shaded areas correspond to the spectral windows where we perform the CO analysis, avoiding the major ice features. The vertical black lines point to \Ht and \FeII spectral emission lines around which we do not fit the CO lines.}
\label{fig:CO_cont_spec_0}
\end{figure}

\begin{figure}[!tbh]
\centering
\includegraphics[scale=0.4,clip,trim= 0cm 0.0cm 0cm 0.0cm]{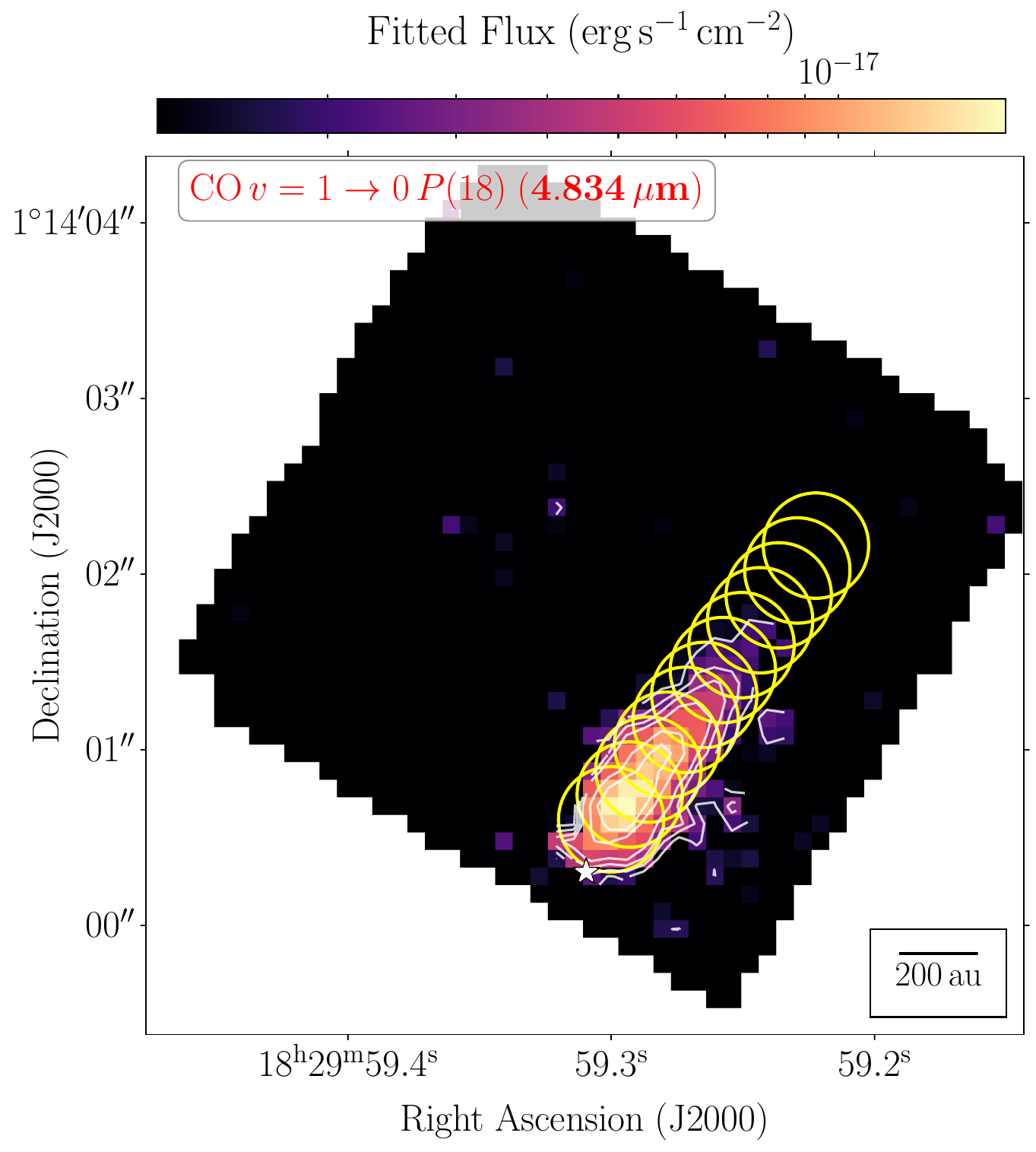}
\vspace{-0.3cm}
\caption{\small Integrated emission map of the CO 1$\rightarrow$0 P(18) line, from the G395H data. The apertures used to extract the CO jet properties are shown in yellow.}
\label{fig:CO_apertures_jet}
\end{figure}

We extract the spectra of CO fundamental line forests from a set of apertures distributed along the blueshifted jet of SMM3 shown in Figure \ref{fig:CO_apertures_jet}. Each spectrum is first analyzed to determine the continuum level. To this end, we perform a spline fitting method (similarly to \citealt{Rubinstein2024}) and use the \texttt{pybaselines} python package \citep{Erb2024}. We use their ``penalized spline asymmetric least squares'' algorithm (\texttt{pspline_asls} function tool). To obtain a baseline that fit well the bottom of the emission lines while following the ice absorption features, we adapt the smoothing parameter manually (called ``lam''; using values between 2$\times10^{-4}$ and 5$\times10^{-4}$) to each spectrum. The spline degree, number of knots and penalizing weighting factor are fixed, and we use values of 3, 100, and 10$^{-5}$, respectively. We then smooth the continuum spectra Savitzky–Golay filter from SciPy to guarantee smoothness. An example of such continuum estimation is shown in Figure \ref{fig:CO_cont_spec_0}.

\begin{figure}[!tbh]
\centering
\includegraphics[scale=0.45,clip,trim= 0cm 0.0cm 0cm 0.0cm]{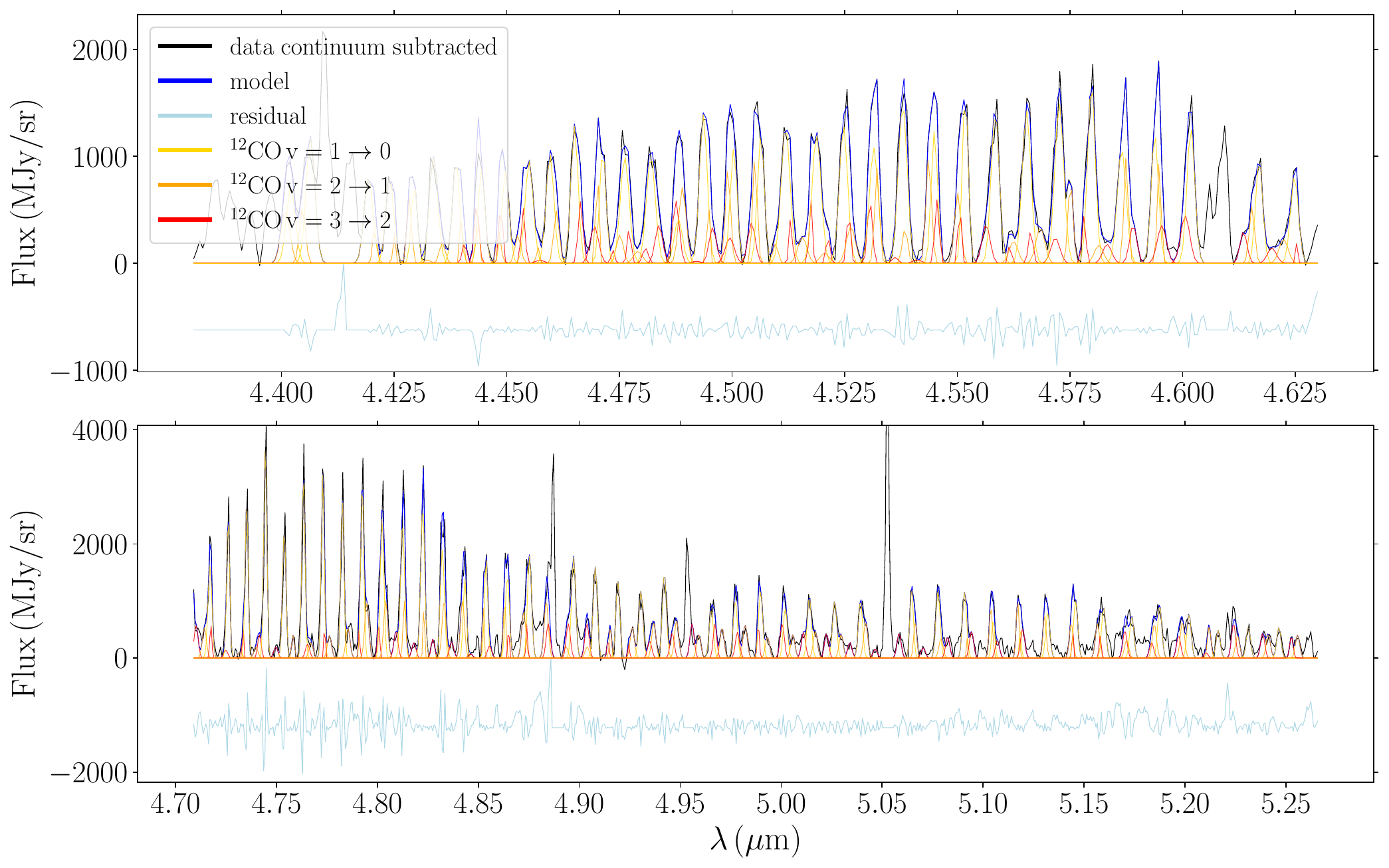}
\vspace{-0.3cm}
\caption{\small CO fundamental line forest of the first aperture extracted at the base of the jet (see Figure \ref{fig:CO_apertures_jet}). The black line is the observed continuum-subtracted spectrum, the blue is the sum of Gaussian fits to all detected CO emission lines, and the light-blue line is the residual (offset by the residual’s max in each window). 
All single-line fits are also shown, color-coded by rotational ladder (i.e., yellow for CO $v$ = 1$\rightarrow$0, orange for CO $v$ = 2$\rightarrow$1, and red for CO $v$ = 3$\rightarrow$2). 
We do not attempt the fit $^{13}$CO lines.
We do not attempt to fit the spectra around the bright \HtOtoOSnine, \HtOtoOSeight, \HtonetooneSnine lines, around the saturated $^{12}$CO ice absorption band (between 4.625 and 4.72 $\mu$m), and the $^{13}$CO$_2$ ice absorption band (between 4.35 and 4.395 $\mu$m).
}
\label{fig:CO_spectra}
\end{figure}

We use the HITEMP CO line list from the HITRAN database \citep{Rothman2010,Gordon2022} to retrieve the line transition data tables of the first three rotational ladders of $^{12}$CO.
We do not attempt to fit the $^{13}$CO lines, and we do not attempt to fit the spectra around the bright \HtOtoOSnine, \HtOtoOSeight, \HtonetooneSnine lines, around the saturated $^{12}$CO ice absorption band (between 4.625 and 4.72\,$\mu$m), and the $^{13}$CO$_2$ ice absorption band (between 4.35 and 4.395\,$\mu$m, where the baseline tends to overshoot the continuum shortward of this ice band; see Figure \ref{fig:CO_spectra}). 

All the CO lines are fitted together with multiple Gaussian profiles following the same method presented in \citet{LeGouellec2025}. Emission lines and separated into successive groups (typically $\sim$\,15 lines per group) within a given spectral region. We ensure consistency between groups by overlapping neighboring groups across a few CO lines. The FWHM, peak intensity, and velocity shift is fitted for each line. This allows us to fit groups of lines blended together. Figure \ref{fig:CO_spectra} presents the continuum-subtracted spectra at the base of the jet, with all the fitted emission lines. Among these, we first select the line fits that meet our S/N criterion of 10, and then select among those the lines whose closest neighboring detected line lies further than 1/2 spectral resolution element (assuming the theoretical NIRSpec/IFU spectral resolution, see \citealt{Jakobsen2022}), meaning that a large majority of the extracted lines are located in the $P$-branch, where the increase in line spacing allows us to isolate the lines from one another.
This also allows us to avoid dealing with the asymmetry in the relative flux between the P- and the R-branch \citep{GonzalezAlfonso2002}, which can be significant when IR radiative pumping is important, as it was recently seen in a variety of environments with JWST NIRSpec \citep{Buiten2024,GarciaBernete2024,GonzalezAlfonso2024,PereiraSantaella2024,Rubinstein2024}.

We placed the $^{12}$CO extinction-corrected extracted line fluxes into a CO population diagram (see Figure \ref{fig:CO_rot_diagram_ap0} for the spectra extracted toward the first aperture along the jet), where the column density of each upper state is given by:
\begin{equation}
    N_{u,\,\textrm{obs}} = \frac{4\pi\,I_{\lambda,ul,\,\textrm{obs}}}{A_{ul}h\nu}\,\,,
\end{equation}
where $I_{\lambda,ul,\,\textrm{obs}}$ is the observed extinction-corrected continuum-subtracted line flux divided by the aperture kernel area response, $A_{ul}$ is the transition probability, $h$ is Planck’s constant.
 
We notice that a single isothermal slab model is able to fit the rotational diagrams along the jet. The three first rotational ladders fall on the same region of the rotational diagrams, contrary to the CO extracted from the S68N SC source in \citet{LeGouellec2025}, that presented signs of multiple temperature components, and/or non-LTE excitation mechanisms such as UV photoexciation \citep{Krotkov1980,vanDishoeck1988,Brittain2007,Brittain2009}, or infrared pumping \citep{Evans1991,GonzalezAlfonso2002,Lacy2013,Buiten2024}, given the apparent lower population of the higher-order rotational ladder in this source. In order to construct our LTE slab model of CO ro-vibrational lines, we thus follow \citet{Goldsmith1999,Mangum2015}. The optical depth of a line at frequency $\nu_0$ is given by:
\begin{equation}
\tau_{\nu_0} = \frac{g_{{u}} e^{-E_{{u}}/T}}{Q(T)} A_{{ij}} N_{\textrm{CO}} \frac{\lambda_0^3}{8\pi f \delta_v} \left( e^{h \nu_0 / k T_{\textrm{CO}}} - 1 \right) \,\,,
\end{equation}
where $E_{\textrm{u}}$ is the energy of the transition upper state, $T$ the temperature of the gas, $g_{u}$ is the transition degeneracy of the upper state, $A_{ij}$ the Einstein coefficient of the transition, $N_{\textrm{CO}}$ the column density of CO, $\lambda_0$ the wavelength of the transition, $\delta_v$ is the full-width-half-max of the spectral line profile in km s$^{-1}$, $k$ the Boltzmann constant, $Q(T)$ is the partition function of CO at the temperature $T_{\textrm{CO}}$, $h$ the Planck constant, and $f$ is a factor that corrects for the area under the curve of a gaussian line profile such that $f = \sqrt{\pi / (4 \times ln(2))}$.
$\delta_v$ would need to account for both the thermal and kinetic broadening of the medium we trace with the CO ro-vibrational lines in the blueshifted jet of SMM3. 
However, we are far from resolving these lines with JWST NIRSpec and so from observationally constraining the broadening.  
High resolution spectral observations of these CO ro-vibrational lines toward embedded YSOs have exhibited a variety of broadening values for the discrete velocity components attributed to disk rotation and outflowing gas (gas moving at $\geq\,50$\,km\,s$^{-1}$ from the star) \citep{Herczeg2011}. We note that choosing high values for the broadening would produce higher column density values from our modeling, and conversely also lower values of the surface emitting area. 
We have explored a range of broadening values and have found that the adopted value of broadening does not affect the computed mass ejection rate of the CO gas, since the fitted number of emitting CO molecules remains the same.
Consequently, we adopt broadening values induced by thermal broadening only, and stress that our results may underestimate the CO gas column density values. Higher spectral resolution observations will be needed to resolve the CO lines and accurately measure the CO column densities.

We then integrate the following relation to obtain synthetic line fluxes:
\begin{equation}
I_{\lambda_0,ul,\,\textrm{synth}} = \Omega B_{\lambda_0}(T_{\textrm{CO}}) \times \int_{\lambda_{\textrm{min}}}^{\lambda_{\textrm{max}}}
{1- e^{-\tau_{\nu_0}\,e^{\frac{-(\lambda-\lambda_0)^2}{2\,\sigma_0^2}}}d\lambda}
\end{equation}
where $\Omega = \pi(R_{\textrm{CO}}/d)^2 / A$ is the beam dilution factor of the emission, with $R_{\textrm{CO}}$ the effective CO emission area (assuming the emission is in a from of a circular area with a radius $R_{\textrm{CO}}$ at a distance $d$, with $R\ll d$) and $A$ the extraction aperture area in steradian, $B_{\lambda_0}(T_{\textrm{CO}})$ the Planck function at $\lambda_0$ and CO gas temperature $T_{\textrm{CO}}$, and $\sigma$ is the standard deviation of the gaussian line profile such that $\sigma_0 \, = \, \lambda_0 / (c \times 2 \sqrt{2\,ln(2)}/\delta_v)$. The $[\lambda_{\textrm{min}};\lambda_{\textrm{max}}]$ integration width is fixed to encompass all the line flux, and corresponds to a velocity range of six times the line FWHM. The synthetic column density of CO molecules in the upper state is then given by:
\begin{equation}
    N_{u,\,\textrm{synth}} = \frac{I_{\lambda,ul,\,\textrm{synth}}}{A_{ul}h\nu}\,\,.
\end{equation}

\begin{figure}[!tbh]
\centering
\includegraphics[scale=0.45,clip,trim= 0cm 0.0cm 0cm 0.0cm]{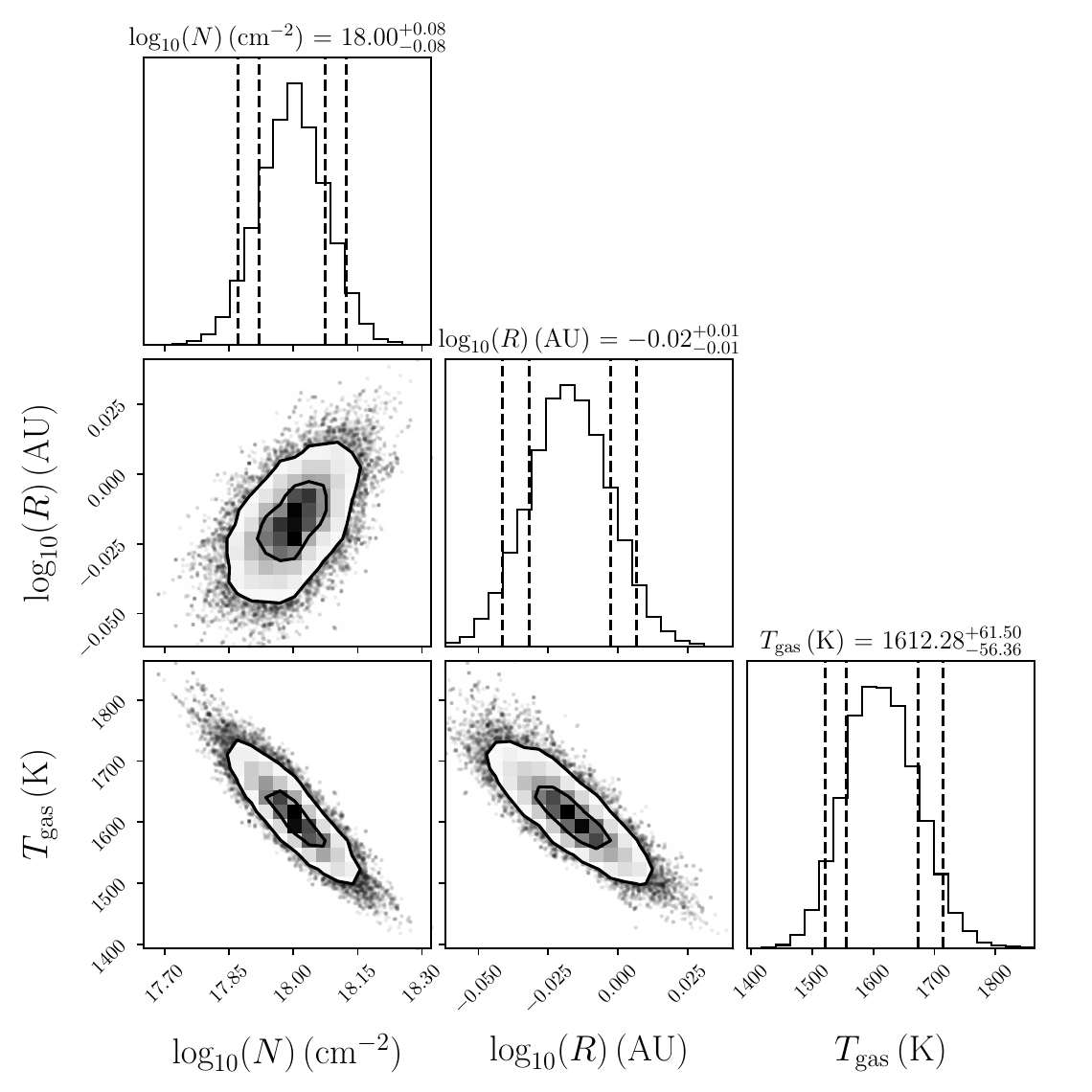}
\vspace{-0.3cm}
\caption{\small Corner plots of the MCMC posterior probability distributions and covariances of the model parameters of the CO LTE slab model for the first aperture at the base of the jet drawn on Figure \ref{fig:CO_apertures_jet}.
The grayscale plots show the 2D correlations between the parameters listed along the vertical and horizontal axes. Diagrams of the posterior probability distributions run along the top diagonal above the 2D correlation plots. The median values, and 16\% and 84\% confidence values of the each parameter are given above each posterior probability distribution plot.}
\label{fig:CO_corner_plot_ap0}
\end{figure}

\begin{figure}[!tbh]
\centering
\includegraphics[scale=0.35,clip,trim= 0cm 0.0cm 0cm 0.0cm]{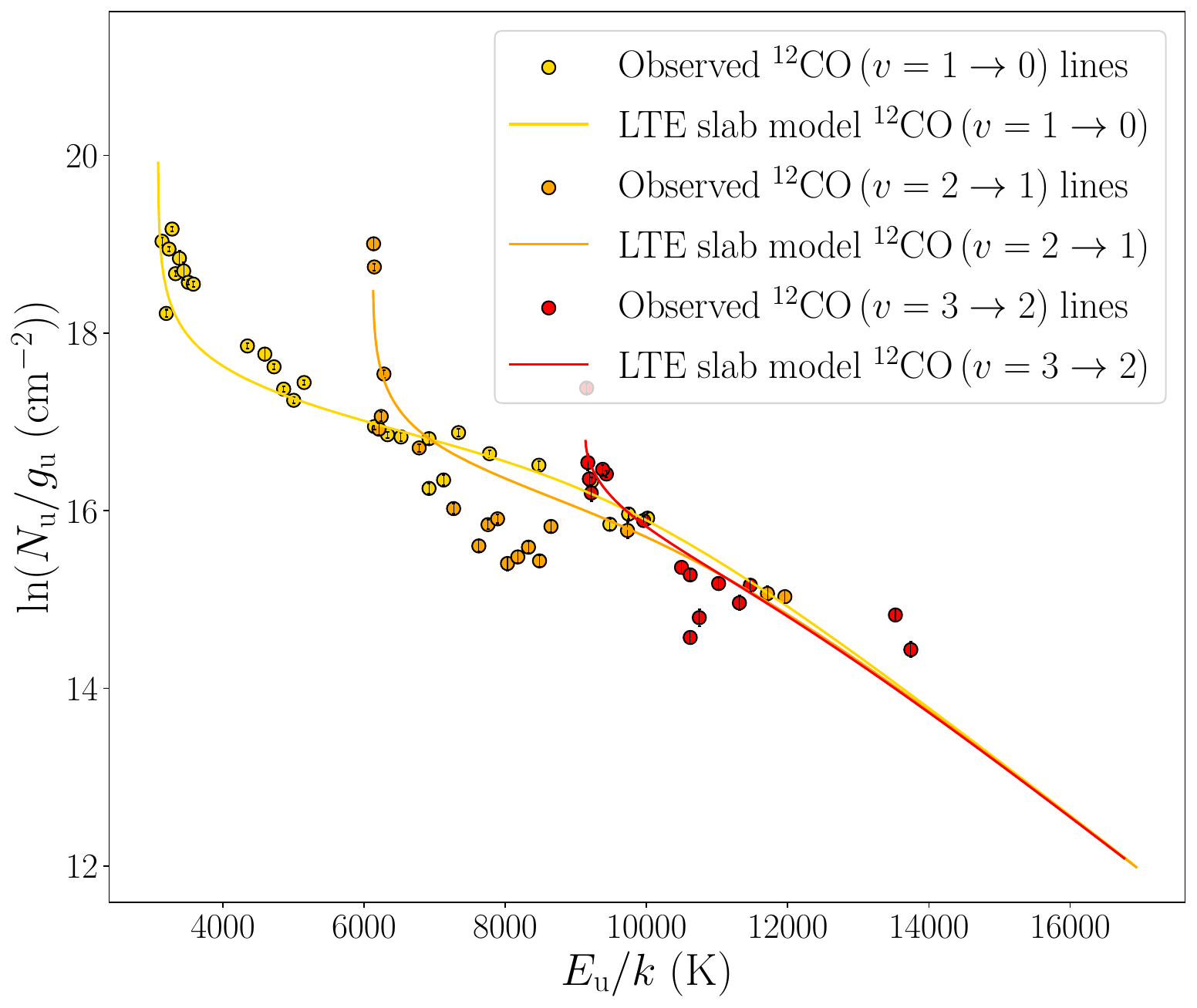}
\vspace{-0.3cm}
\caption{\small CO rotational diagrams built from the extraction of extinction corrected
line fluxes from the CO fundamental line forest from the first aperture at the base of the jet drawn on Figure \ref{fig:CO_apertures_jet}. The color code is the
same as in Figure \ref{fig:CO_spectra}. The solid lines correspond to the best fit LTE isothermal slab model, with $R_{\textrm{CO}}$, $T_{\textrm{CO}}$, $N_{\textrm{CO}}$ being equal to 1\,AU, 1600\,K, and 10$^{18}$\,cm$^{-2}$, respectively.
}
\label{fig:CO_rot_diagram_ap0}
\end{figure}

\begin{figure*}[!tbh]
\centering
\includegraphics[scale=0.35,clip,trim= 0cm 0.0cm 0cm 0.0cm]{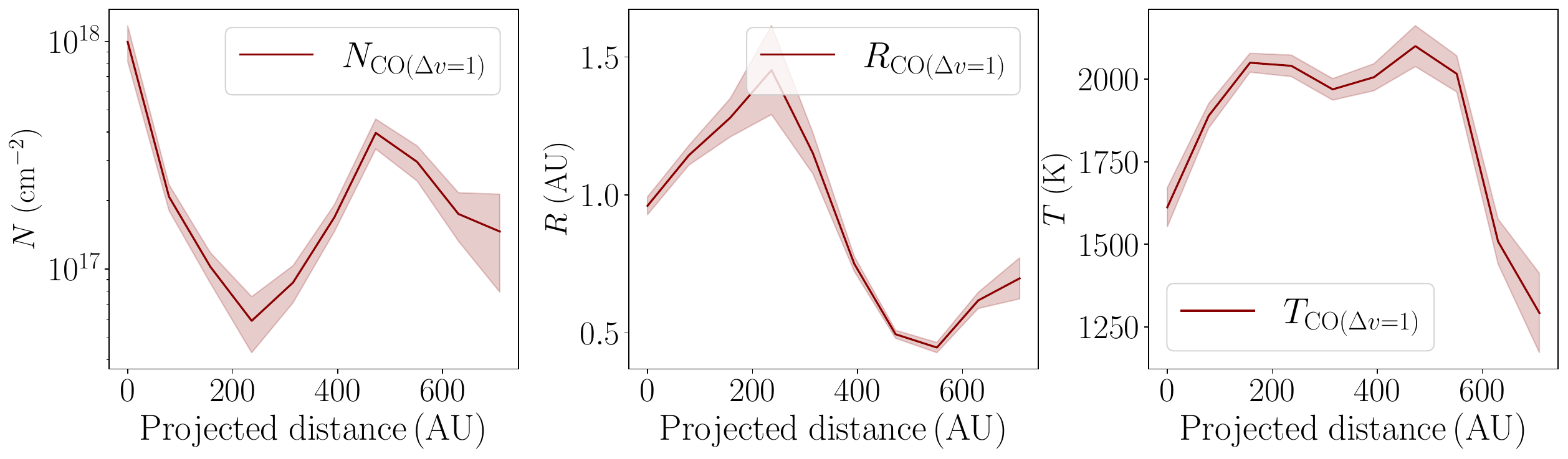}
\vspace{-0.3cm}
\caption{\small Evolution of the best fit LTE isothermal slab model parameters along the jet, \ie the radius of the emitting surface area $R_{\textrm{CO}}$, the CO gas temperature $T_{\textrm{CO}}$, and the CO column density $N_{\textrm{CO}}$.}
\label{fig:CO_properties}
\end{figure*}

We then use the \texttt{emcee} \citep{ForemanMackey2013} python package to fit the observed rotational diagram with a Markov Chain Monte Carlo (MCMC) approach. The likelihood of a given slab model is estimated by  $\sum_{v} -\frac{1}{2}\sum_{J}\left(\frac{\left(\textrm{ln}(N_{u,\textrm{obs}}/g_{u}) - \textrm{ln}(N_{u,\textrm{synth}}/g_{u})\right)}{\sigma\left(\textrm{ln}(N_{u,\textrm{obs}}/g_{u})\right)} \right)^{2}$, where $\sigma(N_{u,\textrm{obs}})$ is the error on the observed upper state column densities (where the uncertainty on the measured flux and extinction are accordingly propagated). We show in Figure \ref{fig:CO_corner_plot_ap0} the posterior distributions of the slab model parameter for the first spectra extracted at the base of the jet, and in Figure \ref{fig:CO_rot_diagram_ap0} the corresponding modeled rotational diagram. Finally, Figure \ref{fig:CO_properties} presents the evolution of the best fit LTE isothermal slab model parameters, for all the apertures extracted along the jet.

\section{\normalfont{Properties of the atomic blueshifted jet}}
\label{app:atomic_jet}

\begin{figure}[!tbh]
\centering
\includegraphics[scale=0.35,clip,trim= 0cm 0.0cm 0cm 0.0cm]{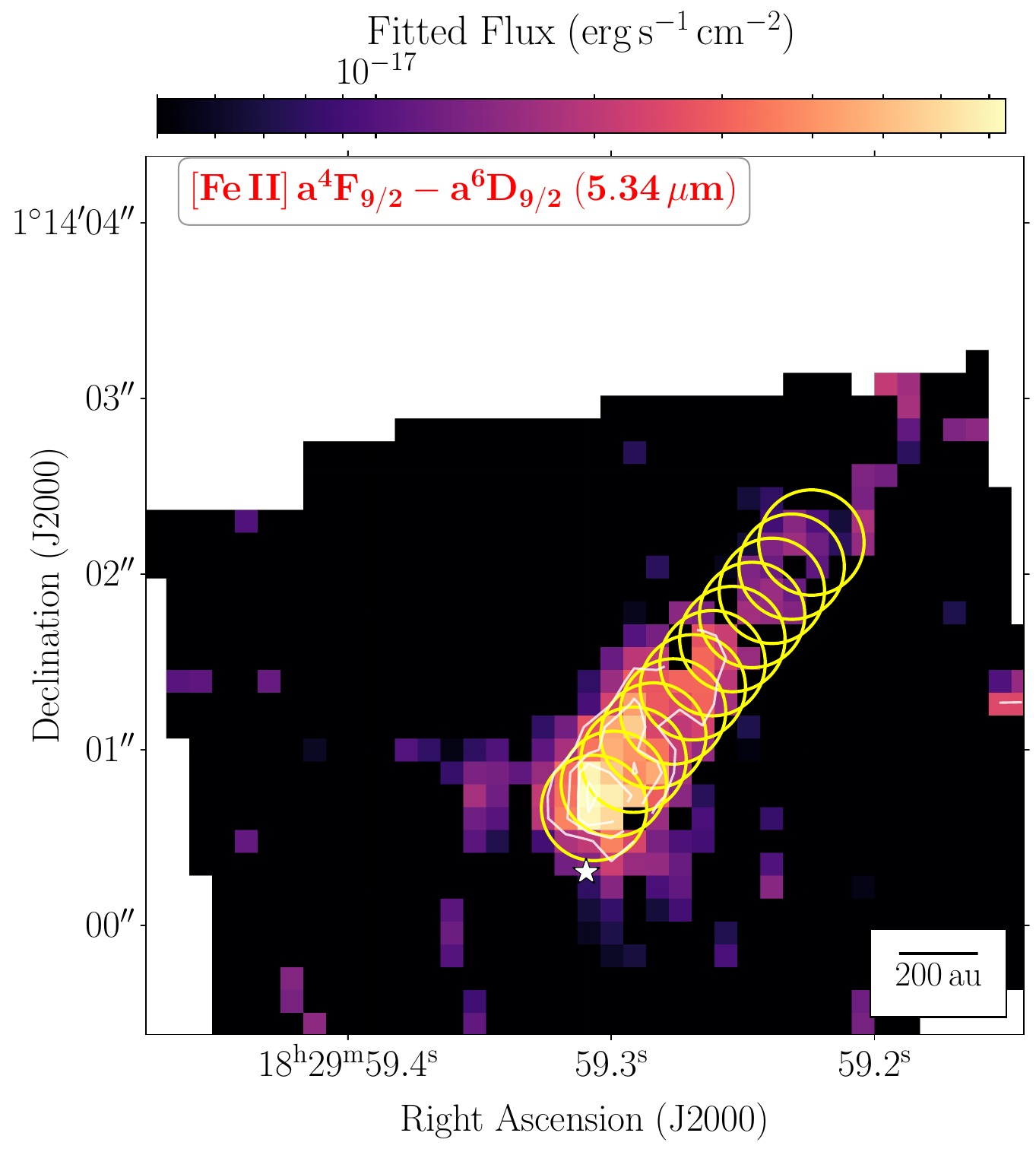}
\vspace{-0.3cm}
\caption{\small Integrated emission map of the \FeMIRI line, from the MIRI CH1-short filter. The apertures used to extract the atomic jet properties are shown in yellow.}
\label{fig:atomic_jet_apertures}
\end{figure}

\begin{figure}[!tbh]
\centering
\subfigure{\includegraphics[scale=0.38,clip,trim= 0cm 0.0cm 0cm 0.0cm]
{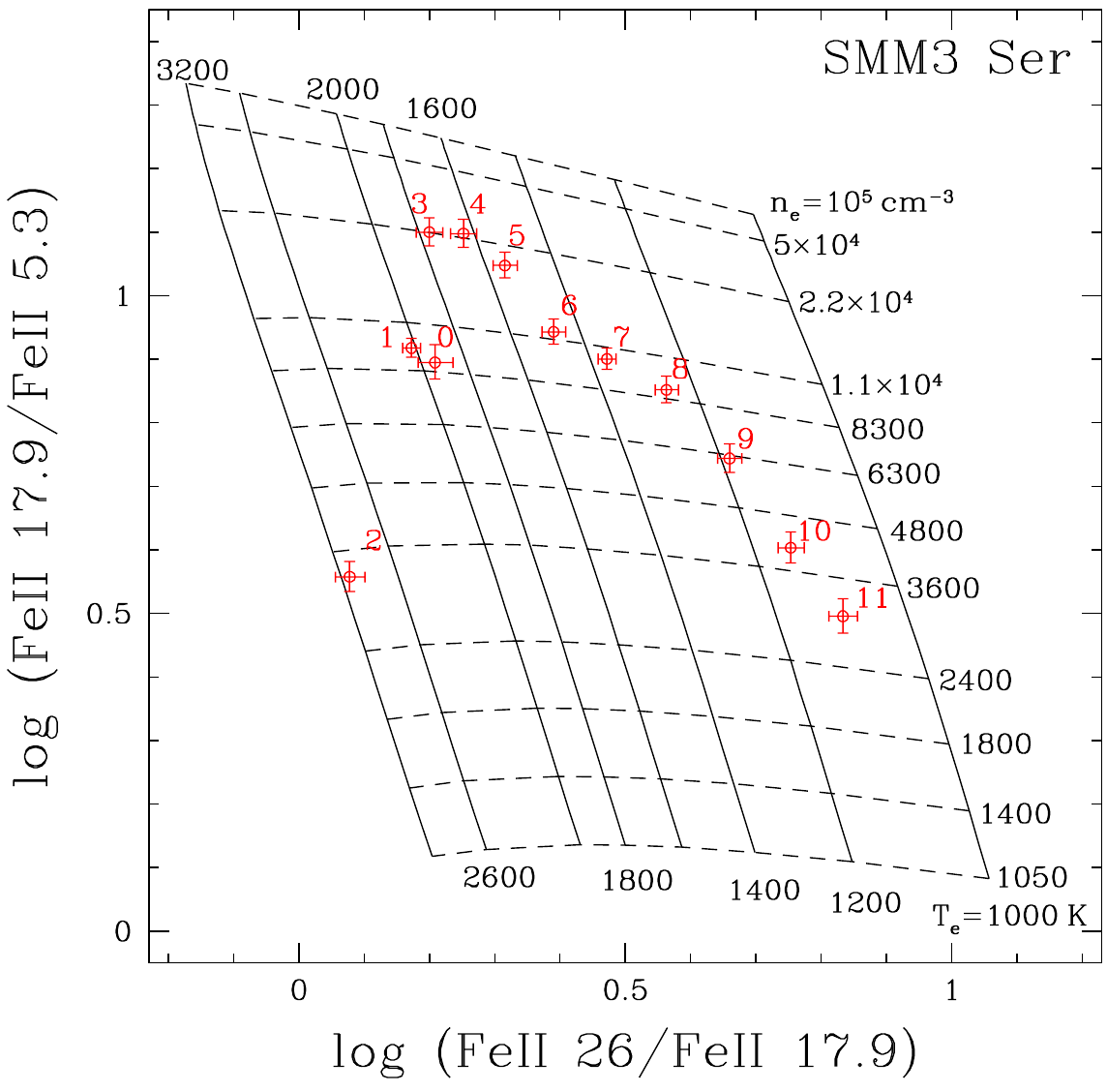}}
\subfigure{\includegraphics[scale=0.55,clip,trim= 0cm 0.0cm 0cm 0.0cm]
{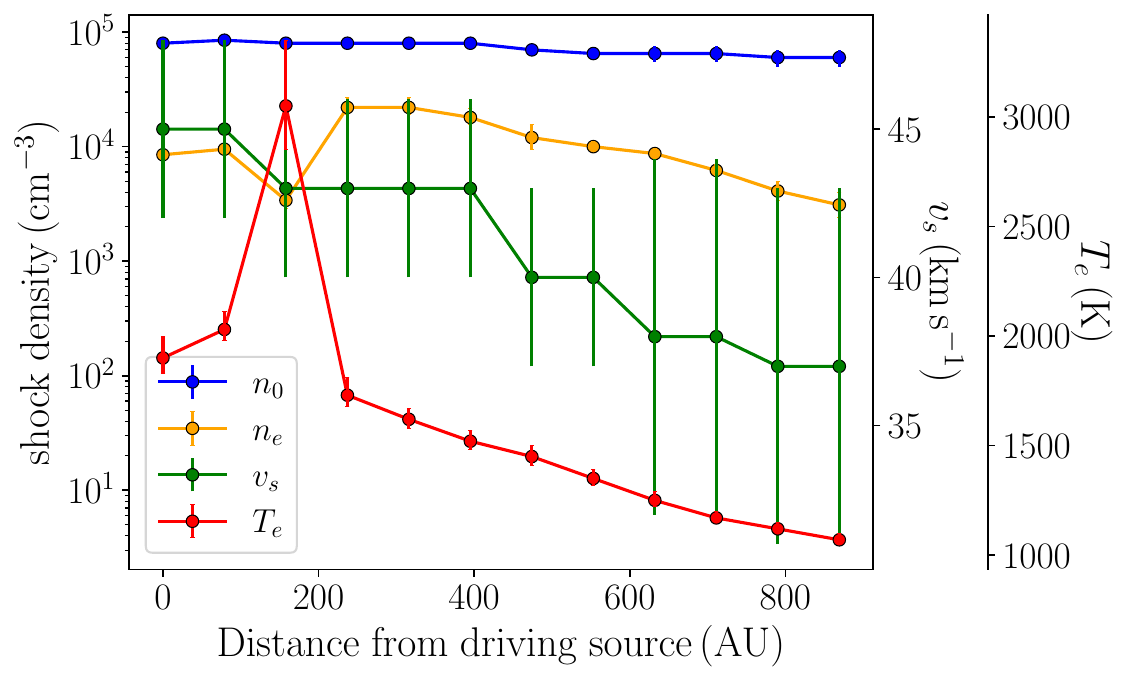}}
\vspace{-0.3cm}
\caption{\small \textit{Left:} Logarithmic grid of the \FeII 26 $\mu$m/17.9 $\mu$m line intrinsic flux ratio on the \textit{x}-axis, and \FeII 17.9 $\mu$m/5.3 $\mu$m line intrinsic flux ratio on the \textit{y}-axis. While the later is mostly sensitive to the election density $n_e$, the former is mostly sensitive to the electron temperature $T_e$. The ratio extracted from the twelve first apertures along the jet (shown in Figure \ref{fig:atomic_jet_apertures}) are numbered from 0 to 11 and are shown with red crosses, where the smaller the number is the closer to the IR source. The grid is adapted from the model grid of \citet{Giannini2013}, using the atomic database of the XSTAR tool \citep{Bautista2001}. \textit{Right:} Diagram of these shock properties (electron density $n_e$, pre-shock density $n_0$, electron temperature $T_e$, and shock velocity $v_s$) along the jet.}
\label{fig:atomic_jet_excitation}
\end{figure}

Figure \ref{fig:atomic_jet_apertures} shows the apertures used to extract the atomic emission lines detected in the MIRI spectra \citep{vanDishoeck2025}. These lines are dereddened using the extinction calculated from \Ht line ratio in Section \ref{sec:results_jet_energetics}.
The pre-shock density $n_0$ and shock velocity $v_s$ are constrained using the \citet{Hollenbach1989} shock model grid using the S{\small I} line at 25.249 $\mu$m, Cl{\small I} line at 11.33 $\mu$m, and the [Ne{\small II}] line at 12.81 $\mu$m. 
To infer the electron temperature ($T_e$) and density ($n_e$) along the blueshifted atomic jet, we adopt the same methodology employed in \citet{CarattioGaratti2024}. We use the ratio between the line fluxes of three of the brightest \FeII transitions detected in MIRI, namely the \FeII 26, 17.9, and 5.3\,$\mu$m lines, to constrain  the electron temperature and number density $T_e$ and $n_e$. The line ratio were simultaneously reproduced using a line intensity grid generated by a nonlocal thermal equilibrium (NLTE) excitation model \citep[for a detailed description of the model, see][]{Giannini2013}, which employs the atomic database of the XSTAR tool  \citep{Bautista2001}. For each aperture, the fit with the lowest chi-square value determines the best $T_e$ and $n_e$ solution. Inferred values are reported in Table~\ref{t.atomic_shock_param} and plotted in Fig~\ref{fig:atomic_jet_excitation}. 

Excluding the three first apertures (which may be affected by scattered light from atomic emission coming from deeper in), it is interesting to note the clear trend of decreasing electronic temperature and density with the distance to source. This can be interpreted along with the sideways expansion of the jet (clearly noted in the structure of the \Ht emission lines). We also relate this decrease with the decreasing velocity of the \FeII lines for increasing distances from the protostar, as shown in Figure \ref{fig:jet_vel_width}.
Notably, the shocks along the SMM3 atomic jet are $\sim3$ times denser and $\sim1.5-2$ cooler than at the shocks positions of BHR71 IRS1 extracted analyzed in \citet{Tychoniec2026} (as for the electron density and electronic temperature). Comparing with the shocks along the HH211 jet \citep{CarattioGaratti2024}, they are of similar temperature but also $\sim3-10$ denser.

\begin{table*}
\nolinenumbers
 \centering
\small
\caption[]{Atomic shock parameters along the SMM3 blueshifted jet}
\label{t.atomic_shock_param}
\setlength{\tabcolsep}{0.4em} 
\begin{tabular}{ccccc}
\hline \hline \noalign{\smallskip}
aperture & $n_0$     & $v_s$        & $n_e$      & $T_e$    \\
         & 10$^{4}$cm$^{-3}$ & km\,s$^{-1}$ & 10$^{3}$cm$^{-3}$ & K         \\
\noalign{\smallskip}
\hline
\noalign{\smallskip}
0	  &8$\pm$0.5 &		45$\pm$3		 &	8.5$^{+2}_{-0.5}$	      & 1900$^{+100}_{-70}$\\
\noalign{\smallskip}
1	  &8.5$\pm$0.5 &	45$\pm$3		 &	9.5$^{+0.6}_{-0.3}$	  & 2030$^{+80}_{-50}$	\\
\noalign{\smallskip}	
2	  &8.0$\pm$0.5 &	43$\pm$3		 &	3.4$^{+1}_{-0.5}$	  & 3050$^{+300}_{-200}$\\
\noalign{\smallskip}
3	  &8.0$\pm$0.5 & 	43$\pm$3		 &	22$^{+5}_{-3}$   &	1730$^{+80}_{-50}$	\\
\noalign{\smallskip}
4	  &8.0$\pm$0.5 &	43$\pm$3		 &	22$^{+5}_{-3}$   &	1620$^{+50}_{-40}$	\\
\noalign{\smallskip}	
5	  &8.0$\pm$0.5 &	43$\pm$3		 &	18$^{+3.5}_{-2.5}$   &	1520$^{+50}_{-40}$	\\
\noalign{\smallskip}	
6	  &7.0$\pm$0.5 &	40$\pm$3		 &	12$^{+3.5}_{-2.5}$   &	1450$^{+50}_{-40}$ \\
\noalign{\smallskip}
7	  &6.5$\pm$0.5 &	40$\pm$3		 &	10$^{+1}_{-0.8}$	  & 1350$^{+40}_{-30}$	\\
\noalign{\smallskip}	
8	  &6.5$\pm$1 &		38$\pm$6		 &	8.7$^{+0.9}_{-0.7}$	  & 1250$^{+40}_{-30}$	\\
\noalign{\smallskip}	
9	  &6.5$\pm$1 &		38$\pm$6		 &	6.2$^{+0.8}_{-0.6}$	  & 1170$^{+30}_{-20}$	\\
\noalign{\smallskip}
10	  &6$\pm$1 &		37$\pm$6		 &	4.1$^{+0.9}_{-0.7}$	  & 1120$^{+30}_{-20}$	\\
\noalign{\smallskip}	
11	  &6$\pm$1 &		37$\pm$6		 &	3.1$^{+0.9}_{-0.7}$	  & 1070$^{+30}_{-20}$	\\
\noalign{\smallskip}
\hline
\end{tabular}
\tablecomments{\small Conditions along the atomic jet for the twelve first apertures along the jet (shown in Figure \ref{fig:atomic_jet_apertures}), that are numbered from 0 to 11, where the smaller the number is the closer from the IR source.  The pre-shock density $n_0$ and shock velocity $v_s$ are constrained using the \citet{Hollenbach1989} shock model grid using the S{\small I} line at 25.249 $\mu$m, Cl{\small I} line at 11.33 $\mu$m, and the [Ne{\small II}] line at 12.81 $\mu$m. The electron temperature $T_e$ and electron density $n_e$ are constrained from the ratio of \FeII lines at 5.34, 17.94 and 26 $\mu$m from the model grid of \citet{Giannini2013} (see Figure \ref{fig:atomic_jet_excitation}).}
\end{table*}


\section{\normalfont{Details on the SED modeling of SMM3}}
\label{app:SED}

In this section, we present further details on the radiative-transfer modeling presented in Section \ref{sec:mcfost_modeling}, including the constraints on the stellar mass used in the models. We first constrain the stellar mass from the molecular-line kinematics, and then describe the procedure used to construct and compute the radiative-transfer models.

We choose the stellar mass thanks to constraints brought by molecular millimeter emission. Indeed, we use the C$^{18}$O\,($J=2\rightarrow1$) cube of the \citet{HsiehCH2024} dataset to estimate the stellar mass from a position-velocity (PV) analysis, using the Spectral Line Analysis/Modeling (SLAM) python package developed by \citet{Aso2023}. The redshifted side of the disk appears to be affected by self-absorption, and thus the blueshifted side constrains most of the fit. We fit the edge of the PV diagram (\ie the maximum velocity at a given position along the major axis of the disk, that is a better diagnostic of rotation; see \citealt{AnezLopez2024}) with a velocity profile that scales with $r^{-0.57^{+017}_{-0.12}}$, which is consistent with a Keplerian profile, with a central mass $M_\star$ of $\sim0.4-0.5\,M_\odot$. However, we stress that an infalling velocity component is expected to play a role in the kinematics of this C$^{18}$O line, which is not taken into account here. Taking into account the infalling motions would lower our mass estimates \citep[most probably up to $\sim10\%$;][]{Ohashi2014,Seifried2016}. Additionally, the mass of the inner disk could contribute to the Keplerian mass estimate \citep{Ahmad2024}, and this is not taken into account.

The MCFOST radiative transfer code is usually used to compute the temperature structure and perform ray tracing for analytically described protoplanetary disks. The code includes the option of incorporating envelopes, although only from a spherically symmetric radial density profile. For each model, in order to incorporate a TSC-type envelope, we first construct the envelope density 2D grid ourselves. We use the MCFOST 2D cylindrical grid to encode this envelope density grid and compute the envelope mass at this stage. We then combine this envelope density grid with the MCFOST-generated disk density grid. In this step, we also renormalize the dust density grid to account for the different dust grain size distributions in the envelope and disk, thereby producing a 4D density grid consisting of two dimensions for the geometrical axes, one dimension for the different grain sizes, and one dimension for the relative dust density in each grain-size bin. MCFOST is then run on this grid, with 1.5 million photon packets launched from the central source (i.e., the central star), to compute the temperature in every cell.

A 2D image is then produced at each wavelength used for comparison with the observed SED of SMM3. To limit the computational time, we selected key wavelengths of the continuum (avoiding most of the deep ice absorption features). For the NIRSpec IFU and MIRI MRS spectral ranges, we compute the model at the following wavelengths (in $\mu$m): 1.8, 2.0, 2.2, 2.68, 3.0, 3.9, 4.3, 4.8, 5.2, 9.7, 14, 18, 22, and 25, respectively. 
While they are shown in Figure \ref{fig:best_SED_img}, we do not consider the NIRCAM, \textit{Spitzer} IRAC, or MIPS 24 $\mu$m photometry to evaluate the radiative transfer models, since the corresponding wavelength are already covered by the NIRSpec IFU and MIRI MRS instruments.
We also consider the \textit{Herschel} PACS and SPIRE measurements at 70, 100, 160, 250, 350, and 500 $\mu$m (SPIRE did not detect SMM3, and therefore we only have upper limits), as well as the JCMT SCUBA 850 $\mu$m measurement. Finally, we compute the model at the ALMA wavelengths of 1.3 mm and 3 mm. We then convolve these 2D images with the JWST point spread function (PSF) for the NIRSpec IFU and MIRI MRS data using the \texttt{stpsf} Python package \citep{Perrin2025}. Otherwise, we use 2D Gaussian kernels corresponding to the angular resolution of the telescopes. We use the same apertures to extract the NIRSpec and MIRI spectra and ALMA millimeter fluxes as those used to extract the modeled fluxes at JWST and ALMA wavelengths. 
The FIR \textit{Herschel} and JCMT photometry and apertures are taken from \citet{Pokhrel2023}. We use the ALMA 1.3\,mm and 3\,mm data from \citet{Tychoniec2021}. We note that Figure \ref{fig:best_SED} shows the model computed at a larger number of wavelengths than those cited above in order to improve clarity and enable easier visual comparison with the observations.

Since the ALMA interferometer filters out large scale emission and no flux is seen beyond the disk, we do not subtract a background from the observations.
The MIRI observations of SMM3 had a dedicated contemporary background observation, and we also subtract an image background using an annulus around the source (for a marginal correction $\leq1\%$). Within the small single-pointing NIRSpec field, the extended emission around SMM3 is
intrinsic scattered light from the source itself rather than background, so we do not subtract a background from the NIRSpec data. We also do not expect significant contamination from the cloud nebulosity given that the diffuse scattered light corresponds to only a few percent of the on-source flux.

\begin{figure*}[!tbh]
\centering
\includegraphics[scale=0.44,clip,trim= 0.0cm 0.0cm 0cm 0.0cm]{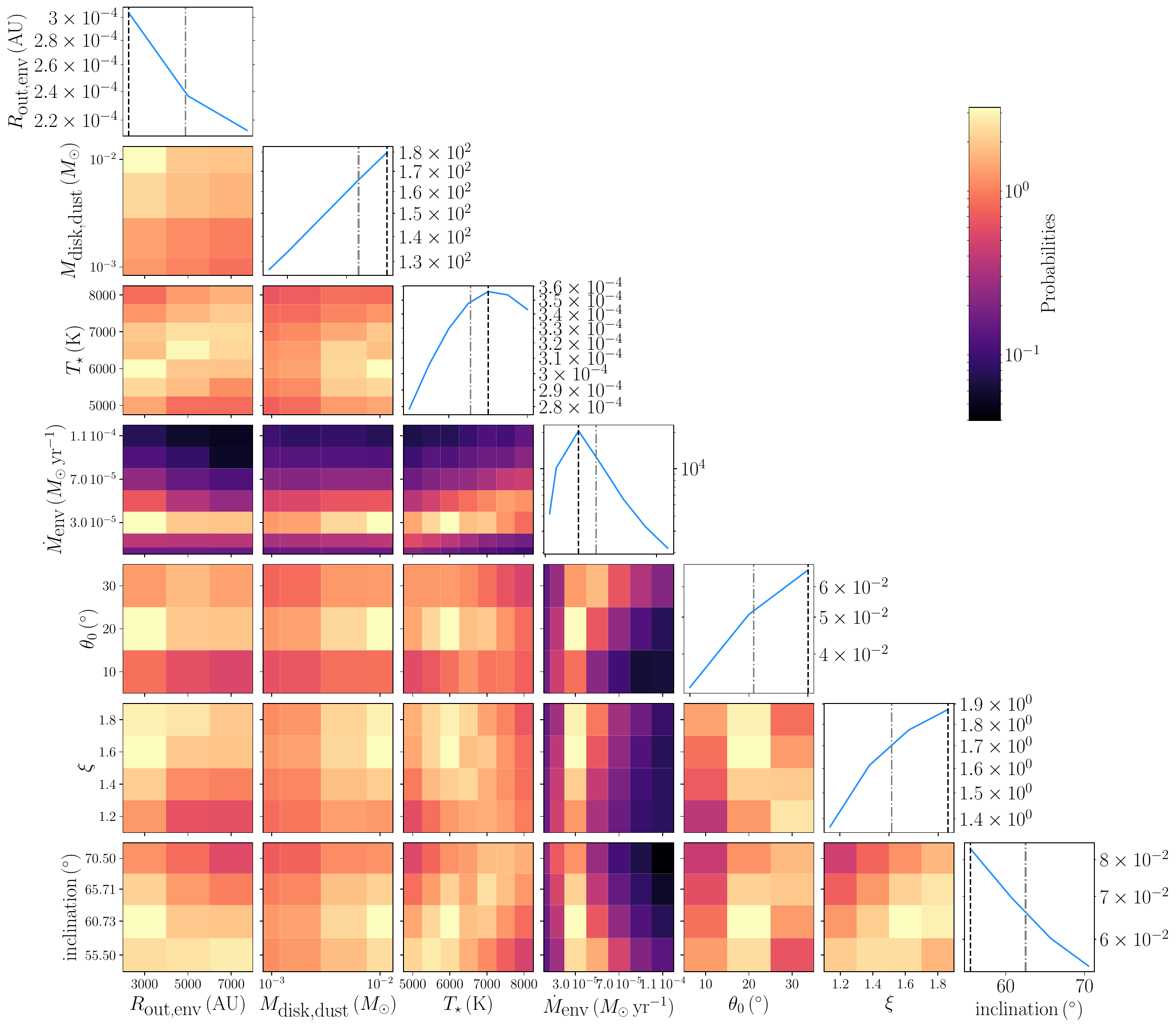}
\caption{\small Corner plot showing the probability of the radiative transfer models of the SED of SMM3. 
The 2D diagrams off the diagonal show the different likelihood values of each pair of parameters, using the best radiative transfer model as a reference. The 1D diagrams on the diagonal show the probability distribution functions of each parameter, with the mean and maximum values indicated by the vertical gray and black lines, respectively.
}
\label{fig:SED_corner_plot}
\end{figure*}

\begin{figure}[!tbh]
\centering
\includegraphics[scale=0.8,clip,trim= 0.5cm 0.2cm 1cm 0.5cm]{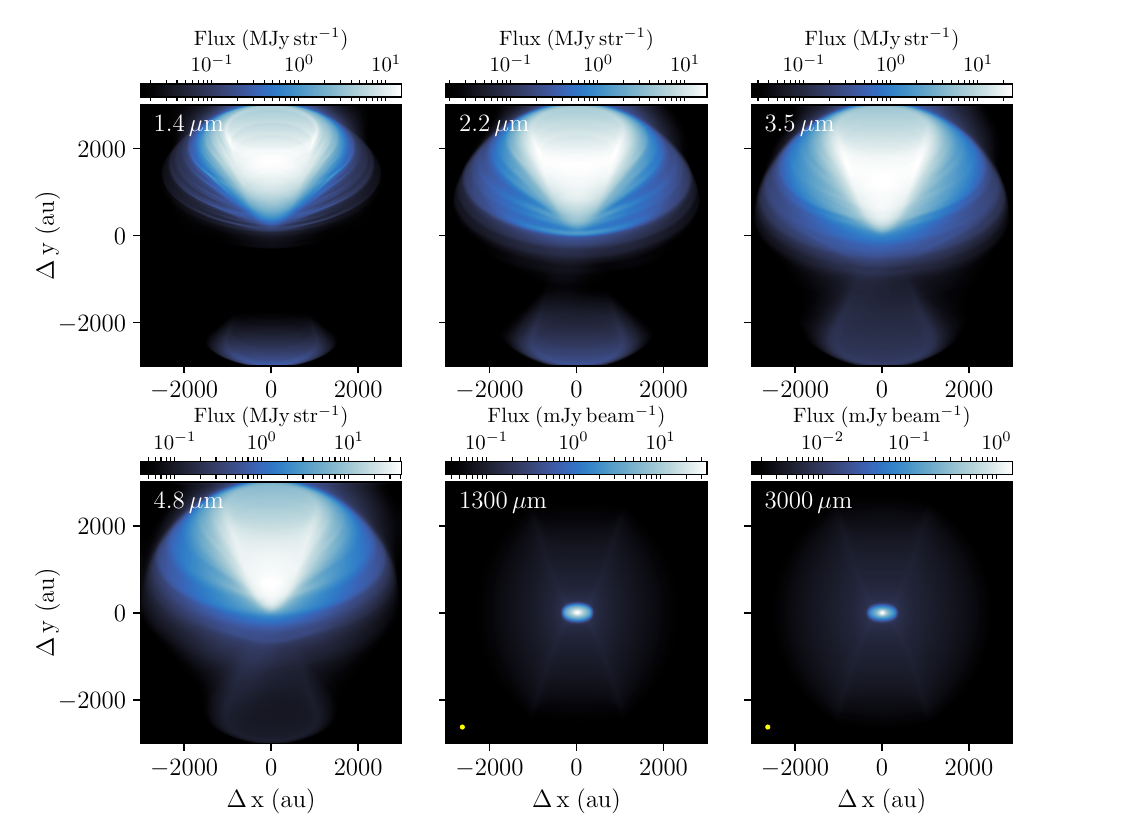}
\caption{\small Multi-wavelength NIRCAM and ALMA images of the best radiative transfer model whose SED is shown in Figure \ref{fig:best_SED}.
The images have been respectively convolved by the JWST NIRCAM PSF of the corresponding filters, and 2D gaussian kernel for the ALMA beam indicated by the yellow circles.}
\label{fig:best_SED_img}
\end{figure}

The distance between each model and the observations is calculated as follows: $\chi^2\,=\,\sum_{\lambda}{\frac{{(\textrm{log}(F_{\lambda,\textrm{obs}}) - \textrm{log}(F_{\lambda,\textrm{model}}))}^{2}}{|\textrm{log}(F_{\lambda,\textrm{obs}})|}}$. The likelihood is then calculated as $1/\chi^2$. For each radiative transfer model, the likelihood of a given parameter is obtained by summing the likelihoods over all other parameter-value combinations. These likelihood functions are normalized by the area under the curve to obtain the probability distribution functions, from which the mean and standard deviation are calculated.
Figure \ref{fig:SED_corner_plot} presents a corner plot showing the different likelihood values for each pair of parameters in a 2D diagram. The best radiative transfer model serves as a reference for each 2D diagram. Along the diagonal, 1D plots show the probability distribution functions of each parameter, whose mean, maximum, and respective standard deviation are shown. NIRCAM and ALMA's wavelength 2D images (respectively convolved by the JWST NIRCAM PSF of the corresponding filters, and 2D gaussian kernel for the ALMA beam) of the best radiative transfer model are presented in Figure \ref{fig:best_SED_img}.

Finally, we compare the dust opacities adopted in our standard MCFOST radiative transfer model (see Section 4.1) with those of the KP5 prescription from \citet{Pontoppidan2024a}. The two models adopt similar ice abundances and mass fractions, as well as comparable maximum grain sizes for the envelope, but differ in their grain size distributions and treatment of ice-coated grains. Our standard model assumes an MRN grain size distribution and homogeneous spherical grains, with ice opacities calculated using the Bruggeman effective-medium approximation and Mie theory, whereas KP5 adopts a non-parametric grain size distribution, including distinct populations of small and large carbonaceous grains, and a coated-sphere grain model. These differences result in weaker ice absorption features in our model, particularly around 3~$\mu$m, likely explaining its inability to reproduce the observed H$_2$O ice absorption depth. The larger silicate grains adopted in our model also broaden the 10~$\mu$m silicate feature. To assess the impact of these differences on our conclusions, we performed an additional SED modelling test using the KP5 dust prescription implemented in MCFOST, following \citet{Pontoppidan2024a}. Since the KP5 grain size distribution differs between the envelope and disk, we performed this comparison using a model with the same grain size distribution in both components. Despite this simplification, the main conclusions remain unchanged: the near-IR emission is still dominated by scattered light, and the total attenuation at the wavelengths of the three \HI accretion lines (\ie \Paalpha, \Brgamma, \Brbeta) agrees within 15\% with our standard model, still implying  too low intrinsic accretion luminosities (\ie $\ll 1\,L_\odot$), compared to the value expected from the bolometric luminosity.

\section{\normalfont{Comparisons of JWST/NIRSpec with Keck/MOSFIRE spectra: hint of NIR variability?}}
\label{app:NIR_variability}

\begin{figure*}[!tbh]
\centering
\includegraphics[scale=0.475,clip,trim= 0.0cm 0.0cm 0.0cm 0cm]{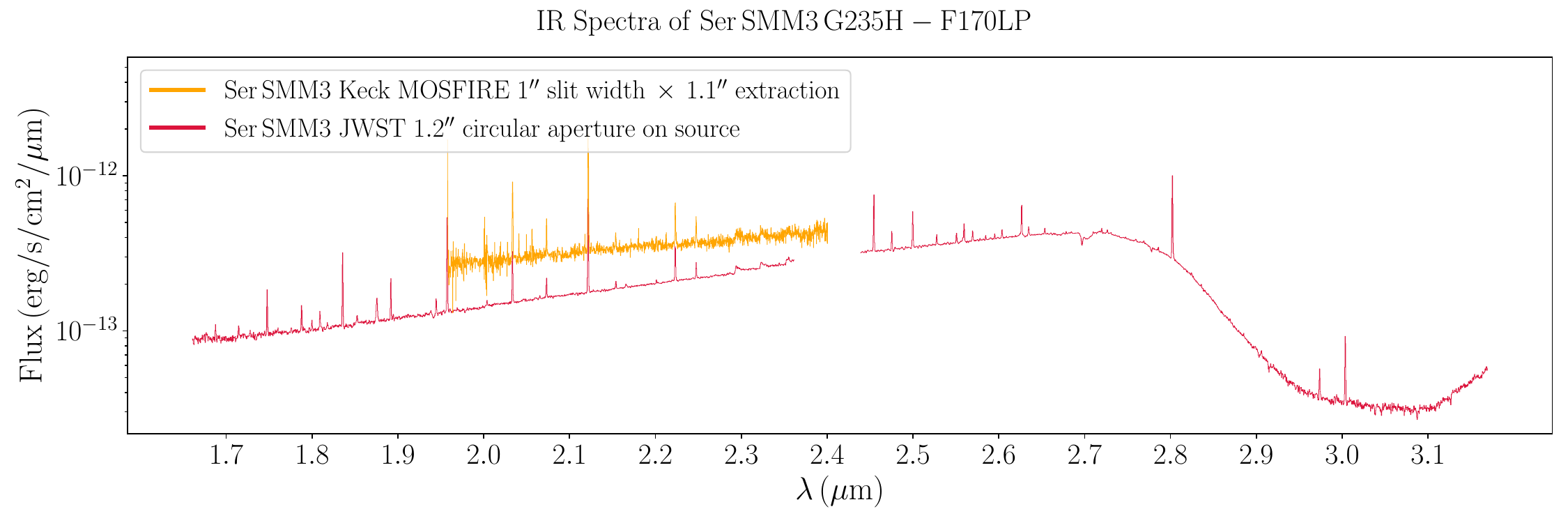}

\vspace{-0.15cm}
\caption{\small NIR spectra of SMM3 at two different epochs, from JWST and Keck. In red is shown the JWST G235H spectrum of Figure \ref{fig:spec_source} taken in August 2023, and in orange the Keck MOSFIRE spectrum taken in August 2022.}
\label{fig:spec_source_Keck}
\end{figure*}

Figure \ref{fig:spec_source_Keck} presents both the Keck MOSFIRE spectrum taken in August 2022, and the JWST NIRSpec G235H spectrum taken in August 2023. 
The Keck spectrum has been extracted using a slit width of 1$^{\prime\prime}$, and an extraction width of 1.1$^{\prime\prime}$ from the 2D-array MOSFIRE detector.
While the MOSFIRE spectrum clearly exhibits a different NIR slope than with the NIRSpec observations, we stress that comparing fluxes from ground- and space-based spectrographs with different flux calibration approaches is challenging. The flux calibration of JWST is expected to be absolute, while the MOSFIRE observations data reduction relied on the contemporaneous observations of a standard star whose flux response was scaled to the SMM3 observations.

This comparison may indicate time variability of the accretion-driven heating process at play toward the innermost regions of a Class 0 protostar.
This also suggests that the non-contemporaneity of the IR, FIR, and millimeter observations of SMM3 may explain our difficulty in finding a better SED model for this source. 
We note that the accretion tracers (\Brgamma line and CO overtone band) are too noisy (tentative 1-2 $\sigma$ detection) in the MOSFIRE observations to be compared with the NIRSpec dataset.
Finally, this comparison highlights the significant improvements in observation quality from Keck to JWST in terms of sensitivity, spatial reconstruction, and wavelength coverage when targeting young Class 0 embedded protostars.

\end{document}